\documentclass[11pt,a4paper]{article}
\usepackage[margin=22mm,top=21mm,bottom=21mm]{geometry}
\usepackage[T1]{fontenc}
\usepackage{lmodern,amsmath,amssymb,amsthm,microtype,booktabs}
\usepackage{graphicx}
\usepackage{float}
\usepackage[hidelinks]{hyperref}
\newtheorem{theorem}{Theorem}
\newtheorem{corollary}{Corollary}
\newcommand{\bx}{\boxplus}
\newcommand{\y}[1]{y^{\vc #1}}
\newcommand{\di}{\,\mathrm d}
\newtheorem{lemma}{Lemma}
\newtheorem{proposition}{Proposition}
\newcommand{\T}{\mathcal T}
\newcommand{\J}{\mathcal J}
\newcommand{\E}{\mathbb E}
\newcommand{\vc}{\circledast}
\newcommand{\gap}{\Delta}
\newcommand{\dc}{\bar d_c}
\newcommand{\dv}{\bar d_v}
\newcommand{\er}{\mathsf e}
\newcommand{\bsc}{\mathsf b}
\newcommand{\ec}{\mathbf e}
\newcommand{\bh}{\operatorname{Bh}}
\newcommand{\spectral}{\mathcal M}
\newcommand{\topic}[1]{\par\smallskip\noindent\textbf{#1.}\enspace}
\title{\vspace{-2em}Degree Scaling Near Capacity for Uncoupled\\
LDPC Ensembles under Belief Propagation}
\hypersetup{pdftitle={Degree Scaling Near Capacity for Uncoupled LDPC Ensembles under Belief Propagation},
 pdfauthor={Shrinivas Kudekar, R\"udiger Urbanke}}
\newcommand{\R}{\mathbb R}
\newcommand{\X}{\mathcal X}
\newcommand{\I}{\mathrm{Id}}
\newcommand{\sech}{\operatorname{sech}}
\newcommand{\ev}[2]{\langle #1,#2\rangle}
\newcommand{\rate}{\mathcal B}
\newcommand{\dstar}{D^\circ}
\newcommand{\bstar}{\rate^\circ}
\newcommand{\authoremail}[1]{\href{mailto:#1}{\nolinkurl{#1}}}
\author{Shrinivas Kudekar\thanks{\authoremail{kudekar@gmail.com}}\qquad
 R\"udiger Urbanke\thanks{School of Computer and Communication Sciences, EPFL,
 Lausanne, Switzerland. \authoremail{ruediger.urbanke@epfl.ch}}}
\date{December 2026}
\begin{document}
\maketitle
\setlength{\abovedisplayskip}{5pt}
\setlength{\jot}{2pt}
\setlength{\belowdisplayskip}{5pt}
\begin{abstract}
Mergen recently proved that uncoupled LDPC ensembles can achieve
capacity under belief propagation on every binary-input memoryless
symmetric channel. Surprisingly, at any fixed design rate, a single
sequence of ensembles works on all such channels whose capacity
exceeds that rate. Equally surprising, his ensembles contain no
degree-two variables, long thought necessary even on the binary
erasure channel.

In his construction, the mean degree grows exponentially in the
inverse gap to capacity, $1/\Delta$. We ask if this exponential
growth is the price of dispensing with degree-two variables, of
correcting errors rather than erasures, or of universality.

Even without degree-two variables, logarithmic mean degree suffices
on the binary erasure channel and polynomial degrees suffice on both
sides for any fixed binary-input memoryless symmetric channel. On the
binary symmetric channel the largest check degree is
$\Omega(\Delta^{-2/3}\ln(1/\Delta))$ even with degree-two variables.

For the erasure and symmetric channels of equal capacity, a common
ensemble requires exponential growth of the mean degree. We determine
the optimal exponent and show that it equals the universal exponent.
Yet some infinite families admit subexponential degrees.
\end{abstract}

\section{Introduction}
Since Gallager's work in 1962~\cite{Gal62}, low-density parity-check
(LDPC) codes and their iterative decoding have been studied extensively.
These codes are now widely used, for instance on the data channels of
5G~\cite{RK18}. A central problem is to choose the variable and check
degrees so that belief propagation (BP) succeeds close to capacity.

On the binary erasure channel (BEC), explicit capacity-achieving
sequences have been known for over two decades~\cite{OsS02,Sho99}.
On other channels, numerical optimization gave remarkably good
results~\cite{RSU01}. In 2001, Chung et al.~\cite{CFRU01} reported a
rate-$1/2$ BP threshold within $0.0045$~dB of the Shannon limit on
the binary-input Gaussian channel. Spatial coupling later gave
a universal solution~\cite{KRU13}. Whether ordinary uncoupled
ensembles could close the gap remained open even on the binary
symmetric channel (BSC).

The BEC constructions themselves seemed to rule out universality.
On a BEC with erasure probability $p$, let $x$ be the erasure
probability of a message from a check to a variable and $T(x)$ its
value one iteration later. Decoding requires $T(x)<x$ for $x>0$.
A classical construction fixes the check degrees and formally solves
$T(x)=x$ for the variable degree distribution. Truncating the
resulting series gives the strict inequality.

Let $\lambda_2$ be the fraction of edges incident to degree-two
variables and $\alpha$ the mean number of other edges at the check
reached along a random edge. For finite $\alpha$, only degree-two
variables contribute to the slope at zero, since higher degrees
require at least two erased inputs. Stability requires
$T'(0)=p\lambda_2\alpha\le 1$~\cite{RSU01}.
The classical constructions match the slope of the diagonal in the
limit. It was believed that $p\lambda_2\alpha\to 1$ was necessary
to achieve capacity on the BEC~\cite[p.~165]{Sho01}.

On a BSC of the same capacity, the Bhattacharyya parameter replaces
$p$ in the stability condition and is strictly larger. At capacity
$1/2$, for example, tightness on the BEC gives $\lambda_2\alpha\to 2$,
whereas stability on the BSC requires $\lambda_2\alpha<1.60$~\cite{LU21}.

Mergen~\cite{Mergen26} recently proved a remarkable result. At any
fixed design rate, a single sequence of uncoupled LDPC ensembles
succeeds under BP on every binary-input memoryless symmetric (BMS)
channel of capacity above that rate. Equally surprising, his ensembles
have no degree-two variables. The left side of the stability inequality
is identically zero.

Mergen's construction settles the question of existence. Its degrees,
however, are far beyond practical reach. Consider a design rate of
$1/2$ and channels of capacity $0.51$. On the BEC, checks of degree
$7$ suffice. With minimum variable degree three, the construction in
the proof of Theorem~\ref{th:bec} gives a mean check degree of $12.69$.
For universal decoding, one choice satisfying Mergen's theorem gives
a mean check degree of $2.27\cdot10^{187}$. This can be reduced to
$6.14\cdot10^{67}$ (see Appendix~\ref{sec:exponent}). Even so, the mean
check degree is more than $10^{66}$ times that of the BEC construction
with the same minimum variable degree.\footnote{In the \hyperref[bec:construction]{BEC construction}
on page~\pageref{bec:construction} take $p=0.49$ and minimum variable
and check degrees $(2,7)$ and $(3,8)$, respectively. Moving a small
fraction of variable edges to the largest variable degree reduces the
rates from $0.50093$ and $0.50053$ to $1/2$ and improves BP.}

Mergen's construction does three things at once. It dispenses with
degree-two variables, it corrects errors, and it uses the same degree
distributions on every BMS channel of capacity above the design rate.
Which of these requirements makes the degrees so large?

Write $\gap=C-R$ for the gap between capacity $C$ and design
rate $R$. Each BP iteration sends two messages per edge, or
$2\dv$ messages per codeword bit on average. Thus the mean
variable degree $\dv$ measures the decoding complexity per
bit per iteration. As $\gap\downarrow0$, it must grow at least
logarithmically in $1/\gap$ even on a known channel~\cite{Sason}. The reason is particularly simple on the BEC. With erasure
probability $p$, we have about $np$ unknown bits and
$n(p+\gap)$ parity checks. Each check supplies at most one
bit of information, so we can afford to waste at most about
$n\gap$ checks. A degree-$d$ check is useless if all its
neighbors are already known, which happens with probability
$(1-p)^d$. By convexity, the expected fraction of such checks
is at least $(1-p)^{\dc}$, where $\dc$ is the mean check
degree. Thus $\dc$ must grow at least logarithmically in
$1/\gap$, and so must $\dv=(1-R)\dc$ by edge counting.

To approach capacity, the variable and inverse check curves must
match closely in area. At the start, check messages
are weak, so some variables need high degrees to combine enough
of them. Near the end, matching the curves requires
increasingly large and irregular check degrees on non-erasure
channels and on the BEC without degree-two variables.

\par\smallskip

\topic{The BEC without degree-two variables}
With bounded relative standard deviation of the check degree,
$p\lambda_2\alpha\to1$, as conjectured. With more irregular checks
we can exclude degree two and keep the mean logarithmic.
The leading constant must increase by at least $24\%$ over that
for regular checks. An increase of less than $27\%$ suffices.
The largest check degree grows as
$\Delta^{-2/3}\ln(1/\Delta)$. Cycles of degree-two variables can
trap erasures. Our construction avoids them and has linear minimum
distance with high probability at each fixed gap~\cite{OVZ05}.

\topic{One channel with errors}
On the BSC, even allowing degree two, checks must become increasingly
irregular and the same lower bound on the largest check degree applies.
This holds on every BMS channel inequivalent to a BEC. On any one
channel, including the BSC and the binary-input Gaussian channel,
polynomial degrees in $1/\Delta$ suffice. The optimal powers remain open.

\topic{Two channels and universality}
Add a non-erasure channel $c$ to the BEC of equal capacity.
The smallest mean degree now grows as $\exp((L_c+o(1))/\Delta)$
for some $L_c>0$. The BSC costs the most. This pair alone incurs
the full price of universality. Yet at each strictly intermediate
price, a continuum of channels can share a sequence with
subexponential degrees.

\section{Main results}\label{sec:results}
We study uncoupled single-edge-type ensembles. Success means convergence
of density evolution to perfect information. A BMS channel $c$ is the law
of the absolute posterior mean $U=|\E[X\mid Y]|$ for uniform
$X\in\{-1,1\}$ and output $Y$, with $m_1(c)=\E_c U^2$.
A non-erasure channel puts positive mass in $(0,1)$. Unless specified, capacity
is $C=1-p\in(0,1)$. Universality requires success at all capacities $\ge C$~\cite{SS11}.
The target gap is $\delta\ge\Delta$. Unless stated otherwise, constants may depend on the channel and the minimum degree.

\topic{Degree distributions}
Let $D$ be the degree of a uniformly chosen node and put
$V=\E[D^2]/\E[D]^2$. Since a node of degree $i$ contributes $i$
edges, a uniformly chosen edge sees mean degree
\[
 \sum_i i\,\frac{i\Pr(D=i)}{\E[D]}
 =\frac{\E[D^2]}{\E[D]}=V\E[D].
\]
Thus $V$ is the ratio of the mean degrees seen from a random edge
and a random node.

Let $\lambda_i,\rho_i$ be the fractions of edges incident to variables
and checks of degree $i$, respectively. The mean variable degree
seen from an edge is $\sum_i i\lambda_i=1+\lambda'(1)$, and similarly
$1+\rho'(1)$ on the check side. With $A=\int_0^1\lambda$,
$J=\int_0^1\rho$ and $\alpha=\rho'(1)$, we obtain
\[
\begin{array}{@{}lcccl@{}}
 \text{Edge distribution}&\text{Degree}&\text{Mean}&\text{Maximum}&\text{Second-moment ratio}\\
 \lambda(z)=\sum_i\lambda_i z^{i-1}&D_v\ge2&\dv=1/A&N&V_v=A(1+\lambda'(1))\\
 \rho(z)=\sum_i\rho_i z^{i-1}&D_c\ge1&\dc=1/J&K&V_c=J(1+\alpha)
\end{array}
\]
where the maxima may be infinite. Since $R=1-J/A\ge0$, we have
$J=(p+\Delta)A$, $\rho_1\le J\le A\le1/2$ and $\dv=(1-R)\dc$.
\topic{Asymptotic notation}
We study how degrees grow as $\Delta\downarrow0$ and write
$\ell=\ln(1/\Delta)$. We write $f\lesssim g$ if $f\le ag$ for some
constant $a>0$ independent of $\Delta$ and all sufficiently small $\Delta$. Similarly,
$f\gtrsim g$ means $f\ge ag$, and $f\asymp g$ means both bounds hold.
Equivalently, these are $f=O(g)$, $f=\Omega(g)$ and $f=\Theta(g)$,
respectively. Thus $\dc\asymp\ell$ means that the mean check degree
grows logarithmically in $1/\Delta$. Subscripts indicate the parameters on which the implicit constants
may depend. For example, in $\gtrsim_p$ and $O_p$ they may depend
only on $p$, and in $O_{p,\epsilon}$ also on $\epsilon$. Table~\ref{tab:degrees} summarizes our results.

\begin{center}\begin{minipage}{\linewidth}\centering
\refstepcounter{table}\label{tab:degrees}
\textbf{Table \thetable.} Degree bounds at gap $\Delta$\\[4pt]
\small\setlength{\tabcolsep}{5pt}\renewcommand{\arraystretch}{1.23}
\begin{tabular}{@{}lcccc@{}}\toprule
Channels & Either mean & Largest check $K$ & Largest variable $N$ & Thm.\\\midrule
BEC & $\Theta(\ell)$ & $\Theta(\ell)$ & $\Theta(1/\Delta)$ & \ref{th:bec}\\
BEC, no degree-two variables & $\Theta(\ell)$ & $\Theta(\ell\Delta^{-2/3})$ & $\Theta(1/\Delta)$ & \ref{th:bec}\\
\addlinespace[2pt]
Non-erasure, lower bounds & $\Omega(\ell)$ & $\Omega(\ell\Delta^{-2/3})$ & $\Omega(1/\Delta)$ & \ref{th:single}\\
Non-erasure, upper bound & \multicolumn{3}{c}{$(1/\Delta)^{O_c(1)}$ suffices for all three quantities} & \ref{th:upper}\\
\addlinespace[2pt]
BEC and BSC, or all BMS & \multicolumn{3}{c}{$\exp((\mathsf L(p)+o(1))/\Delta)$ for all three quantities} & \ref{th:exact}\\
\bottomrule\end{tabular}
\par\smallskip
The $\Theta$ bounds in each row are optimal and jointly attainable.
The last row compares channels of equal capacity.
\end{minipage}\end{center}

\begin{theorem}[Erasure channel]\label{th:bec}
On the BEC with $D_v\ge r+1$, the optimal orders are, uniformly for integers $r\ge1$,
\[
 \dc\asymp r\ell,\quad N\asymp r/\Delta,\quad V_v\asymp1/(\Delta\ell^2),\qquad
 (V_c,K/\dc)\asymp
 \begin{cases}
 (1,1),&r=1,\\
 (\Delta^{-(r-1)/(r+1)},\Delta^{-r/(r+1)}),&r\ge2 .
 \end{cases}
\]
One construction attains all five even for growing $r$, with regular checks for $r=1$.
For $V_c<\infty$, BP requires $0\le1-p\lambda_2\alpha\lesssim V_c\Delta^{1/3}$.
\end{theorem}
\noindent
This gives the flatness hypothesis of~\cite[Lemma~7]{Sason} for bounded $V_c$.
The tightness conjectured in~\cite[p.~165]{Sho01} and after~\cite[Thm.~4]{RSU01}
can fail when $V_c$ diverges.

\begin{theorem}[One non-erasure channel]\label{th:single}
On any fixed non-erasure BMS channel $c$, BP requires
\[
 \dc\gtrsim\ell,\quad N\gtrsim\frac{\dc}{\Delta\ell},\quad
 V_v\gtrsim\frac1{\Delta\ell^2},\quad V_c\gtrsim\Delta^{-1/3},\quad
 K/\dc\gtrsim\sqrt{V_c/\Delta}\gtrsim\Delta^{-2/3}.
\]

The classical lower bound~\cite{Sason} on the mean check degree
has leading term $\ell/\ln(1/m_1(c))$, where $m_1(c)=\E_c[U^2]$
is the mean squared channel reliability. BP requires a strictly
larger leading constant.

Attaining either $V_c=O(\Delta^{-1/3})$ or
$K/\dc=O(\Delta^{-2/3})$ requires that the fraction of degree-three
variables stay bounded away from zero. Conversely, for any successful
sequence with this property, capping check degrees at
$\lceil\dc\Delta^{-2/3}\rceil$ attains both orders while preserving
BP success and reducing the rate by at most $O(\Delta)$.
\end{theorem}
\noindent

\noindent
Mergen~\cite[Sec.~VI]{Mergen26} asks whether uncoupled LDPC ensembles
with regular checks can achieve capacity on the BSC under BP.
Theorem~\ref{th:single} answers this negatively since regular checks
have $V_c=1$.

Why are degree-three variables special? Let $\tau$ be the
Bhattacharyya parameter of an incoming check message. At a
degree-$i$ variable the outgoing parameter is $\bh(c)\tau^{i-1}$,
so the average over edges is $\bh(c)\lambda(\tau)$. Stability limits
the linear term. Only degree three supplies a quadratic term.
If the fraction of degree-three variables vanishes, the checks must
become even more irregular.

\begin{theorem}[Polynomial degrees on one channel]\label{th:upper}
For each fixed BMS channel there is an $a>0$ such that, for all sufficiently
small $\delta$ and every integer $m\ge3$, BP succeeds on some ensemble with
\[
 \Delta\le\delta,\qquad D_v\ge m,\qquad
 V_c,V_v=O_c(1/\delta),\qquad
 \max(K,N)\le m(1/\delta)^a.
\]
\end{theorem}

\noindent
As on the BEC, the key is to match the variable and check node
updates in density evolution. On general BMS channels we must also
account for the evolving shape of the message distributions.
For $m=3$ a simpler matching already gives the same gap and irregularity bounds
with subexponential degrees, $\max(K,N)\le\exp(O_p(1/\sqrt\delta))$,
by applying Theorem~\ref{th:exact} to a single channel.
Polynomial degrees require much finer matching throughout decoding,
as developed in Section~\ref{sec:poly} and Appendix~\ref{app:scalar}.

\begin{theorem}[Two channels]\label{th:univ}
Consider two distinct BMS channels of equal capacity, at least
one of which is a BEC or a BSC. If the same ensemble succeeds
on both channels, then
\[
 \ln\dc\gtrsim1/\Delta,\qquad V_v,V_c\gtrsim1/\Delta.
\]
Universal ensembles attain these orders.

More generally, suppose each bit is transmitted through the first
channel with probability $t$ and the second otherwise. The receiver
knows which channel was used. The same bounds hold for any two such
\emph{revealed mixtures} with distinct fixed values of $t$.

For the BEC--BSC pair, the bounds also hold when we fix the design
rate $R\in(0,1)$ and let the common capacity decrease to $R$.
\end{theorem}

\noindent
Thus, although polynomial degrees suffice for either channel alone,
a common ensemble requires exponential degrees. What determines
the exponent? Let $\er_p$ and $\bsc_p$ denote the BEC and BSC of capacity $1-p$.
For any nonempty family $\mathcal F$ at this capacity, define
\[
 m_{\mathcal F}(\delta)=
 \inf\{\dc:\Delta\le\delta,\;
       \text{BP succeeds on every channel in }\mathcal F\},
\]
where the infimum is over LDPC ensembles. How fast must the mean check degree grow if the same ensemble
must succeed on both the BEC and a channel $c$ of equal capacity?

\begin{theorem}[Families and the exact exponent]\label{th:exact}
For every channel $c$, the limit
\[
 L_c:=\lim_{\delta\downarrow0}
 \delta\ln m_{\{\er_p,c\}}(\delta)
\]
exists and is given by~\eqref{eq:price}. We call $L_c$ the
\emph{price} of channel $c$.

At fixed capacity, the price is weakly continuous and strictly
convex under revealed mixtures. The BEC has the smallest price
and the BSC the largest,
\[
 0=L_{\er_p}<L_c<L_{\bsc_p}=:\mathsf L(p),
 \qquad c\notin\{\er_p,\bsc_p\}.
\]

\topic{Families containing the BEC}
The largest price determines the optimal exponent. If
$\er_p\in\mathcal F$, then
\[
 \lim_{\delta\downarrow0}\delta\ln m_{\mathcal F}(\delta)
 =\sup_{c\in\mathcal F}L_c.
\]
Minimizing $\dv$, $K$ or $N$ separately gives the same exponent.

\topic{Universality}
Requiring success on the BEC and BSC alone incurs the full
exponential cost of universality. In both cases the optimal
exponent is $\mathsf L(p)$, and
\[
 \dc\gtrsim_p\Delta\exp(\mathsf L(p)/\Delta),\qquad
 K,N\gtrsim_p\exp(\mathsf L(p)/\Delta).
\]
At capacity $1/2$, we have $0.02724<\mathsf L(1/2)<0.02772$.
At fixed rate $0<R<1$ and capacity $R+\delta$, the common
exponent is $\mathsf L(1-R)$.

\topic{Arbitrary families}
Let $W$ denote the spread in prices within the family,
\[
 W=\sup_{c\in\mathcal F}L_c-\inf_{c\in\mathcal F}L_c.
\]
For all sufficiently small $\delta$, a single ensemble succeeds
on every channel in $\mathcal F$ with $\Delta\le\delta$,
$D_v\ge3$ and
\[
 \ln\max(K,N)\le\frac{W}{\delta}+O_p(1/\sqrt\delta).
\]
We can also control the irregularity of both degree distributions.
Allowing $(1+\epsilon)W$ in place of $W$ in the above bound,
for any fixed $\epsilon>0$, we can ensure
$V_c,V_v=O_{p,\epsilon}(1/\delta)$.
\end{theorem}

\begin{corollary}\label{co:level}
At fixed capacity, every BMS channel has the same price as a
unique revealed mixture $(1-t)\er_p+t\bsc_p$, $0\le t\le1$.

Every price strictly between $0$ and $\mathsf L(p)$ is shared
by a continuum of distinct channels. Since $W=0$, a single
sequence with subexponential degrees suffices for all of them.
\end{corollary}

\noindent
For example, the binary-input Gaussian channel and the BEC--BSC
mixture of the same price can share a sequence with subexponential
degrees. Yet any two distinct BEC--BSC mixtures require exponential
degrees by Theorem~\ref{th:univ}.

\section*{Proof ideas}

On the BEC, suppose the check update takes the erasure probability
from $x>0$ to $t$. The inverse check curve gives the $x$ that produced
$t$. If the variable update takes $t$ back to $x$, decoding stalls.
Thus the variable curve must lie below the inverse check curve,
yet the area between them is only $A\Delta$. Our lower bounds
ask which degree restrictions force too much area between the
curves. Our constructions leave just enough room for progress.

\topic{Matching in area and tight stability}
For finite $\alpha$, the variable curve starts with slope
$p\lambda_2$ and the inverse check curve with slope $1/\alpha$.
In classical BEC constructions stability becomes tight, meaning
$p\lambda_2\alpha\to1$. Must this happen as $\Delta\to0$?
Theorem~\ref{th:bec} shows that it must if check irregularity
stays bounded.

With sufficiently irregular checks we can dispense with degree-two
variables altogether. The variable curve then has zero slope at
the origin. At fixed mean check degree, greater irregularity
flattens the inverse curve near zero. At fixed initial slope,
a larger maximum check degree allows it to bend earlier.
If the slope mismatch persists only over a shrinking interval,
it can cost very little area. We attain the BEC bounds by
truncating a pair of exactly matched updates.

\topic{What changes on a general BMS channel}
The first defect measures uncertainty as one minus the mean
squared reliability. Consider two observations of the same bit,
independent given that bit, each with first defect $1/2$.
Combining them gives first defect $1/4$ for two BEC observations
but $1/3$ for two BSC observations. Thus matching first defects
alone does not tell us how the next update will behave.

We use a \emph{potential} that compares the updates using the full
distribution of check messages. On the BEC it equals the signed
area between the curves up to $t$. On any BMS channel it drops by
only $A\Delta$ along successful decoding, limiting the accumulated
mismatch. It must also be nonnegative on messages BP never visits,
so we can test an ensemble on distributions of our choosing.

Early in decoding, a variable needs many weak check messages to
reduce its uncertainty appreciably. As the messages improve,
smaller degrees become effective too. Matching throughout this
transition forces a wide range of variable degrees.

Near perfect decoding on a non-erasure channel, Fourier analysis
reveals a mismatch in the potential even when degree two contributes
as much as stability permits. Among higher degrees, degree three
retains the most conditional entropy per variable. Since the
potential subtracts this entropy, degree three does the most
to close the gap.

\topic{Why sharing an ensemble can be costly}
Changing the channel changes the variable update but leaves the
check update unchanged. Thus two different variable updates must
match the same inverse check curve. How restrictive is this?

Write $v$ for the mean squared reliability of a check message
and $G(v)$ for the inverse check curve in this coordinate.
The curve decreases as $v$ increases, so the rectangle of width
$v$ and height $G(v)$ lies under it. For the channel pairs in
Theorem~\ref{th:univ}, we show that even the largest such rectangle
can contain only an $O(\Delta)$ fraction of the total area
$J=1/\dc$. We choose a test message whose mean squared reliability
is close to the width of this rectangle. If the rectangle were
too large, the difference between the two potentials at this
message would exceed what successful decoding on both channels
permits.

Why does this force exponential degrees? On the interval from
$v$ to $2v$, the curve has height at most $G(v)$, so the area
is at most $vG(v)$. Thus each doubling accounts for only an
$O(\Delta)$ fraction of the area. To accumulate even half of it,
we need at least order $1/\Delta$ doublings.

How many are available? Since $G$ has height at most one, at
least half the area lies between $J/2$ and one. Starting at
$J/2=1/(2\dc)$, we reach one in $\lceil\log_2(2\dc)\rceil$
doublings. Doubling the mean check degree therefore gives us
just one more interval. Hence $\dc$ must grow exponentially
in $1/\Delta$.

\topic{Finding the exponent}
For the BEC and a channel $c$ of equal capacity, we determine
the optimal exponent $L_c$, the price of adding $c$ to the BEC.
If BP succeeds on both, the BEC potential never exceeds
$A\Delta$ along decoding, while the potential on $c$ is
nonnegative for every test message. We ask how large a
difference we can expose between the two potentials.

We compare how quickly uncertainty decreases on the two channels
as observations of the same bit accumulate. With Poisson arrivals,
pooling $i$ independent collections of observations gathered over
time $t$ is equivalent to observing for time $it$. Thus a
degree-$i$ variable sees the same entropy difference at a
different time. On a logarithmic axis this simply shifts the
curve horizontally. Integrating over the whole axis removes the
dependence on $i$, since shifting a curve preserves its area.

After dividing by $A$, the potential difference is at most
$\Delta$ at every time. We bound how much the check contribution
can offset the entropy difference and optimize the test messages.
Restricting the entropy integral to $J\Delta\le t\le1$ costs
only $O(\Delta)$ from the two tails. The resulting area
is at least $L_c-O(\Delta)$. On the logarithmic axis this interval
has width $\ln(\dc/\Delta)$. Bounding the area by height times
width gives $\Delta\ln(\dc/\Delta)\ge L_c-O(\Delta)$.

\topic{From profiles to degrees}
Can we design an ensemble that attains this exponent? The Poisson
observations used in the lower bound suggest how to choose the
degrees. We start with Poisson mixtures on both sides of the graph.
At a node reached along an edge, we first draw a mean, then a
Poisson number of other edges. We subsequently impose degree
limits and assign the remaining edge mass to the maximum degree
on each side.

Variables now combine Poisson observations just as in the price
calculation. At a check, the outgoing reliability is the product
of the incoming reliabilities. Averaging over a Poisson number
of inputs turns this product into a simple exponential. We can
therefore design the two updates by choosing how much weight to
give each Poisson mean.

\topic{One ensemble for a family}
We start with a check profile $a(s)$ that specifies these weights
on a logarithmic scale. It is flat in the middle and tapers to
zero at both ends. We keep the checks fixed and first design a
matching variable profile for each channel
(Figure~\ref{fig:family-profiles}).

At a given uncertainty level, a range of degrees contributes to
each update. The two updates therefore average profile heights
over different horizontal positions. On a flat stretch it makes
little difference where we average. On a slope, even a small
difference in the average positions can upset the match.

Here the price $L_c$ reappears. The difference in average
positions involves the same logarithmic integrals that gave us
the exponent. They tell us how far to shift the variable profile
for each channel. Once this shift compensates for the leading
mismatch, a small vertical margin suffices for progress through
the interior. Extra weight on small checks helps decoding start,
and a large minimum variable degree ensures it finishes.

Shifting a profile preserves its area. The cost arises when we
need one profile for the whole family. At each position we keep
the lowest of the shifted profiles and move the removed edge
mass to the largest variable degree. This can only improve the
variable update, so BP still succeeds on every channel.

The rate depends on how closely the two profile areas agree.
If the prices span a range $W$, the shifts span a range $W/p$.
At each height the overlap is therefore shorter by $W/p$.
The resulting loss of area determines the leading rate penalty.
For families containing the BEC, this gives exactly the exponent
$W$ required by the lower bound.

When prices agree, the shifts coincide and this loss disappears.
For a profile of logarithmic width $n$, we can make the margin
and other corrections cost only $O_p(1/n)$ out of an area of
order $n$. The gap is then $O_p(1/n^2)$, so $n$ of order
$1/\sqrt\delta$ suffices. The degrees grow exponentially in $n$,
hence subexponentially in $1/\delta$.

\topic{From subexponential to polynomial degrees}
For polynomial degrees we want $n$ of order $\ln(1/\delta)$.
We therefore need a gap exponentially small in $n$. For a single
non-erasure channel we achieve this by matching the updates much
more accurately at every uncertainty level.

We now start on the variable side. A smooth profile distributes
the area under a scalar variable update across logarithmic scales.
Its exponential tails cost little to truncate
(Figure~\ref{fig:profile-matching}). We take the inverse of this
update as our starting point for the checks. The difficulty is
that the first defect alone cannot describe how a message changes.

To capture its shape, ask how much an extra BSC observation would
help. As we vary the reliability of that observation, the
\emph{loss curve} records how far the resulting mean reliability
falls short of one. This is twice the minimum error probability.
Indeed, if the posterior probabilities are $1-q$ and $q$ with
$q\le1/2$, the best decision errs with probability $q$ and the
reliability is $1-2q$. The whole curve determines the reliability
distribution, and twice its area is the first defect.

At each uncertainty level we find a reference loss curve that
one ideal iteration, checks followed by variables, reproduces
up to a scale factor. The shape may vary with the level, and
BP need never visit these curves. Since the input and output
have the same shape, their area ratio tells us how the entire
curve changes. A single correction to the check update makes
this ratio exponentially close to one at every level.

\topic{How matching controls the rate and ensures progress}
How does accuracy at each level translate into a small gap to
capacity? We construct a potential whose derivative is controlled
by the local matching error. Its total change measures the
difference between the areas under the two ideal scalar updates.
Integrating over all levels therefore shows that these areas
agree to exponential accuracy.

At any one level, however, the output loss curve can still have
slightly more area than the input curve. To give BP room to
progress, we reduce the Poisson means at checks. With fewer
inputs, checks send more reliable messages. We choose the reduction
large enough to outweigh the matching error but small enough to
keep the rate loss exponentially small.

Suppose BP could still stall. At high uncertainty the reference
curve bounds the loss of the proposed fixed point from above,
after rescaling and accounting for truncation. Whenever this
bound holds, one iteration strengthens it while leaving the
fixed point unchanged. If the comparison stopped at some
intermediate level, continuity would give the bound at that
level, and the margin would extend it further. We can therefore
continue down to a level where the minimum variable degree
forces the remaining uncertainty to vanish.

For a prescribed minimum variable degree $m$, the maximum degrees
are at most $m e^{O_c(n)}$, while the gap decreases exponentially
in $n$. Taking $n$ of order $\ln(1/\delta)$ therefore gives
the polynomial bound in Theorem~\ref{th:upper}.

\topic{Organization of the proofs}
Sections~\ref{sec:common} and~\ref{sec:single} prove
Theorem~\ref{th:bec} and, with Appendix~\ref{app:refine},
Theorem~\ref{th:single}. Section~\ref{sec:two} proves
Theorem~\ref{th:univ}. Sections~\ref{sec:known} and~\ref{sec:commonlaw}
derive and attain the exponent in Theorem~\ref{th:exact}.
Section~\ref{sec:poly} proves Theorem~\ref{th:upper} using
Appendix~\ref{app:scalar}.

\section{A potential for check messages}\label{sec:common}
We extend the BEC area argument to general BMS channels and use it
to prove the lower bounds on $\dc$, $N$ and $V_v$ in
Theorems~\ref{th:bec} and~\ref{th:single}.

\topic{Messages and defects}
Let $c$ denote the channel law, $x$ the variable-to-check message law
and $y$ the check-to-variable message law. By symmetry we may assume
the all-zero codeword was sent. Let $Z$ be half the log-likelihood
ratio in favor of zero and $U=|\tanh Z|$ the reliability. For $j\ge1$ let
\[
 m_j(y)=\E_y[U^{2j}],\qquad d_j(y)=1-m_j(y).
\]
The \emph{defect} $d_j$ measures how far the $j$th moment of $U^2$
falls short of one. Better observations reduce all defects by Jensen's
inequality. For the erasure law $\er_t$, every defect equals $t$.

\topic{Combining observations}
Write $\vc$ for combining conditionally independent observations of
one bit and $\bx$ for the check operation, which multiplies reliabilities.
The conditional entropy $H$ in bits and the Bhattacharyya parameter
$\bh$ satisfy~\cite[Ch.~4]{RiU08}
\begin{align*}
 H(y)&=\sum_{j\ge1}h_jd_j(y),\qquad
 H(x\vc y)=\sum_{j\ge1}h_jd_j(x)d_j(y),\qquad
 h_j=\frac{1}{2j(2j-1)\ln2},\\
 d_1(y)&\le H(y)\le\bh(y)=\E_y\sqrt{1-U^2}\le\sqrt{d_1(y)},\qquad
 \bh(x\vc y)=\bh(x)\bh(y).
\end{align*}
For two BSCs with $m_1(x)=a$ and $m_1(y)=b$, the remaining defect
and the gain in mean squared reliability are
\[
 d_1(x\vc y)=\frac{(1-a)(1-b)}{1-ab},\qquad
 m_1(x\vc y)-a=\frac{(1-a)^2b}{1-ab},
\]
both zero if $a=b=1$. Every BMS law is a revealed mixture of BSCs.
Using $(1-a)^2\le1-ab\le1$ and Jensen's inequality, we obtain
after averaging
\begin{equation}\label{eq:combine}
 d_1(x\vc y)\ge d_1(x)d_1(y),\qquad
 d_1(x)^2m_1(y)\le m_1(x\vc y)-m_1(x)\le m_1(y).
\end{equation}

\topic{Density evolution}
A degree-$i$ variable combines the channel observation with $i-1$
incoming messages. One iteration $y\to x\to y'$ gives
\[
 x=\sum_i\lambda_i(c\vc y^{\vc(i-1)}),\qquad
 d_j(y')=F(d_j(x)),\qquad F(a)=1-\rho(1-a).
\]
From complete erasure, the iterates converge by monotonicity and
continuity to the least informative fixed point. Thus BP succeeds
exactly when perfect information is the only fixed point.

\topic{The potential}
Since $F(1)=1-\rho_1$ may be less than one, let $\psi(t)=F^{-1}(t)$
for $0\le t\le F(1)$ and $\psi(t)=1$ for $F(1)<t\le1$.
The area $Q(t)=\int_0^t\psi(u)\di u$ under the inverse check curve satisfies
\[
 Q(1)=1-\int_0^1 F(a)\di a=\int_0^1\rho(z)\di z=J=\frac{1}{\dc}.
\]
Fix $c$ with $H(c)=p$. Following~\cite{KYMP14,Mergen26}, we define
the potential of a candidate check-message law $y$ by
\[
 P_c(y)=\sum_jh_jQ(d_j(y))-\sum_i\frac{\lambda_i}{i}H(c\vc y^{\vc i}).
\]
For $y$ generated by the check update, $P_c(y)/A$ is the usual
LDPC potential (negative trial entropy)~\cite[Def.~20, Rem.~21]{KYMP14}.
For erasure messages on the BEC, the potential equals the signed
area between the inverse check update and the variable update,
\[
 P_{\er_p}(\er_t)=\int_0^t[\psi(u)-p\lambda(u)]\di u.
\]
On any channel, the initial messages $\er_1$ convey no information.
Since $\sum_jh_j=1$ and $H(c\vc\er_1^{\vc i})=p$, we have
$P_c(\er_1)=J-pA=A\Delta$. At perfect decoding, $P_c(\er_0)=0$.
\begin{lemma}\label{lem:potential}
Suppose BP succeeds. Then $P_c(y)\ge0$ for every BMS message
distribution $y$. Interpolate linearly between successive check-message distributions.
Along this path the mean squared reliability $v=m_1(y)$ increases
from zero to one and the potential decreases from $A\Delta$ to zero.
Let $y_v$ be the check-message distribution at $v$ and $x_v$ its
variable update. With $f(v)=d_1(x_v)$ and $G(v)=\psi(1-v)$, we have
\begin{equation}\label{eq:cost}
 d_j(x_v)\le\psi(d_j(y_v))\quad(j\ge1),\qquad
 h_1\int_0^1[G(v)-f(v)]\di v\le A\Delta.
\end{equation}
\end{lemma}
\begin{proof}
For any update $y\to x\to y'$, let $\tilde y_s=(1-s)y+sy'$,
$0\le s\le1$. The variable update at degree $i$ is
$x_{i,s}=c\vc\tilde y_s^{\vc(i-1)}$, so
$\tilde x_s=\sum_i\lambda_i x_{i,s}$. Since $H$ is linear in the message distribution and $\vc$ is linear
in each input, differentiating the $i$ copies of $\tilde y_s$ gives
$i$ identical terms, cancelling the factor $1/i$. Thus
\begin{align*}
 \frac{d}{ds}\sum_i\frac{\lambda_i}{i}H(c\vc\tilde y_s^{\vc i})
 &=\sum_i\lambda_i\big[H(x_{i,s}\vc y')-H(x_{i,s}\vc y)\big]\\
 &=H(\tilde x_s\vc y')-H(\tilde x_s\vc y)\\
 &=\sum_j h_jd_j(\tilde x_s)\big[d_j(y')-d_j(y)\big],
\end{align*}
where the last step uses the expansion of $H(x\vc y)$ in defects.
For the check term, $Q'=\psi$ by definition and
$\frac{d}{ds}d_j(\tilde y_s)=d_j(y')-d_j(y)$. Subtracting gives
\[
 \frac{d}{ds}P_c(\tilde y_s)=\sum_jh_j
 [\psi(d_j(\tilde y_s))-d_j(\tilde x_s)]
 [d_j(y')-d_j(y)].
\]
The summable bounds $h_j$ and $\lambda_i$ justify termwise differentiation.

\topic{Nonnegativity of the potential}
Every minimizer of $P_c$ is a fixed point. Indeed, $d_j(x)\le d_j(c)<1$,
so $d_j(y')=F(d_j(x))<F(1)$. At $s=0$ the first bracket is $\psi(d_j(y))-d_j(x)$.
Since $d_j(y')=F(d_j(x))$, we have $d_j(x)=\psi(d_j(y'))$.
Thus the first bracket becomes $\psi(d_j(y))-\psi(d_j(y'))$. Since $\psi$ increases strictly up to
$F(1)$, each product is negative whenever the defect changes.

A minimum exists by continuity and compactness of the distributions
on $[0,1]$. At a minimum the right derivative must be nonnegative,
so all moments agree and $y=y'$. Since BP succeeds, the only fixed
point is perfect information, where $P_c=0$.

\topic{Area bound along density evolution}
Along decoding, $y'$ is at least as informative as $y$, with
$\tilde y_s$ between them. The variable update preserves this order, so
\[
 \psi(d_j(\tilde y_s))\ge\psi(d_j(y'))=d_j(x)\ge d_j(\tilde x_s).
\]
Writing $v=m_1(\tilde y_s)$, we have $\tilde y_s=y_v$ and
$\tilde x_s=x_v$. This proves the first inequality in~\eqref{eq:cost}.
Thus the first bracket is nonnegative and the second nonpositive.
Keeping only $j=1$ in the potential drop and using
$v=m_1(\tilde y_s)=1-d_1(\tilde y_s)$ gives
\[
 P_c(y)-P_c(y')\ge h_1\int_{m_1(y)}^{m_1(y')}[G(v)-f(v)]\di v.
\]
Summing over iterations gives~\eqref{eq:cost}, since
$P_c(\er_1)-P_c(\er_0)=J-pA=A\Delta$.
\end{proof}
\topic{Connection to the BEC area theorem}
On the BEC, $f(v)=p\lambda(1-v)$ and $G(v)=\psi(1-v)$ are the
variable and inverse check curves, respectively. The area between
them is exactly $A\Delta$. For general BMS channels,
Lemma~\ref{lem:potential} recovers a similar scalar picture along
density evolution. The variable curve lies below the inverse check
curve, and the area between them is at most $A\Delta/h_1$.
Thus, approaching capacity requires increasingly accurate matching
of the two curves.

\topic{Mean check degree}
Approaching capacity requires the variable and inverse check curves
to match increasingly closely in area. Let $r=m_1(c)$ and $u=1-r$.
Since every variable has access to the channel observation,
$f(v)\le u$. Thus wherever $G(v)>u$, a gap of at least $G(v)-u$
is unavoidable. At height $1-z$, $0<z<r$, this unavoidable region has width
$\rho(z)$, since $G(v)>1-z$ precisely when $v<\rho(z)$.
Integrating horizontally and applying~\eqref{eq:cost} gives
\begin{equation}\label{eq:parity}
 A\Delta\ge h_1\int_0^1(G(v)-u)_+\di v
 =h_1\int_0^r\rho(z)\di z=h_1J\,\E[r^{D_c}],
\end{equation}
where $\rho_i/i=J\Pr(D_c=i)$. By Jensen's inequality and
$J=(p+\Delta)A$,
\[
 r^{\dc}\le\E[r^{D_c}]\le\frac{\Delta}{h_1(p+\Delta)}.
\]
Taking logarithms yields the classical parity bound~\cite{Sason},
$\dc\ge(\ell-O(1))/\ln(1/r)$.

\begin{lemma}[Variable degrees]\label{lem:var}
Fix a channel and suppose $D_v\ge m\ge2$. If BP succeeds, then
uniformly in $m$,
\[
 \dv\asymp\dc\gtrsim m\ell,\qquad
 V_v\gtrsim\frac1{\Delta\ell^2},\qquad
 N\gtrsim\frac{\dc}{\Delta\ell}\gtrsim\frac m\Delta.
\]
Moreover, for some $b>0$ independent of $m$,
\[
 \Pr(D_v\ge k)\gtrsim 1/k\quad(1\le k\le b/\Delta),\qquad
 \E D_v^2\lesssim N^2\Delta.
\]
If $N=O(1/\Delta)$, then $\Pr(D_v\ge k)\asymp1/k$ on this range
and $V_v\asymp1/(\Delta\ell^2)$.
\end{lemma}
\begin{proof}
Recall that $r=m_1(c)$ is the mean squared channel reliability
and $u=1-r$ is the channel uncertainty. The parity bound
$\E[r^{D_c}]\lesssim\Delta$ from~\eqref{eq:parity} gives
$\dc\gtrsim\ell$, hence $\dv=(p+\Delta)\dc\gtrsim\ell$.
The area comparison below will strengthen both bounds by a factor of $m$.

\topic{Variable second moment}
Let $f_i(v)=d_1(c\vc y_v^{\vc(i-1)})$ be the outgoing uncertainty
at a degree-$i$ variable. By~\eqref{eq:combine}, each of the $i-1$
incoming messages reduces uncertainty by at most $v$ and, until
the uncertainty halves, by at least $u^2v/4$. Thus
\[
 \min\{(i-1)u^2v/4,u/2\}\le u-f_i(v)\le\min\{(i-1)v,u\}.
\]
Since $u$ is fixed and $i\ge2$, $u-f_i(v)\asymp\min(iv,1)$.
If $\lambda'(1)=\infty$, the bound on $V_v$ is immediate.
Otherwise, averaging the upper bound on the gain over edges and using
$\lambda'(1)=\sum_i(i-1)\lambda_i$ and~\eqref{eq:cost} gives
\[
 u-\lambda'(1)v\le f(v)=\sum_i\lambda_i f_i(v)\le G(v).
\]
To eliminate the inverse check curve, take $v=\rho(t)$.
Since $G(\rho(t))=1-t$ and $u=1-r$, we get
$\lambda'(1)\rho(t)\ge t-r$. Integrating from $r$ to $s=r+1/\ell$ gives
\[
 \frac1{2\ell^2}\le\lambda'(1)\int_r^s\rho(t)\di t
 \le\lambda'(1)\int_0^s\rho(t)\di t
 =\lambda'(1)J\E[s^{D_c}].
\]
To apply the parity bound, write $s=r^a$ with $a=\ln s/\ln r\in(0,1)$.
By concavity of $x^a$,
\[
 \E[s^{D_c}]=\E[(r^{D_c})^a]\le(\E[r^{D_c}])^a
 \lesssim\Delta^a=\Delta e^{(1-a)\ell}\lesssim\Delta,
\]
since $1-a=\ln(s/r)/\ln(1/r)=O(1/\ell)$.
As $J\lambda'(1)\le A(1+\lambda'(1))=V_v$, we conclude that
$V_v\gtrsim1/(\Delta\ell^2)$.

\topic{Comparing areas}
To bound the mean degrees and the variable degree tail, we first
relate the two degree distributions using~\eqref{eq:cost}.
Fix $v$ and let $B_h$ be the area between a decreasing curve $h$
and the horizontal line at height $h(v)$ on $[0,v]$. Thus
\[
 B_h=\int_0^v[h(t)-h(v)]\di t=\int_0^v h(t)\di t-vh(v).
\]
Let $E_1,E_2$ be the areas between $G$ and $f$ on the two halves
of $[0,v]$. By~\eqref{eq:cost}, $G\ge f$ and
$E_1+E_2\le E:=A\Delta/h_1$. Hence
\[
 B_G-B_f=E_1+E_2-v[G(v)-f(v)]\le E.
\]
For a lower bound, we eliminate the endpoint term by subtracting
the area over the second half from that over the first.
The two rectangles of height $h(v)$ cancel, leaving
\[
 L_h=\int_0^{v/2}[h(t)-h(t+v/2)]\di t.
\]
Thus $|L_G-L_f|=|E_1-E_2|\le E$. Since $L_G\le B_G$, we obtain
\[
 L_f-E\le B_G\le B_f+E.
\]

On the check side, let $z=1-G(v)$ and $S_c(v)=\E[z^{D_c}]$.
Integrating horizontally as in~\eqref{eq:parity} gives
$B_G=\int_0^z\rho(t)\di t=JS_c(v)$.

On the variable side, $f_i(t)\le u$ gives
$B_{f_i}\le v[u-f_i(v)]\le iv^2$.
A second bound follows because Bhattacharyya parameters multiply
at a variable node. Since $d_1\le H\le\bh$ and
$\bh(y_t)\le\sqrt{1-t}$,
\[
 f_i(t)\le\bh(c)\bh(y_t)^{i-1}\le(1-t)^{(i-1)/2},
 \qquad B_{f_i}\le\int_0^1 f_i(t)\di t\le\frac2{i+1}.
\]
For the lower bound, recall that $u-f_i(t+v/2)\gtrsim\min(iv,1)$.
For $0\le t\le c_0\min(v,1/i)$, the gain $u-f_i(t)\le it$
is at most half as large if $c_0$ is small enough.
Subtracting the gains and integrating over this interval gives
\[
 L_{f_i}\gtrsim\min(v,1/i)\min(iv,1)=\min(iv^2,1/i).
\]
Since $L_{f_i}\le B_{f_i}$, averaging with
$\lambda_i=Ai\Pr(D_v=i)$ yields
\[
 L_f\asymp B_f\asymp A S_v(v),\qquad
 S_v(v)=\E\min(v^2D_v^2,1).
\]
Substituting into the bounds on $B_G=JS_c(v)$ and using
$J\asymp A$ gives $\Delta+S_v(v)\asymp\Delta+S_c(v)$.

\topic{Effect of the minimum degree}
Since $D_v\ge m$, we have $S_v(1/m)=\E\min\{(D_v/m)^2,1\}=1$.
The area comparison therefore gives $S_c(1/m)\gtrsim1$
for small $\Delta$, uniformly in $m$.

To bound $S_c(v)=\E[z^{D_c}]$ from above, choose
$q=\ell/(2\ln(1/r))$ so that $r^q=\sqrt\Delta$.
Checks of degree below $q$ are rare, since by~\eqref{eq:parity}
\[
 \sqrt\Delta\,\Pr(D_c<q)\le\E[r^{D_c}]\lesssim\Delta.
\]
For $D_c\ge q$, we have $z^{D_c}\le D_c z^{D_c}/q$.
Splitting at $q$ and using $\rho_i=Ji\Pr(D_c=i)$ gives
\[
 S_c(v)\le\Pr(D_c<q)+\frac{\E[D_c z^{D_c}]}{q}
 =\Pr(D_c<q)+\frac{z\rho(z)}{Jq}
 \lesssim\sqrt\Delta+\frac{v}{J\ell},
\]
where $z\rho(z)\le v$ since either $\rho(z)=v$ or $z=0$.
Taking $v=1/m$ and recalling $J=1/\dc$, we obtain
\[
 1\lesssim S_c(1/m)\lesssim\sqrt\Delta+\frac{\dc}{m\ell}.
\]
Thus $\dc\gtrsim m\ell$ and $\dv=(p+\Delta)\dc\gtrsim m\ell$.

\topic{The variable degree tail}
For $v\ge\rho(r)$, let $z_v=1-G(v)$ be the input reliability
a check needs to produce output reliability $v$, so $\rho(z_v)=v$.
Weighting each check degree $i$ by $z^i$ gives the mean
\[
 M(z)=\frac{\E[D_c z^{D_c}]}{\E[z^{D_c}]}.
\]
As $z$ decreases, larger degrees lose more weight, so $M(z)$
cannot increase. Since $J\E[D_c z_v^{D_c}]=z_v v$, we have
$S_c(v)=z_v v/(JM(z_v))$. Thus for $\rho(r)\le w\le v$,
\[
 \frac{S_c(w)}{S_c(v)}
 =\frac wv\frac{z_w}{z_v}\frac{M(z_v)}{M(z_w)}
 \ge r\frac wv,
\]
since $r\le z_w\le z_v\le1$.
For $w<\rho(r)$, $(w/v)S_c(v)\lesssim S_c(\rho(r))\lesssim\Delta$
by the same bound at $\rho(r)$, monotonicity and~\eqref{eq:parity}.
Comparing areas at both endpoints now gives, for $0<w\le v\le1$,
\[
 \Delta+S_v(w)\asymp\Delta+S_c(w)
 \gtrsim\frac wv(\Delta+S_c(v))
 \asymp\frac wv(\Delta+S_v(v)).
\]

Take $w=\epsilon v$ with $0<\epsilon<1$.
In $S_v(\epsilon v)$, degrees below $1/v$ retain exactly an
$\epsilon^2$ fraction of their contribution to $S_v(v)$.
Each remaining degree contributes at most one. Thus for some $a>0$,
\[
 a\epsilon S_v(v)-\Delta\le S_v(\epsilon v)
 \le\epsilon^2 S_v(v)+\Pr(D_v\ge1/v).
\]
Fix $\epsilon<a/2$. Rearranging and using
$\Pr(D_v\ge1/v)\le S_v(v)$ gives
\[
 \Delta+\Pr(D_v\ge1/v)\asymp\Delta+S_v(v)\gtrsim v,
\]
where the last bound compares $v$ with $1$ and uses $S_v(1)=1$.
Taking $v=1/k$ gives the tail bound for $k\le b/\Delta$ with $b$ small.

For finite $N$, choose $v_0=1/(2N)$. No variable has degree
$1/v_0=2N$ or higher, so $S_v(v_0)\lesssim\Delta$.
Since $v_0D_v\le1/2$, we have $S_v(v_0)=\E[D_v^2]/(4N^2)$.
Combining this with the lower bound on $V_v$ gives
\[
 N^2\Delta\gtrsim\E[D_v^2]=V_v\dv^2
 \gtrsim\frac{\dc^2}{\Delta\ell^2},
 \qquad N\gtrsim\frac{\dc}{\Delta\ell}\gtrsim\frac m\Delta.
\]
If $N=O(1/\Delta)$, then $V_v\lesssim N^2\Delta/\dv^2
\lesssim1/(\Delta\ell^2)$. Taking $w=v_0$ in the area comparison
gives $\Pr(D_v\ge1/v)\le S_v(v)\lesssim N\Delta v=O(v)$
for $v\ge v_0$, proving the matching upper tail bound.
\end{proof}

\topic{Why curve matching requires large variable degrees}
Early in decoding, check messages are weak and small-degree
variables contribute little to $S_v$. Yet as reliability increases
from $\epsilon v$ to $v$, the contribution of every degree below
$1/v$ grows by a factor of $1/\epsilon^2$. This large relative
growth reflects its small initial contribution. Curve matching,
however, allows $\Delta+S_v$ to grow by at most a constant times
$1/\epsilon$. Large-degree variables are therefore essential.
They contribute substantially even at low reliability and their
contributions saturate earlier. Since matching is required
throughout decoding, this forces a substantial degree tail at
every threshold up to order $1/\Delta$.

\section{Check degrees on one channel}\label{sec:single}
We derive the lower bounds on $V_c$ and $K/\dc$ from a single
inequality. On the BEC we prove it for ensembles without degree-two
variables. On every non-erasure BMS channel we allow degree two.

\topic{Variables of degree three and above}
Along the interpolated path of Lemma~\ref{lem:potential}, let
$t=d_1(y)=1-v$ be the incoming first defect and $d_1(x)$ the
first defect after the variable update.
Near perfect decoding, $t$ is small.
By~\eqref{eq:cost} with $j=1$ and repeated application
of~\eqref{eq:combine} to the $i-1$ incoming messages,
\[
 \psi(t)\ge d_1(x)\ge d_1(c)\sum_i\lambda_i t^{i-1}
 =d_1(c)\lambda(t).
\]

Recall that $\alpha=\rho'(1)$ is the mean number of other edges
at a check reached along a random edge. We may assume $\alpha<\infty$,
since otherwise $V_c=K=\infty$. The check update
$F(t)=1-\rho(1-t)$ has slope $\alpha$ at zero. By concavity,
$F(t)\le\alpha t$, so the scaled inverse check curve satisfies
$\alpha\psi(t)\ge t$ for $t\le F(1)$. For $t>F(1)$ this also
holds since $\psi(t)=1$ and $\alpha\ge1$.

In $\alpha\lambda(t)$, separate the linear term $\alpha\lambda_2t$
from the contribution of degrees three and above.
Let
\[
 f_+(t)=\alpha\sum_{i\ge3}\lambda_i t^{i-1},\qquad
 s=\max\{0<t\le1/2:f_+(t)\le t\}.
\]
Since $f_+(t)/t^2=\alpha(\lambda_3+\lambda_4t+\cdots)$ is
nondecreasing, $f_+(t)\le(t/s)^2 f_+(s)\le t^2/s$ for $0\le t\le s$.

On the BEC without degree-two variables, the scaled variable curve
satisfies $\alpha p\lambda(t)=pf_+(t)\le pt^2/s$ on $[0,s]$.
The area between the two scaled curves is therefore at least
$s^2/6$ on this interval, while their total area gap is $\alpha A\Delta$.
On non-erasure channels, we use the potential to handle degree-two
variables. In both cases, we prove below that successful BP requires
\begin{equation}\label{eq:scale}
 s^2\lesssim\alpha A\Delta\asymp V_c\Delta.
\end{equation}
Here $\alpha\ge\dc-1\ge1$, $V_c=J(1+\alpha)$ and $J=(p+\Delta)A$.

\topic{Lower bounds on check degrees}
We use~\eqref{eq:scale} to prove the lower bounds on $V_c$ and
$K/\dc$ in Theorem~\ref{th:bec} for $r\ge2$ and
Theorem~\ref{th:single}. The key is to bound $s$ from below.

\textit{Maximum check degree.}
Suppose $K$ is finite. Let $k=K-1$ and $t_0=\alpha/(2k)\le1/2$.
The choice of $t_0$ guarantees that the scaled inverse check curve
stays close to the diagonal. Indeed, for input uncertainty
$a\le1/k$ and any number $j\le k$ of other inputs,
$ja/2\le1-(1-a)^j\le ja$.
Averaging gives $\alpha a/2\le F(a)\le\alpha a$.
Since $F(1/k)\ge t_0$, inversion gives
\[
 t\le\alpha\psi(t)\le2t\qquad(0\le t\le t_0).
\]
Thus $f_+(t_0)\le\alpha\psi(t_0)/d_1(c)\le Ct_0$ with
$C=2/d_1(c)$. Since $f_+(t)/t^2$ is nondecreasing,
$f_+(t_0/C)\le f_+(t_0)/C^2\le t_0/C$, so $s\ge t_0/C$.
Using~\eqref{eq:scale} and $\alpha\asymp V_c\dc$, we obtain
\[
 \frac{\alpha}{K}\lesssim s\lesssim\sqrt{V_c\Delta},
 \qquad \frac K{\dc}\gtrsim\sqrt{\frac{V_c}{\Delta}}.
\]

\textit{Check irregularity.}
Suppose each variable has degree two or at least $r+1$, with $r\ge2$.
For $t\le1/2$, $it^{i-1}$ decreases with $i\ge3$, so
\[
 f_+(t)=\alpha A\sum_{i\ge r+1}i\Pr(D_v=i)t^{i-1}
 \le(r+1)\alpha A t^r.
\]
The right side is at most $t$ when $(r+1)\alpha A t^{r-1}\le1$.
Since $\alpha A\asymp V_c$, this gives
$s\gtrsim V_c^{-1/(r-1)}$ uniformly in $r$.
Combining with~\eqref{eq:scale} gives
$V_c^{-2/(r-1)}\lesssim V_c\Delta$, whence
\[
 V_c\gtrsim\Delta^{-(r-1)/(r+1)},\qquad
 K/\dc\gtrsim\Delta^{-r/(r+1)}.
\]
Both lower bounds are of order $1/\Delta$ for $r\gtrsim\ell$.

\textit{Attaining the bounds.}
Take $r=2$ for Theorem~\ref{th:single}. Attaining either order
forces $V_c=O(\Delta^{-1/3})$ and hence $s=O(\Delta^{1/3})$.
Thus $s<1/2$ for small $\Delta$, so $f_+(s)=s$. Separating degree
three and applying the preceding estimate to degrees four and above gives
\[
 1=\frac{f_+(s)}s=\alpha\lambda_3s+O(V_cs^2).
\]
Since $V_cs^2=o(1)$ and $\alpha As=O(1)$, we must have
$\Pr(D_v=3)=\lambda_3/(3A)\gtrsim1$.

\topic{Why curve matching requires large and irregular check degrees}
Near perfect decoding, the inverse check curve is approximately
linear, $\psi(t)\sim t/\alpha$, where $t=d_1(y)$. On the BEC,
a degree-three variable has outgoing first defect $pt^2$.
On a general BMS channel, $d_1(c)t^2$ is only a lower bound.
For example, two incoming BSC messages of first defect $t>0$
combine to give $t/(2-t)$. Adding the channel observation leaves
a first defect of at least $d_1(c)t/(2-t)$ by~\eqref{eq:combine}.

Check irregularity and maximum check degree help in different ways.
At fixed mean check degree, increasing $V_c$ increases
$\alpha=V_c\dc-1$, flattening the inverse check curve near zero.
At fixed $\alpha$, increasing $K$ shortens the interval
$[0,t_0]$ over which approximate linearity is guaranteed,
allowing the curve to bend earlier.

On general BMS channels, the potential accounts for the mismatch
across all defects. As we show below, on non-erasure channels
even the maximum contribution from degree two permitted by
stability leaves a mismatch. Among the remaining degrees,
degree-three variables combine the fewest observations and
therefore retain the most conditional entropy. Since this entropy
is subtracted in the potential, they contribute the most per
variable towards closing the gap.

Near perfect decoding, the contribution available from degrees
four and above becomes too small to compensate for a vanishing
fraction of degree-three variables without making the checks
even more irregular. Thus a positive fraction of degree-three
variables is necessary to attain the optimal check-degree bounds.

\subsection{The erasure channel}\label{sec:bec}
We complete the proof of Theorem~\ref{th:bec}.
We first prove~\eqref{eq:scale} when $\lambda_2=0$, then derive
the general stability bound and construct ensembles attaining
all five orders.

One BP iteration maps the check-to-variable erasure probability
$t$ to $F(p\lambda(t))$. Successful decoding requires
$F(p\lambda(t))<t$ for every $t>0$. Thus the variable curve lies
below the inverse check curve, and the area between them is
\begin{equation}\label{eq:area}
 p\lambda(t)\le\psi(t),\qquad
 \int_0^1[\psi(t)-p\lambda(t)]\di t=J-pA=A\Delta.
\end{equation}
Assume $\alpha<\infty$. By concavity of $F$, $\alpha\psi(t)\ge t$.

\topic{Without degree-two variables}
If $\lambda_2=0$, then $\alpha p\lambda(t)=pf_+(t)\le pt^2/s$
on $[0,s]$. The area between the diagonal and this quadratic gives
\[
 \alpha A\Delta\ge\int_0^s\left(t-\frac{pt^2}{s}\right)\di t
 =\frac{s^2}{2}-\frac{ps^2}{3}\ge\frac{s^2}{6},
\]
proving~\eqref{eq:scale}.

\topic{Stability and check irregularity}
In general, let $b=p\lambda_2\alpha$ be the slope of the BP update
at zero. Successful decoding requires $b\le1$.
For $t\le1/2$, the bound on $f_+$ with $r=2$ and $p\alpha A\le V_c$
give
\[
 \alpha p\lambda(t)=bt+pf_+(t)\le bt+3V_ct^2.
\]
Up to $t_*=(1-b)/(6V_c)$, the quadratic term can offset at most
half of the linear gap $(1-b)t$. Hence
\[
 \alpha A\Delta\ge\int_0^{t_*}\frac{(1-b)t}{2}\di t
 =\frac{(1-b)^3}{144V_c^2}.
\]
Since $\alpha A\asymp V_c$, we obtain
$0\le1-p\lambda_2\alpha\lesssim V_c\Delta^{1/3}$.
Thus bounded check irregularity forces the stability condition
to approach equality as the gap vanishes.

\phantomsection\label{bec:construction}\topic{Matching construction}
We now attain all five orders in Theorem~\ref{th:bec}.
For integers $d\to\infty$, start with the inverse check curve
$1-(1-t)^{1/d}$ of regular degree-$(d+1)$ checks. Replacing $t$ by
$t^r$ makes the first power $r$, giving minimum variable degree $r+1$.
The resulting curve and its matching check distribution are
\[
 f(t)=1-(1-t^r)^{1/d},\qquad \rho_*(z)=1-(1-z^d)^{1/r},
 \qquad F_*(x)=1-\rho_*(1-x)=f^{-1}(x).
\]
Both series have nonnegative coefficients. Exact matching gives
$\int f=\int\rho_*$ but leaves decoding stalled, since $f(F_*(x))=x$.

To form $p\lambda$, retain the lowest powers of $f$ until their
coefficients sum to $p$, taking only the required fraction of the
last coefficient at power $rn$. Thus $N=rn+1$.
To form $\rho$, move all mass above power $dM$ in $\rho_*$ to
power $dM$. This preserves $\rho(1)=1$ and gives $\rho\ge\rho_*$,
hence $F\le F_*$. Since $p\lambda(t)<f(t)$ for $t>0$,
\[
 p\lambda(F(x))\le p\lambda(F_*(x))<f(F_*(x))=x\qquad(x>0).
\]
Hence BP succeeds.

\topic{Choosing the check cutoff}
Truncating $f$ lowers the variable curve, while capping check degrees
raises the inverse check curve. Since $\int f=\int\rho_*$,
\[
 A\Delta=J-pA
 =\underbrace{\int(f-p\lambda)}_{\text{variable truncation}}
 +\underbrace{\left(J-\int\rho_*\right)}_{\text{check truncation}}.
\]
The first term is fixed by $p$ and $d$ for a given $r$.
We choose $M$ to keep the maximum check degree small while making
the second term at most of the same order as the first.

Let $T_k(a)$ be the coefficient mass of $1-(1-z)^a$ beyond power $k$,
with $T_0(a)=1$. The binomial expansion gives coefficient
$aT_{i-1}(a)/i$ at power $i$. Thus for $0<a\le1/2$ and $k\ge1$,
\[
 T_k(a)=\prod_{j=1}^k(1-a/j)=k^{-a}e^{O(a)},
\]
where the estimate follows by taking logarithms.
Since $T_n(1/d)\le1-p<T_{n-1}(1/d)$, we get $n\asymp(1-p)^{-d}$.
The coefficient of $t^{ri}$ in $f$ is $T_{i-1}(1/d)/(di)$,
at most $1/(di)$ and of this order for $i\le2n$.
Integrating divides it by $ri+1$, so
\[
 \int(f-p\lambda)\asymp\frac1{dr}\sum_{i>n}\frac1{i^2}
 \asymp\frac1{drn},
\]
where $n<i\le2n$ suffices for the lower bound.

For $r\ge2$, the mass moved to power $dM$ is $T_M(1/r)$, so
\[
 J-\int\rho_*\le\frac{T_M(1/r)}{dM+1}
 \lesssim\frac1{dM^{1+1/r}}.
\]
Balancing this bound with $1/(drn)$ gives $M^{1+1/r}\asymp rn$.
We take $M=\lceil(rn/2)^{r/(r+1)}\rceil$, so $K=dM+1$.
For $r=1$, $\rho(z)=z^d$ is unchanged.

\topic{Degree bounds}
The coefficient estimates give $A\asymp1/(dr)$ and
$\lambda'(1)\asymp rn/d$. Thus $\Delta\asymp1/n$, $d\asymp\ell$
and $J=(p+\Delta)A\asymp A$, giving
\[
 \dc\asymp r\ell,\qquad N\asymp r/\Delta,\qquad
 V_v=A(1+\lambda'(1))\asymp1/(\Delta\ell^2).
\]
For $r\ge2$, summing the tails gives
$\alpha=d\sum_{k=0}^{M-1}T_k(1/r)\asymp dM^{1-1/r}$.
Since $M/r\asymp n^{r/(r+1)}$ uniformly in $r$,
\[
 V_c=J(1+\alpha)\asymp\frac{M^{1-1/r}}r
 \asymp\Delta^{-(r-1)/(r+1)},\qquad
 \frac K{\dc}\asymp\frac Mr\asymp\Delta^{-r/(r+1)}.
\]
For $r=1$, regular checks give $V_c=K/\dc=1$.

\begin{proposition}[Effect of the minimum variable degree on the mean check degree]
\label{prop:price}
On the BEC, fix an integer $r\ge1$ and require $D_v\ge r+1$.
Let $q=\ell/\ln(1/(1-p))$ be the leading term in the parity bound.
When $r=1$, regular checks attain $\dc\sim q$.
For $r\ge2$, successful BP requires
\[
 \liminf_{\Delta\downarrow0}\frac{\dc}{q}
 \ge\frac{r(r+1)}{3r-1}.
\]
For $r=2$, the lower bound improves from $1.20$ to $1.24$.
A modified pair of matching curves achieves $\dc/q\to1.26993\ldots$
while attaining all five orders in Theorem~\ref{th:bec}.
\end{proposition}
\noindent
Thus excluding degree-two variables increases the leading constant
in the mean check degree by at least $24\%$, and an increase of
less than $27\%$ suffices. The proof is in Appendix~\ref{app:refine}.

\subsection{Non-erasure channels}
We prove~\eqref{eq:scale}, $s^2\lesssim\alpha A\Delta$, for every
fixed non-erasure BMS channel, even when degree-two variables
are allowed. Can their linear contribution eliminate the
mismatch near perfect decoding?

The answer is no. We use Fourier analysis to show that even
at the stability limit, degree-two variables leave a mismatch.
We then examine the potential at one point near the end of
decoding to quantify how much of this mismatch remains after
accounting for all higher degrees. This yields the check-degree
lower bounds in Theorem~\ref{th:single}.

\topic{Combining messages in Fourier coordinates}
Let $y_Z$ be the distribution of $Z$ given input zero. Weight
each finite half-log-likelihood $z$ by $e^{-z}$. By BMS symmetry,
the resulting measure $\di\nu_y(z)=e^{-z}y_Z(\di z)$ is even.
Define
\[
 \bh_\omega(y)=\int\cos(\omega z)\di\nu_y(z),\qquad
 \bh_0(y)=\bh(y).
\]
Combining independent observations adds their half-log-likelihoods.
Since $e^{-(z_1+z_2)}=e^{-z_1}e^{-z_2}$, the measures convolve and
$\bh_\omega(x\vc y)=\bh_\omega(x)\bh_\omega(y)$.

Entropy is a weighted average of these transforms,
\begin{equation}\label{eq:fourier}
 H(y)=\int\bh_\omega(y)\di\spectral,\qquad
 \di\spectral=\frac{\di\omega}
 {2(1+\omega^2)\ln2\,\cosh(\pi\omega/2)}.
\end{equation}
Indeed, let $b(z)=h_{\rm b}(1/(1+e^{2z}))$ be the posterior binary
entropy. Since $b$ and $\nu_y$ are even,
\[
 H(y)=\int b(z)e^z\di\nu_y(z)
     =\int g(z)\di\nu_y(z),\qquad g(z)=b(z)\cosh z.
\]
Differentiating twice gives $g-g''=\sech z/\ln2$. By the standard
Fourier transform of $\sech z$,
$(1+\omega^2)\widehat g(\omega)=\pi/(\ln2\,\cosh(\pi\omega/2))$.
Fourier inversion gives
$g(z)=\int\cos(\omega z)\di\spectral$, yielding~\eqref{eq:fourier}.

\topic{Why degree two falls short even at the stability limit}
To isolate the quadratic term of the potential, mix any $y$ with
perfect information, $y_\beta=\beta y+(1-\beta)\er_0$.
Then $d_j(y_\beta)=\beta d_j(y)$, and the degree-$i$ entropy term
is multiplied by $\beta^i$ since one perfect observation suffices.
Dividing by $\beta^2$ and letting $\beta\downarrow0$ removes all
variable terms of degree three and above. Since $Q(u)\sim u^2/(2\alpha)$,
Lemma~\ref{lem:potential} gives
\[
 0\le\lim_{\beta\downarrow0}\frac{2\alpha P_c(y_\beta)}{\beta^2}
 =H(\y2)-\alpha\lambda_2 H(c\vc\y2)
 =\int B(\omega)\bh_\omega(y)^2\di\spectral,
\]
where $B(\omega)=1-\alpha\lambda_2\bh_\omega(c)$.

To test $B$ at zero, choose $Z\sim\mathcal N(L^2,L^2)$. Then
$\bh_\omega(y)/\bh(y)=e^{-L^2\omega^2/2}$, so the normalized
weights concentrate at zero as $L\to\infty$. Thus $B(0)\ge0$,
the stability condition $\alpha\lambda_2\bh(c)\le1$~\cite{RSU01}.
Since $\bh_\omega(c)\le\bh(c)$, $B(\omega)\ge0$ everywhere.

For a non-erasure channel, $\int z^2\di\nu_c(z)=\E_c[Z^2\sech Z]$
is finite and positive. Hence
\[
 \bh(c)-\bh_\omega(c)
 =\int[1-\cos(\omega z)]\di\nu_c(z)
 \sim\frac{\omega^2}{2}\int z^2\di\nu_c(z).
\]
Near zero, $\bh_\omega(c)>0$, so stability gives
$B(\omega)\ge1-\bh_\omega(c)/\bh(c)\gtrsim\omega^2$
even when $B(0)=0$.
On the BEC, $\bh_\omega(c)=\bh(c)$ for every $\omega$.

\topic{Why one message suffices}
Along the interpolated decoding path of Lemma~\ref{lem:potential},
$P_c(y)\le A\Delta$ and $\bh(y)$ decreases from one to zero.
Choose $y$ with $\tau=\bh(y)=\eta s$ for a small fixed $\eta>0$.
Recall that $t=d_1(y)$ and $t\le\tau\le\sqrt t$.
It suffices to show $\alpha P_c(y)\gtrsim s^2$ at this one point.

A degree-three variable uses two incoming messages for its outgoing
message, whose Bhattacharyya parameter is $\bh(c)\tau^2$.
The potential uses all three, so $H(c\vc\y3)\le\bh(c)\tau^3$.
In general, $H\le\bh$ gives $H(c\vc\y i)\le\bh(c)\tau^i$.
Stability therefore bounds the degree-two term in $\alpha P_c(y)$
by $\tau^2/2$. For higher degrees, $f_+(u)\le u^2/s$ for every
$0\le u\le s$, so at $u=\tau$,
\[
 \alpha\sum_{i\ge3}\frac{\lambda_i}{i}H(c\vc\y i)
 \le\alpha\sum_{i\ge3}\lambda_i \tau^i
 =\tau f_+(\tau)\le \tau^3/s=\eta \tau^2.
\]
Integrating $\alpha\psi(u)\ge u$ gives $\alpha Q(u)\ge u^2/2$.
Since $\sum_jh_jd_j(y)^2=H(\y2)$, the potential satisfies
\[
 \alpha P_c(y)\ge
 \tfrac12\int B(\omega)\bh_\omega(y)^2\di\spectral-\eta \tau^2.
\]

\topic{How much mismatch remains}
The integral could be small if $\bh_\omega(y)$ fell too rapidly
from its value $\tau$ at zero. To obtain a lower bound of order $\tau^2$,
it suffices to keep $\bh_\omega(y)\ge \tau/2$ on an interval around
zero whose width is independent of $\Delta$.

If $\alpha P_c(y)>\tau^2=\eta^2s^2$, we are done. Otherwise the
check contribution $\alpha\sum_jh_jQ(d_j(y))$ is $O(\tau^2)$ by the
bounds on the variable terms. We also have $\alpha Q(u)\gtrsim u^3/s$.
For $u\le2s$ this follows from $\alpha Q(u)\ge u^2/2$.
For $u>2s$ we have $f_+(s)=s$, so $f_+(a)\ge a^2/s$ for $a\ge s$.
The bound follows by integrating $\alpha\psi(a)\ge d_1(c)f_+(a)$
over $[u/2,u]$.
Applying the cubic bound to each defect gives
\[
 S_3:=\sum_jh_jd_j(y)^3\lesssim s\tau^2=\tau^3/\eta.
\]

To control the drop in $\bh_\omega(y)$, we bound the second moment
of $\nu_y$. For $u\ge0$ choose $j=\lceil e^{2u}\rceil$. On $|Z|\le u$,
$\tanh^{2j}Z\le(1-e^{-2u})^j\le e^{-1}$, so
\[
 (1-e^{-1})\Pr_y(|Z|\le u)\le d_j(y).
\]
Since $d_i(y)$ increases with $i$ and $h_i\asymp i^{-2}$,
$S_3\ge d_j(y)^3\sum_{i\ge j}h_i\gtrsim d_j(y)^3/j$.
Thus $\Pr_y(|Z|\le u)\lesssim e^{2u/3}S_3^{1/3}$.
On $k\le|Z|<k+1$, $\sech Z\le2e^{-k}$. Summing gives
\[
 \int z^2\di\nu_y(z)=\E_y[Z^2\sech Z]
 \lesssim S_3^{1/3}\sum_{k\ge0}(k+1)^2e^{-k/3}
 \lesssim \tau\eta^{-1/3}.
\]
Consequently,
\[
 \tau-\bh_\omega(y)=\int[1-\cos(\omega z)]\di\nu_y(z)
 \le\frac{\omega^2}{2}\int z^2\di\nu_y(z)
 \lesssim\omega^2\tau\eta^{-1/3}.
\]
Thus $\bh_\omega(y)\ge \tau/2$ for $|\omega|\le c_0\eta^{1/6}$.
There $B(\omega)\gtrsim\omega^2$ and the density of $\spectral$
is bounded below. Integrating over this interval gives
\[
 \alpha A\Delta\ge\alpha P_c(y)
 \ge C \tau^2\int_0^{c_0\eta^{1/6}}\omega^2\di\omega-\eta \tau^2
 =(c_1\sqrt\eta-\eta)\tau^2.
\]
For sufficiently small fixed $\eta$, the mismatch left by degree
two exceeds what higher degrees can offset. Since $\tau=\eta s$,
this proves~\eqref{eq:scale}.

\topic{Consequences for Theorem~\ref{th:single}}
The bounds $s\gtrsim1/V_c$ and $s\gtrsim\alpha/K$ from the start
of this section now force $V_c\gtrsim\Delta^{-1/3}$ and
$K/\dc\gtrsim\Delta^{-2/3}$. Among degrees three and above, only
degree three contributes a quadratic term to $f_+$. As shown earlier,
attaining either order requires a positive fraction of degree-three
variables. Appendix~\ref{app:refine} completes the proof of
Theorem~\ref{th:single} by sharpening the leading constant
in the lower bound on $\dc$ and proving the claim on
capping check degrees.

\section{Two channels and universality}\label{sec:two}
We prove the lower bounds in Theorem~\ref{th:univ}. Recall that
$v$ is the mean squared reliability of a check-to-variable message
and that the area under the inverse check curve $G$ is
$J=\int_0^1G(v)\di v=1/\dc$.

Since $G$ is decreasing, $vG(v)$ is the area of a rectangle
of width $v$ and height $G(v)$ lying under the curve.
The key observation is that successful BP on both channels
forces even the largest such rectangle to occupy at most an
$O(\Delta)$ fraction of the total area,
\begin{equation}\label{eq:band}
 M_\rho:=\max_{0\le v\le1}vG(v)
 =\max_{0\le a\le1}a\rho(1-a)\lesssim J\Delta.
\end{equation}
The maxima agree since $G(\rho(1-a))=a$ and for $v\le\rho_1$
we have $vG(v)=v\le\rho_1$, the value at $a=1$.
We first derive the degree bounds from~\eqref{eq:band},
then prove it using the two-channel assumption.

\topic{Why the mean degree must grow exponentially}
Each doubling interval $[v,2v]\subseteq[0,1]$ contributes
at most
\[
 \int_v^{2v}G(u)\di u\le vG(v)\le M_\rho.
\]
Thus accumulating a fixed fraction of the total area requires
at least order $1/\Delta$ such intervals.

Since $G\le1$, the interval $[0,J/2]$ contains at most half
the total area. The remaining interval $[J/2,1]$ can be covered
by $\lceil\log_2(2/J)\rceil$ intervals obtained by successively
halving the reliability from one. Consequently,
\[
 \frac J2
 \le\int_{J/2}^1G(v)\di v
 \le M_\rho\left\lceil\log_2\frac2J\right\rceil
 \lesssim J\Delta\ln\frac2J.
\]
Cancelling $J$ and recalling that $J=1/\dc$ gives
$\ln\dc\gtrsim1/\Delta$.

\topic{Why both degree distributions must be irregular}
Recall that $F(a)=1-\rho(1-a)\le\alpha a$.
Taking $a=1/(2\alpha)$ gives $\rho(1-a)\ge1/2$, so
\[
 \frac1{4\alpha}\le M_\rho\lesssim J\Delta.
\]
Thus $V_c=J(1+\alpha)\gtrsim1/\Delta$, which also holds
if $\alpha=\infty$.

For either channel $c$, recall from the proof of
Lemma~\ref{lem:var} that
$\lambda'(1)\rho(z)\ge z-m_1(c)$.
Choose $z=(1+m_1(c))/2$. Then $z-m_1(c)=1-z$ stays bounded
away from zero, including for the fixed-rate BEC--BSC pair. Since
\[
 (1-z)\rho(z)\le M_\rho\lesssim J\Delta,
\]
we obtain $\lambda'(1)\gtrsim1/(J\Delta)$.
Thus $V_v=A(1+\lambda'(1))\gtrsim1/\Delta$, since
$J=(p+\Delta)A$.

Finally, the maximum degrees dominate the means seen from
an edge, giving
\[
 K\ge V_c\dc\gtrsim\dc/\Delta,\qquad
 N\ge V_v\dv\gtrsim\dc/\Delta.
\]

\topic{From the entropy difference to the potential difference}
Although the two channels have equal entropy, their remaining
entropies can differ after receiving the same additional
observation $z$. We quantify this difference to compare their
potentials.

Write $q=m_1$, $d=d_1$ and define the gap between the
first two moments by
\[
 g(z)=m_1(z)-m_2(z)=\E_z[U^2(1-U^2)].
\]
Thus $g(z)$ measures the presence of partially reliable
observations and vanishes for erasure messages.

Label the channels $b,c$ and let
$\beta_j=h_j[m_j(c)-m_j(b)]$.
Equal entropy gives $\sum_j\beta_j=0$.
The special channel pairs in Theorem~\ref{th:univ} allow us
to label them so that the $\beta_j$ change sign only once,
from negative to positive.

Indeed, if $c$ is the BEC, then $m_j(c)$ is constant in $j$,
whereas $m_j(b)$ is nonincreasing. If $b$ is the BSC, then
$m_j(b)^{1/j}$ is constant, whereas $m_j(c)^{1/j}$ is
nondecreasing by the power-mean inequality. Distinct channels
differ in some moment, so the zero sum forces both signs and
$\beta_1<0$. Order two revealed mixtures so their moment differences
are a positive multiple of those of the original pair.

Using the entropy expansion and $\sum_j\beta_j=0$, we obtain
\begin{equation}\label{eq:order}
\begin{aligned}
 H(b\vc z)-H(c\vc z)
 &=\sum_j\beta_j[1-m_j(z)]\\
 &=\sum_j\beta_j[m_2(z)-m_j(z)]\\
 &\ge-\beta_1g(z).
\end{aligned}
\end{equation}
Indeed, $\beta_1<0$, so $\sum_{j\ge2}\beta_j=-\beta_1>0$.
For $j\ge2$, the multipliers $m_2(z)-m_j(z)$ are nonnegative
and nondecreasing. Thus the positive coefficients receive
at least as much weight as the negative ones, making their
total contribution nonnegative.

Since the check contribution to the potential is identical
for both channels,~\eqref{eq:order} gives
\[
 P_c(y)-P_b(y)
 \ge-\beta_1\sum_i\frac{\lambda_i}{i}g(\y i).
\]
This holds for every BMS message distribution $y$, including
those outside the decoding trajectory. We exploit this freedom
below to select a test message that relates the potential
difference to the largest rectangle $M_\rho$.

\topic{How much of the moment gap survives at a variable node}
To lower-bound the potential difference obtained above, we need
to control $g(\y i)$ in terms of $g(y)$. Combining observations
improves reliability on average, but can reduce $g$ since it
vanishes at perfect reliability. We therefore need to bound
how quickly $g$ can decrease as observations are combined.
We first show that for two conditionally independent observations
of the same bit,
\begin{equation}\label{eq:gcombine}
 g(z\vc y)\ge d(y)^3g(z)+\tfrac14 d(z)g(y).
\end{equation}

Consider two BSCs with reliabilities $\sqrt s,\sqrt t$, where
$0\le s,t<1$. Their crossover probabilities are
$(1-\sqrt s)/2$ and $(1-\sqrt t)/2$. Let $+$ denote agreement
of the two received bits and $-$ disagreement. Since the
reliability $|\tanh Z|$ is the absolute difference between
the two posterior probabilities, Bayes' rule gives
\[
 \Pr(\pm)=\frac{1\pm\sqrt{st}}2,\qquad
 U_\pm=\frac{|\sqrt s\pm\sqrt t|}{1\pm\sqrt{st}}.
\]
Averaging $U_\pm^2(1-U_\pm^2)$ over these two outcomes and
writing $\xi=1-st$, $r=s(1-t)/\xi$, we obtain
\[
 \frac{g(z\vc y)}{(1-s)(1-t)}
 =\frac12\sum_\pm\frac{(\sqrt s\pm\sqrt t)^2}{(1\pm\sqrt{st})^3}
 =s(1-t)^2+t\left[(1+\xi)r^2+\frac{(1-2r)^2}{\xi}\right].
\]
By Cauchy--Schwarz, the bracket is at least
\[
 \frac{[2r+(1-2r)]^2}{4/(1+\xi)+\xi}\ge\frac14,
 \qquad 0<\xi\le1.
\]
Multiplying back gives~\eqref{eq:gcombine} for BSCs, including
perfect observations by continuity. For general BMS observations,
average over their independent BSC components and use
$\E[(1-t)^3]\ge d(y)^3$ by convexity of $x^3$ on $[0,1]$.

For $i$ independent copies given the bit, let $u=d(y)$ and
$g_i=g(\y i)$. Combining the first $i-1$ copies with the last
and using $d(\y{i-1})\ge u^{i-1}$ from~\eqref{eq:combine} gives
\[
 g_i\ge u^3g_{i-1}+\tfrac14 u^{i-1}g(y)
 \ge u^3g_{i-1}+\tfrac14 u^{3(i-1)}g(y).
\]
Starting with $g_1=g(y)$, induction gives
$g_i\ge i u^{3(i-1)}g(y)/4$. Substituting into our earlier
bound on the potential difference gives
\[
\begin{aligned}
 P_c(y)-P_b(y)
 &\ge -\beta_1\sum_i\frac{\lambda_i}{i}g_i\\
 &\ge \frac{-\beta_1}{4}g(y)\sum_i\lambda_i u^{3(i-1)}\\
 &=\frac{-\beta_1}{4}g(y)\lambda(u^3).
\end{aligned}
\]
We now seek a message $y$ for which this lower bound is
at least a constant times the largest rectangle $M_\rho$.

\topic{Bounding the largest rectangle with one test message}
Let $v_*$ and $a_*=G(v_*)$ be the width and height of the largest
rectangle. In the preceding potential bound, we want
$g(y)\gtrsim v_*$ and $\lambda(d(y)^3)\gtrsim a_*$.

We use the midpoint channel $w=(b+c)/2$ because $g(w)>0$ even
if one channel is a BEC. We need just one BP update on $w$,
without assuming BP succeeds there. Since the mixture is revealed,
$P_w=(P_b+P_c)/2$. Thus the preceding bound and
Lemma~\ref{lem:potential} give $0\le P_b\le P_w\le P_c$
for every message.

\textit{Choosing the test message.}
Suppose~\eqref{eq:band} fails. Since $J\asymp A$, along some
sequence $\epsilon=(A\Delta/M_\rho)^{1/3}\to0$.
We seek a message with small potential and reliability close
to, but slightly below, $v_*$. We therefore minimize over all
BMS message distributions $y$
\[
 P_w(y)+\epsilon a_*|q(y)-(1-\epsilon)v_*|,
\]
where the second term penalizes deviations from the target
reliability $(1-\epsilon)v_*$.

Along the interpolated decoding path of $c$, the reliability
increases continuously from zero to one. Hence some message
$\tilde y$ satisfies $q(\tilde y)=(1-\epsilon)v_*$.
Its penalty vanishes and, by Lemma~\ref{lem:potential},
\[
 P_w(\tilde y)\le P_c(\tilde y)\le A\Delta.
\]
Thus the minimum is at most $A\Delta$. At a minimizer $y$,
which need not lie on the decoding path, both terms are
nonnegative and hence individually bounded by
$A\Delta=\epsilon^3a_*v_*$. Writing $t=q(y)=m_1(y)$, we obtain
\[
 P_w(y)\le A\Delta,\qquad
 |t-(1-\epsilon)v_*|\le\epsilon^2v_*.
\]
In particular, $t\sim v_*$ and $t<v_*$. Since $G$ is
decreasing, $G(t)\ge G(v_*)=a_*$.

\textit{One update on the midpoint channel.}
Starting from the minimizing check-to-variable message $y$,
perform one BP iteration $y\to x\to y'$ on $w$, where $x$
is the variable-to-check message and $y'$ the updated
check-to-variable message. Let $y_s=(1-s)y+sy'$. Since $y$ minimizes the penalized
potential, its right derivative along $y_s$ at $s=0$ is
nonnegative. As $q(y_s)=t+s[q(y')-t]$, the penalty can
increase at a rate of at most $\epsilon a_*|q(y')-t|$.
Consequently,
\[
 -\left.\frac{d}{ds}P_w(y_s)\right|_{s=0}
 \le\epsilon a_*|q(y')-t|.
\]
Using the derivative formula from Lemma~\ref{lem:potential},
where every summand is nonpositive at $s=0$, gives
\[
 \sum_j h_j|G(m_j(y))-d_j(x)|\,|m_j(y')-m_j(y)|
 \le\epsilon a_*|q(y')-t|.
\]

Keeping only the first term and cancelling $|q(y')-t|$ gives
$
 |G(t)-d_1(x)|\le\epsilon a_*/h_1.
$
If $q(y')=t$, the check update gives $G(t)=d_1(x)$ directly.
Since $G(t)\ge a_*$, we conclude that
$d_1(x)\ge(1-o(1))a_*$.

\textit{Recovering the width.}
We show that $g(y)\gtrsim v_*$. Since check processing gives
$m_j(y')=\rho(1-d_j(x))$, the largest rectangle bound applies
to every moment,
\[
 d_j(x)m_j(y')\le M_\rho=a_*v_*.
\]
In particular, since $d_1(x)\ge(1-o(1))a_*$,
\[
 q(y')\le M_\rho/d_1(x)=O(v_*).
\]
Thus the right side of the derivative bound is
$\epsilon a_*|q(y')-t|=O(\epsilon M_\rho)$.

The key is that the midpoint channel separates the first two
defects. At a degree-$i$ variable, first combine the incoming
check messages $z_i=\y{i-1}$, then add the channel observation
to obtain $x_i=z_i\vc w$. By~\eqref{eq:gcombine},
\[
 g(x_i)\ge d_1(z_i)g(w)/4\ge d_1(x_i)g(w)/4,
\]
since adding an observation reduces uncertainty. Averaging over
variable degrees gives
\[
 d_2(x)=d_1(x)+g(x)\ge(1+\gamma)d_1(x),
 \qquad \gamma=g(w)/4>0.
\]

Suppose, towards a contradiction, that $g(y)=o(v_*)$ along
a subsequence. Then $m_2(y)=m_1(y)-g(y)\sim v_*$.
However, the separation of defects gives
\[
 d_2(x)\ge(1+\gamma)(1-o(1))a_*.
\]
By the largest rectangle bound,
\[
 G(m_2(y))\le\frac{M_\rho}{m_2(y)}\sim a_*,
 \qquad
 m_2(y')\le\frac{M_\rho}{d_2(x)}
 \le\frac{1+o(1)}{1+\gamma}v_*.
\]
Since $\gamma>0$ is independent of $\Delta$, both the curve
mismatch and the change in the second moment are substantial.
In particular, the $j=2$ term in the derivative bound satisfies
\[
 h_2\underbrace{|G(m_2(y))-d_2(x)|}_{\gtrsim a_*}
 \underbrace{|m_2(y')-m_2(y)|}_{\gtrsim v_*}
 \gtrsim M_\rho.
\]
This contradicts the upper bound $O(\epsilon M_\rho)$ on the
entire sum of nonnegative terms. Hence $g(y)\gtrsim v_*$.

\textit{Recovering the height.}
Let $u=d_1(y)=1-t$. For the test message on $w$, the
Bhattacharyya bound gives
$
 a_*\lesssim d_1(x)\le\bh(x)
 =\bh(w)\lambda(\bh(y))\le\lambda(\sqrt u).
$

We now use a different message, $y_{t/4}$, of reliability
$t/4$ on the interpolated decoding path of $c$. Both channels
share the same degree distributions. Since $u^{1/4}\le1-t/4$,
the curve-matching bound from Section~\ref{sec:single} gives
$
 d_1(c)\lambda(u^{1/4})
 \le d_1(c)\lambda(1-t/4)
 \le G(t/4)\le\frac{4M_\rho}{t}=O(a_*),
$
where the last two steps use $vG(v)\le M_\rho=a_*v_*$
and $t\sim v_*$.

Thus $L(s)=\lambda(u^s)$ satisfies $L(1/4)\lesssim a_*$
and $L(1/2)\gtrsim a_*$. As a sum of exponentials, $L$ is
log-convex. Since $\frac12=\frac{10}{11}\frac14+\frac1{11}3$,
\[
 \lambda(u^3)=L(3)\ge\frac{L(1/2)^{11}}{L(1/4)^{10}}
 \gtrsim a_*.
\]

Finally, recalling that $P_w(y)\le A\Delta$ by minimization
and $P_b(y)\ge0$ by Lemma~\ref{lem:potential}, we obtain
\[
\begin{aligned}
 A\Delta
 &\ge P_w(y)\ge P_w(y)-P_b(y)\\
 &=\frac{P_c(y)-P_b(y)}2\\
 &\ge\frac{-\beta_1}{8}g(y)\lambda(u^3)
 \gtrsim v_*a_*=M_\rho,
\end{aligned}
\]
contradicting $A\Delta/M_\rho=\epsilon^3\to0$.
This proves~\eqref{eq:band}. For the BEC--BSC pair, the
constants are uniform when the BSC crossover probability
stays in a compact subinterval of $(0,1/2)$.

\topic{Attaining the bounds}
At fixed rate $R$, let the channel capacity decrease to $R$.
Mergen's universal construction~\cite[Thm.~1 and Prop.~1]{Mergen26}
uses a maximum check degree $M+1$ with $\ln M\asymp1/\Delta$.
On both sides, the approximately uniform edge distributions
give mean degrees of order $M$ seen from an edge. Integrating
the degree polynomials gives harmonic sums of order $\ln M/M$,
so the node means are of order $M/\ln M$. Taking their ratio,
we obtain
$
 V_c,V_v\asymp\ln M\asymp1/\Delta,\,
 \ln\dc\asymp1/\Delta.
$

At fixed capacity $1-p$, let the design rate increase towards
capacity. Apply Theorem~\ref{th:exact} to all BMS channels
of this capacity. Since $W=\mathsf L(p)$ is fixed, choosing
any fixed $\epsilon>0$ gives
\[
 \ln\dc\le\ln K=O(1/\delta),\qquad
 V_c,V_v=O(1/\delta).
\]
Since $\Delta\le\delta$, these attain the lower bounds in
Theorem~\ref{th:univ}.

\section{The price of adding a channel to the BEC}\label{sec:known}
We derive $L_c$ and prove the lower bound on the exponent in
Theorem~\ref{th:exact}. Section~\ref{sec:commonlaw} proves achievability.
For the same ensemble, we compare the potentials $P_{\er_p}$ and
$P_c$ of Section~\ref{sec:common} over two families of test messages
indexed by $t$.

The degree-$i$ term in each potential combines $i$ independent
copies of a message. On the BEC, this changes the erasure probability
from $e^{-t}$ to $e^{-it}$. For $c$, we obtain the same rescaling
$t\mapsto it$ by collecting noisy observations according to a Poisson
process of intensity proportional to $t$. Pooling $i$ independent
copies multiplies the intensity by $i$. Thus, when we integrate the
potential difference against $\di t/t$, the substitution $u=it$
leaves the integration measure unchanged for every degree.

\topic{Loss curves}\label{sec:limit}
To describe a message $x$ of reliability $U$, add an auxiliary BSC
observation of reliability $z\in[0,1]$. Given $U$, averaging over
agreement and disagreement gives mean reliability
$(|U+z|+|U-z|)/2=\max(U,z)$. We define the loss as one minus
the mean reliability after combining the observations,
\[
 R_x(z)=\E_x[1-\max(U,z)].
\]
Each defect is a weighted area under this curve. With
$K_j(z)=2j(2j-1)z^{2j-2}$, reversing the order of integration gives
\[
 1-U^{2j}=\int_U^1\int_0^s K_j(z)\di z\di s
 =\int_0^1 K_j(z)[1-\max(U,z)]\di z.
\]
Averaging gives $d_j(x)=\int_0^1 K_j(z)R_x(z)\di z$.

\textit{Scaling and normalization.}
To allow rescaling and limits, let $D(z)$ be any nonnegative,
nonincreasing, concave function on $[0,1]$ with $D(1)=0$.
We allow a jump at one. We call the weighted areas
$D_j:=\int_0^1 K_j(z)D(z)\di z$ the coordinates of $D$.
For $D=R_x$, these are the defects $d_j(x)$.

We fix the scale by requiring $D_1=1$. If $d_1(x)>0$, take
$D=R_x/d_1(x)$. Let $\nu$ be the distribution of $U^2$ and define
\[
 \mu(\di u)=\frac{1-u}{d_1(x)}\,\nu(\di u).
\]
This is a probability measure since $\int(1-u)\,\nu(\di u)=d_1(x)$.
Factoring $1-u^j$ gives
\begin{equation}\label{eq:compact}
 D_j=\frac{d_j(x)}{d_1(x)}
 =\int_{[0,1]}(1+u+\cdots+u^{j-1})\,\mu(\di u).
\end{equation}

For $0<r<1$, the BSC loss curve $1-\max(r,z)$ has a unit
slope drop at $r$. Thus every continuous piecewise linear $D$
is a weighted sum of BSC curves. The weight at each interior
breakpoint is the drop in slope there. The initial slope gives
weight $-D'(0+)$ at reliability zero. Piecewise linear approximation
and weak compactness of probability measures on $[0,1]$ extend
the integral representation to every normalized $D$. Given $\mu$, we recover $D$ by averaging normalized BSC curves,
\[
 D(z)=\int_{[0,1]}\frac{1-\max(\sqrt u,z)}{1-u}\,\mu(\di u).
\]
At $u=1$, the limiting integrand is $1/2$ for $z<1$ and zero
at $z=1$, explaining the possible jump.
Since $D_{j+1}-D_j=\int u^j\,\mu(\di u)$, the coordinates
determine all moments of $\mu$, hence $\mu$ and $D$ uniquely.
By~\eqref{eq:compact}, the normalized coordinate set is compact
and $1\le D_j\le j$, or $D_1\le D_j\le jD_1$ before normalization.

\textit{Updating loss curves.}
Let the second incoming message $y$ be a BSC of reliability $a$.
Check processing multiplies reliabilities, giving
$R_{x\bx y}=R_y+C_aR_x$.
To evaluate $R_{x\vc y}(z)$, first combine $y$ with the auxiliary
BSC of reliability $z$. Averaging $R_x$ at the two resulting
reliabilities gives $R_{x\vc y}=V_aR_x$. The linear operators are
\begin{equation}\label{eq:ops}
 C_aD(z)=aD(z/a)\mathbf1_{z<a},\qquad
 V_aD(z)=\sum_\pm\frac{1\pm az}{2}
 D\left(\frac{|z\pm a|}{1\pm az}\right),
\end{equation}
with $C_0=V_1=0$. Both updates preserve pointwise order since
all weights are nonnegative. The same holds for general $y$
by averaging over its BSC components.

\topic{Fourier representation of loss curves}
We use Fourier coordinates because combining independent observations
multiplies their transforms. This simplifies the calculation below
when the number of observations is Poisson. We identify a loss curve $D$ with its defect coordinates $(D_j)$.
For $D=R_y$, we have $D_j=d_j(y)$ and define
$(\T R_y)(\omega)=\bh_\omega(y)$. With the same measure
$\spectral$ as in~\eqref{eq:fourier}, the two formulas for entropy give
\[
 \sum_j h_jd_j(x)d_j(y)
 =H(x\vc y)
 =\int\bh_\omega(x)\bh_\omega(y)\di\spectral.
\]
Thus $\T$ preserves inner products and hence distances.

For a BSC $x_r$ of reliability $\tanh r$, write $\delta_r=R_{x_r}$.
Its two sets of coordinates are
\[
 (\delta_r)_j=1-\tanh^{2j}r,\qquad
 (\T\delta_r)(\omega)=\sech r\cos(\omega r).
\]
As $r\ge0$ varies, linear combinations of these sequences are dense
in $\mathcal H=\ell^2(h_j)$ by uniqueness of power series.
The corresponding functions span a dense subspace of even
$L^2(\spectral)$ by uniqueness of the cosine transform.
Thus $\T$ extends to an isometry from sequences with
$\sum_j h_jD_j^2<\infty$ onto even functions with
$\int |f|^2\di\spectral<\infty$. For a message $y$, the squared norm of its loss curve is
\[
 \|R_y\|_{\mathcal H}^2=\sum_j h_jd_j(y)^2
 =H(y\vc y)\le\bh(y\vc y)=\bh(y)^2.
\]

\topic{Poisson observations}
We construct test messages by collecting independent observations
of the same bit. Here $t$ measures observation time, unrelated to BP
iterations. Each observation type (or mark) $y$ is a BMS channel.
At rate $r$ we collect $\mathrm{Poisson}(rt)$ observations of this
type. Independent Poisson counts add, so combining $i$ copies of
the test message replaces $t$ by $it$, just as on the BEC.

Let $\mu$ specify the arrival rates of the different types, so the
intensity is $t\mu(\di y)$. A complete erasure has zero reliability
and hence loss $\ec(z)=1-z$ against a BSC of reliability $z$.
We define the observation rate
\[
 B=\int(\ec-R_y)\di\mu(y),\qquad B_j=\int m_j(y)\di\mu(y),
 \qquad 0<B_1<\infty.
\]
Thus $B_j$ weights the incoming reliability moments by their
arrival rates. In particular, $B_1$ is the expected sum of squared
incoming reliabilities per unit time. Let $Z_B(t)$ be the message obtained by combining these observations
with $c$. For $N\sim\mathrm{Poisson}(rt)$, $\E[b^N]=e^{-rt(1-b)}$.
Fourier coordinates multiply, so applying this identity to each
type with $b=\bh_\omega(y)$ gives
\begin{equation}\label{eq:obs}
 \T R_{Z_B(t)}=\T R_c\,e^{-t\T B},\qquad
 \T B=\int(1-\bh_\omega(y))\di\mu(y)\ge B_1/2,
\end{equation}
since $\bh_\omega(y)\le\bh(y)\le\sqrt{1-m_1(y)}\le1-m_1(y)/2$.
By~\eqref{eq:combine}, the combined first defect is at least the
product of the individual defects. Averaging this product with
$b=d_1(y)$ gives the lower bound below. Equation~\eqref{eq:obs}
at $\omega=0$ gives the upper bound.
\begin{equation}\label{eq:bounds}
 d_1(c)e^{-tB_1}\le d_1(Z_B(t))\le H(Z_B(t))
 \le\bh(Z_B(t))\le e^{-tB_1/2}.
\end{equation}
Substituting~\eqref{eq:obs} into~\eqref{eq:fourier}, then
differentiating and using the isometry, gives
\[
 H(Z_B(t))=\int(\T R_c)e^{-t\T B}\di\spectral,\qquad
 -\partial_t H(Z_B(t))=\ev{R_{Z_B(t)}}{B},
 \quad \ev{D}{G}=\sum_j h_jD_jG_j.
\]

For infinite total rate, start with finite rates and progressively
include more observations. Uncertainty can only decrease.
Since $B_j\le B_1$, coordinatewise convergence gives
$L^2(\spectral)$ convergence of $\T B$ by the isometry, hence
convergence of all output moments. For pointwise convergence,
decompose the observations into BSCs of reliability $\tanh u$
with rates $\nu(\di u)$. The $B_j$ are the moments of
$\tanh^2u\,\nu(\di u)$ in $\tanh^2u$, starting at order zero.
They determine its weak limit, and the integrand for $\T B$
against this measure, $(1-\sech u\cos(\omega u))/\tanh^2u$,
extends continuously to $[0,\infty]$.

\topic{Constructing the rate $1/D_j$}
The variational formula below requires observations with rate
coordinates $1/D_j$. We construct them using check nodes. For $D=aR_x$, let $W_{D,u}$ be the output of a check combining
$N\sim\mathrm{Poisson}(au)$ copies of $x$, with perfect output
for $N=0$. Checks multiply reliabilities, so
\[
 m_j(W_{D,u})=\E[m_j(x)^N]
 =e^{-au(1-m_j(x))}=e^{-uD_j}.
\]
Using these outputs as observations with intensity $t\di u$ on
$(0,\infty)$ gives the desired rate
\[
 \rate(D)_j=\int_0^\infty m_j(W_{D,u})\di u
 =\int_0^\infty e^{-uD_j}\di u=\frac1{D_j}.
\]
Let $Y_D(t)$ denote the combination of these observations alone
and $H_D(t)=H(c\vc Y_D(t))$ the entropy after including $c$.

Piecewise linear approximation extends the construction to all
loss curves with $D_1>0$, since the moments determine $W_{D,u}$.
For two ordered curves, interpolate on the same grid and use
a common multiplier $a$ by adding perfect messages as needed.
Both updates preserve the order by~\eqref{eq:ops}, and so
do their limits.

\topic{Variational formula}
We compare the potentials of the BEC and channel $c$.
Each normalized loss curve $D$ generates a family of test messages
with which we measure the difference between the two potentials.
Accounting for both the variable and check contributions gives
a lower bound on the exponent. Section~\ref{sec:commonlaw} shows
that the strongest such bound is achievable and hence determines
the price $L_c$.

For each fixed $z$, the integrated loss $\X(B)(z)$ is the area under
$R_{Z_B(t)}(z)$ as a function of observation time $t$, divided by
the initial entropy $p$. Thus
\begin{equation}\label{eq:cons}
 \X(B)=\frac1p\int_0^\infty R_{Z_B(t)}\di t,\qquad
 p\T[\X(B)]=\frac{\T R_c}{\T B},\qquad
 \ev{\X(B)}{B}=1.
\end{equation}
The second identity follows by integrating~\eqref{eq:obs}.
For the third, integrate $-\partial_t H(Z_B(t))$ from zero
to infinity. The entropy drops from $p$ to zero by~\eqref{eq:bounds}.

Let $B=\rate(D)$ and $g_D(t)=H_D(t)-pe^{-t}$. Since $i$ copies
of $Y_D(t)$ combine to give $Y_D(it)$, a degree-$i$ variable sees
the entropy difference $g_D(it)$. Different degrees see the same
mismatch at different times. Integrating with $\di t/t$ removes
this dependence on $i$, since
\[
 \int_0^\infty g_D(it)\frac{\di t}{t}
 =\int_0^\infty g_D(u)\frac{\di u}{u}
 =-\int(\T R_c)\ln(\T B)\di\spectral.
\]
The last equality follows from~\eqref{eq:fourier}, \eqref{eq:obs}
and $\int_0^\infty(e^{-ux}-e^{-u})\di u/u=-\ln x$ for $x>0$.
Fubini applies since $\T B\ge B_1/2>0$ and $\T B\in L^2(\spectral)$.
When we differentiate this expression with respect to $B$,
the factor $(\T R_c)/(\T B)=p\T[\X(B)]$ explains why the
integrated loss appears in the optimality condition.

For $B=\rate(D)$, the check-side correction subtracts
$p\sum_j h_j\ln D_j$, since $B_j=1/D_j$. Combining both sides,
we define $\Phi$ and $\J$ and express the price as
\begin{equation}\label{eq:price}
 \begin{aligned}
 p\Phi(B)&=-\int(\T R_c)\ln(\T B)\di\spectral+p\sum_j h_j\ln B_j,\\
 \J(D)&=\Phi(\rate(D)),\qquad L_c=p\max_{D_1=1}\J(D).
 \end{aligned}
\end{equation}
Rescaling $B$ changes the two terms by opposite amounts, so both
$\Phi$ and $\J$ are scale invariant. The log sum can be $-\infty$
in general, but $1/j\le B_j\le1$ for normalized $D$ and throughout
Lemma~\ref{lem:shift}. These bounds and the isometry give continuity
of $\J(D)$ as $c$ and $D$ vary together. Since the normalized curves
form a compact set, $L_c$ varies continuously with $c$.

\begin{lemma}[Concavity, Appendix~\ref{app:stability}]\label{lem:shift}
For any normalized loss curves $D,E$, BMS observations can realize
the rates $B_j(t)=D_j^{t-1}E_j^{-t}$, $0\le t\le1$.
For $D\ne E$, $\Phi(B(t))$ is strictly concave in the interpolation
parameter $t$. The tangent at $t=0$ gives
\begin{equation}\label{eq:diff}
 \J(E)-\J(D)\le
 \sum_j h_j\left(\frac{\X_j(\rate(D))}{D_j}-1\right)\ln\frac{E_j}{D_j},
\end{equation}
with strict inequality if $D\ne E$.
\end{lemma}

\topic{Stationarity}
Starting from a normalized $D$, generate observations at rate $B=\rate(D)$,
combine them with $c$ and integrate the resulting loss. If the
output $X=\X(B)$ differs from $D$, moving slightly towards $X$
increases $\J$.

Indeed, let $D_s=(1-s)D+sX$ and $B(s)=\rate(D_s)$. Scale invariance
allows us to omit renormalization. At $s=0$, $\dot B_j=(D_j-X_j)/D_j^2$.
By~\eqref{eq:price}, \eqref{eq:cons} and the isometry,
\[
 \begin{aligned}
 \left.\frac{\di}{\di s}\J(D_s)\right|_{0+}
 &=-\int(\T X)(\T\dot B)\di\spectral+\sum_j h_jD_j\dot B_j\\
 &=\sum_j h_j(D_j-X_j)\dot B_j
 =\sum_j h_j\left(\frac{X_j}{D_j}-1\right)^2.
 \end{aligned}
\]
To justify differentiation, $d_j\le\min(1,jd_1)$ and~\eqref{eq:bounds}
give
\[
 X_j=\frac1p\int_0^\infty d_j(Z_B(t))\di t
 \le\frac1p\int_0^\infty\min(1,je^{-t/2})\di t
 =\frac{2(1+\ln j)}p.
\]
The derivatives of $1/D_{s,j}$ and $\ln D_{s,j}$ are therefore
$O_p(1+\ln j)$ for $0\le s\le1/2$.

At a maximizer $D_*$ of $\J$ the derivative cannot be positive,
so every square vanishes. Hence $D_*=\X(\rate(D_*))$.
Conversely, at any normalized fixed point the right side
of~\eqref{eq:diff} vanishes. Thus $\J(E)<\J(D)$ for every
other normalized $E$, proving uniqueness.

\topic{The two extremes}
By~\eqref{eq:cons}, the fixed point determines the channel through
\[
 \T R_c=p(\T D_*)\T\rate(D_*).
\]
Thus distinct channels of equal capacity cannot share a maximizer.
For fixed $D$, $\J(D)$ is affine under revealed mixtures of channels.
Thus $L_c$ is strictly convex, since equality for a nontrivial
mixture would require its maximizer to be optimal for both channels.

For $D=\ec$, perfect observations at rate one give $\J(\ec)=0$
and $\X(\rate(\ec))=R_c/p$. Thus $\ec$ is a fixed point exactly
when $R_c=p\ec$, so only the BEC has price zero.
For fixed $D$, the BSC maximizes $H_D(t)$ by~\eqref{eq:order},
while the check contribution is independent of $c$. Hence the BSC
has the largest price. A tie would again require a shared maximizer.

\phantomsection\label{sec:exact}\topic{Lower bound on the exponent}
Assume BP succeeds on $\er_p$ and $c\ne\er_p$. We show that every
normalized loss curve $D$ gives the lower bound $p\J(D)$ on the exponent.

To bound the check contribution, keep only the observation $W_{D,u}$
with the smallest $u$. Discarding the others can only increase the
defects. The count in $[0,u]$ is $\mathrm{Poisson}(tu)$, so the first
location exceeds $u$ with probability $e^{-tu}$ and has density
$te^{-tu}$. Since $m_j(W_{D,u})=e^{-uD_j}$,
\[
 m_j(Y_D(t))\ge\int_0^\infty te^{-tu}e^{-uD_j}\di u
 =\frac{t}{t+D_j},\qquad d_j(Y_D(t))\le e^{-t/(t+D_j)}.
\]
Let $f(t)=Q(e^{-t})$, $g_D(t)=H_D(t)-pe^{-t}$ and let $\er_s$
denote the BEC of erasure probability $s$. Since $i$ copies of
$Y_D(t)$ combine to give $Y_D(it)$, Lemma~\ref{lem:potential} gives
\[
 A\Delta\ge P_{\er_p}(\er_{e^{-t}})-P_c(Y_D(t))
 \ge A\E g_D(tD_v)-\sum_j h_j[f(t/(D_j+t))-f(t)].
\]

\topic{Choosing the integration limits}
Integrating $A\Delta$ against $\di t/t$ over all $t>0$ would give
infinity. On $[J\Delta,1]$ it gives $A\Delta\ln(\dc/\Delta)$,
since $J=1/\dc$, while the omitted variable contribution is
only $O(A\Delta)$.

Indeed, $1/D_j\le1$ gives $-H_D'\le H_D$ by the entropy derivative
formula, so $pe^{-s}\le H_D(s)\le p$. Thus by~\eqref{eq:bounds},
$0\le g_D(s)\le\min(ps,e^{-s/2})$. After $s=tD_v$, the two omitted
tails of $g_D(s)\di s/s$ cost at most $pJ\Delta D_v$ and
$e^{-D_v/2}$, respectively, since $D_v\ge2$. The first has expectation
$pJ\Delta/A=O(\Delta)$. For the second,~\eqref{eq:area}
and~\eqref{eq:band} give $p\lambda(z)\le\psi(z)\lesssim J\Delta/(1-z)$,
so
\[
 \E e^{-D_v/2}=\frac1A\int_0^{e^{-1/2}}\lambda(z)\di z
 =O(J\Delta/A)=O(\Delta).
\]

\topic{The check correction}
On a logarithmic axis, $f(t/d)$ shifts $f(t)$ to the right by
$\ln d$. Since $f$ decreases from $J$ to zero, the area between
the curves is
\[
 \int_0^\infty[f(t/d)-f(t)]\frac{\di t}{t}=J\ln d,\qquad d\ge1.
\]
To account for $d+t$ in place of $d$, use~\eqref{eq:band} to get
$-f'(s)=e^{-s}\psi(e^{-s})\lesssim J\Delta/s$. Hence
\[
 0\le f(t/(d+t))-f(t/d)
 \lesssim J\Delta\ln(1+t/d)\le J\Delta t.
\]
Taking $d=D_j$ and summing, the integrated check correction is
at most $J\sum_j h_j\ln D_j+O(J\Delta)$.

Dividing by $A$ and using $J/A=p+\Delta$ and
$\sum_j h_j\ln D_j\le\sum_j h_j\ln j<\infty$ gives
\[
 \Delta\ln(\dc/\Delta)
 \ge\int_0^\infty g_D(s)\frac{\di s}{s}
 -p\sum_j h_j\ln D_j-O(\Delta)
 =p\J(D)-O(\Delta).
\]
Maximizing over $D$ gives $\dc\gtrsim\Delta\exp(L_c/\Delta)$.
Also $\dv=(p+\Delta)\dc$ and $K,N\gtrsim\dc/\Delta$
by Section~\ref{sec:two}. For a family containing the BEC,
use $\Delta\le\delta$, take the lower limit as $\delta\downarrow0$
for each fixed $c$, then take the supremum over $c$.
The BEC alone has exponent zero.

\section{Matching the degrees for a family}\label{sec:commonlaw}
We prove the upper bounds in Theorem~\ref{th:exact} by constructing
one ensemble for all channels in $\mathcal F$. When $\er_p\in\mathcal F$,
it attains the exponent derived in Section~\ref{sec:known}.
We fix the check distribution and match each channel by shifting
one variable profile along the logarithmic degree axis. To serve
all channels, we take the pointwise infimum of the shifted profiles
and move the removed edge mass to the largest variable degree.
This shortens the flat region by the spread of the shifts, $w=W/p$,
which determines the leading rate penalty. The bounds are uniform
for $p$ in compact subintervals of $(0,1)$.

\begin{figure}[!ht]
\centering
\includegraphics[width=\linewidth]{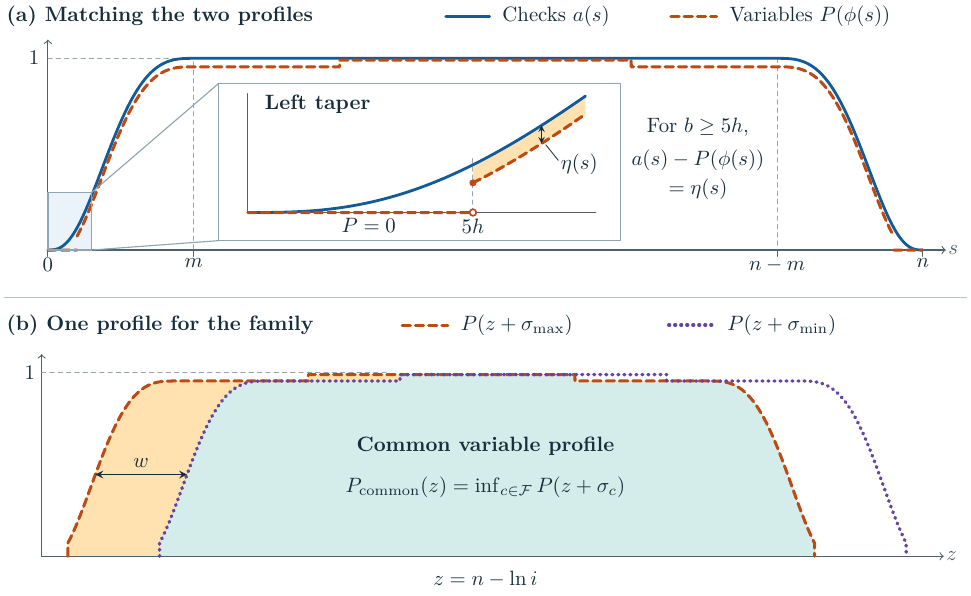}
\caption{Matching the degree profiles.
(a) The inset shows the cutoff at $s=5h$ and the margin $\eta(s)$.
(b) Taking the pointwise minimum of the two shifted profiles
gives the common profile (teal). At each height, the width
decreases by $w=\sigma_{\max}-\sigma_{\min}=W/p$.
The gold region shows the area $w\max P$ lost from the dashed
profile. The margin and shifts are exaggerated for clarity.}
\label{fig:family-profiles}
\end{figure}

Figure~\ref{fig:family-profiles} illustrates how we match the
profiles and how accommodating several channels reduces the
area of the common variable profile.

\topic{Profiles}
Take $m$ large, $6m\le n\le m^2$, $M=e^n$, $h=\sqrt m$ and
$1/m\le\tau\le1$. We mix Poisson distributions for the excess
degree (degree minus one) seen from an edge. Their means $k$ and
$i$ vary continuously, while the degrees remain integers.
The check and variable profiles $a$ and $P$ assign edge weights
\[
 \text{checks}\quad a(\ln k)\frac{\di k}{M}\quad(1\le k\le M),
 \qquad
 \text{variables}\quad P(n-\ln i+\sigma_c)\frac{\di i}{pM}
 \quad(i>0).
\]
Only the shift $\sigma_c=L_c/p-2\gamma$ depends on the channel,
where $\gamma$ is Euler's constant. We justify this choice below.

The check profile equals one in the middle and tapers to zero
over a width $m$ at each end. For $0\le s\le n$, let
\[
 b=\min(s,n-s),\qquad a(s)=[1-(1-b/m)_+^3]^3,
\]
with $a=0$ elsewhere. To choose $P$, let $v=d_1(x)=e^{-s}$ be
the first defect of a variable-to-check message and $q=m_1(y)$
the mean squared reliability after the check update. A check with
$\mathrm{Poisson}(k)$ inputs gives first moment $e^{-kv}$.
Away from the ends, $a$ varies slowly, so the mixture gives
\[
 q\simeq\frac1M\int_1^M a(\ln k)e^{-kv}\di k
 =\frac1{Mv}\int_v^{Mv}a(s+\ln u)e^{-u}\di u
 \simeq\frac{a(s)}{Mv}.
\]
By Lemma~\ref{lem:var} and its proof, variables with $iq$ of order
one begin to reduce uncertainty substantially. Taking $i\simeq1/q$
gives $\ln(M/i)\simeq\phi(s):=s+\ln a(s)$.

We match the profiles at these scales, leaving a small margin
$\eta$ to rule out nonperfect fixed points. For $b\ge5h$, let
\[
 P(\phi(s))=a(s)-\eta(s),\qquad
 \eta(s)=\begin{cases}
 c_\eta/m^2,&b\le2m,\\
 m^{-3},&b>2m,
 \end{cases}
\]
with $P=0$ outside $\phi([5h,n-5h])$. For $0<b\le m$,
$a\asymp(b/m)^3$, $|a'|\lesssim b^2/m^3$ and
$|a''|\lesssim b/m^3$. Hence $\phi'=1+O(1/b)>0$ for $b\ge h/2$,
and $a>\eta$ on the matching interval for fixed $c_\eta>0$.

To help start decoding, add harmonic check weights $\tau/(Mk)$
at integer excesses $1\le k\le M$. Cap both excess degrees at
$L=\lceil L_0M/\tau\rceil$ for large fixed $L_0$ and raise variable
excesses to at least $I_0=\lceil e^{3h}\rceil$. Assign the remaining
edge mass on each side to $L$. Indeed, substituting $k=Me^{-u}$
gives check mixture mass $o(1)$, while $e^{4h}\le i\le Me^{-4h}$
on the variable support gives mass $O(e^{-4h})$. Poisson tail
bounds give a clipping probability below $\exp(-e^{2h})$.

Recall that $J$ and $A$ average the reciprocal degree seen from
an edge. Since $\E[1/(1+\mathrm{Poisson}(k))]=(1-e^{-k})/k$,
the check mixture contributes $\int_1^M a(\ln k)(1-e^{-k})\di k/k$
to $MJ$. Changing variables to $\ln k$ on checks and to
$n-\ln i+\sigma_c$ on variables gives
\begin{equation}\label{eq:mass}
 MJ=\int a+O(\tau),\qquad pMA=\int P+O(\tau).
\end{equation}
The exponential corrections are $O(m^{-3})$ since
$\int a(s)e^{-e^s}\di s=O(m^{-3})$ and $i\ge e^{4h}$.
The harmonic weights contribute at most
$\tau\sum_{k\ge1}1/[k(k+1)]=\tau$ to $MJ$, and the masses at $L$
cost $O(M/L)=O(\tau)$. Thus matching the profile areas keeps
$\Delta=J/A-p$ small.

\topic{Fixed points}
The harmonic checks help start decoding, and the large minimum
variable degree ensures progress near perfect decoding. In between,
we match the two updates closely, leaving just enough margin $\eta$
to ensure progress at little cost in rate.

Suppose $x\to y\to x$ is a nonperfect fixed point. Let
$v=d_1(x)\in(0,p]$, $s=-\ln v$ and $q=m_1(y)=\rho(1-v)$.
With $r$ incoming messages, the outgoing variable defect is at
most $\bh(y)^r\le(1-q)^{r/2}\le e^{-rq/2}$.

\textit{Beginning of decoding ($s<h$).}
The harmonic checks give
\[
 Mq\ge\tau\sum_{1\le k\le M}\frac{(1-v)^k}{k}\ge\tau s/2,
\]
since the infinite sum equals $s$ and $Mv>e^{n-h}$ makes the tail
negligible. All but $O(e^{-4h})$ of the variable edge mass has
excess $L$. Thus $v\le O(e^{-4h})+e^{-L_0s/4}<e^{-s}=v$
for large $L_0$, since $s\ge-\ln p>0$.

\textit{Interior ($h\le s\le n-h$).}
Write $a=a(s)$ and $\epsilon=e^{-c_0h}$ for small fixed $c_0>0$.
Let $X=R_x/v$ be the normalized variable loss and
$B=(Mv/a)(\ec-R_y)$ the observation rate derived from $y$.
We show that $B$ approximates the rate $\rate(X)$ of
Section~\ref{sec:known}, whose coordinates are $1/X_j$.

Since $d_j(x)=vX_j$, a Poisson check of mean excess $k$ gives
moment $e^{-kvX_j}$. In the check mixture, substitute $u=kvX_j$
and use $\ln k=s+\ln(u/X_j)$ and $MvX_jm_j(y)=aX_jB_j$.
On variables, let $t=ia/(Mv)$. Then $Z_B(t)$ combines $c$ with
$\mathrm{Poisson}(i)$ copies of $y$ since $tMv/a=i$. Also
$n-\ln i=\phi(s)-\ln t$ and $\di i/(pM)=v\di t/(ap)$.
Thus the two updates give, with $E\sim\mathrm{Exp}(1)$,
\begin{align}
 aX_jB_j&=\E a(s+\ln(E/X_j))+O(\epsilon X_j),\notag\\
 apX&=\int_0^\infty P(\phi(s)+\sigma_c-\ln t)R_{Z_B(t)}\di t
      +O_{\mathcal H}(\epsilon).
 \label{eq:real}
\end{align}

Since $m_j(x)\le1-v$, the harmonic checks and checks of excess $L$
contribute at most $\tau vs+Mv e^{-Lv}$ to $Mv\,m_j(y)$.
This is $O(\epsilon)$ since $s\ge h$ and $Mv\ge e^h$.
Clipping contributes even less. Taylor expansion in~\eqref{eq:real},
using $|a''|\lesssim m^{-2}$ and $(1+\ln^2 X_j)/X_j=O(1)$, gives
\[
 \|B-\rate(X)\|_\infty
 \lesssim\frac{|a'|+m^{-2}}a\lesssim\frac1{\min(b,m)}.
\]
Since $X_1=1$, $B_1=Mvq/a=1+O(1/h)$. Thus $Lq\ge e^{h/2}$
for large $m$, since $Lq\gtrsim a/v\gtrsim m^{-3/2}e^h$.
Variables of excess $L$ therefore contribute negligible loss
despite their large edge mass. Indeed, $\|R_z\|_{\mathcal H}\le\bh(z)$
bounds their contribution to $apX$ by $(ap/v)e^{-Lq/2}=O(\epsilon)$.
Together with clipping, this accounts for the second error.

\textit{Near perfect decoding ($s>n-h$).}
The estimate for $B_1$ at $s=n-h$ gives $q\ge e^{-2h}$,
and $q$ increases with $s$. Checks have at most $L$ inputs,
so $1-q\le Lv$. Variables have at least $I_0$ inputs, hence
\[
 v\le(1-q)^{I_0/2}\le Lv\,e^{-(I_0/2-1)q}<v,
\]
since $I_0q\ge e^h$ and $\ln L=O(m^2)$. It remains to show
that the margin $\eta$ rules out~\eqref{eq:real} in the interior.

\topic{Matching the slope}
The check and variable node updates in~\eqref{eq:real} average
their profiles over different horizontal displacements. On the
tapered parts, this can erase the vertical margin $\eta$.
We choose $\sigma_c$ to align the mean displacements at stationarity,
so that a small margin suffices at little cost in rate.

\textit{Averaging the two updates.}
Choose $I$ independently of $E$ with $\Pr(I=j)=h_j$ and let
$S=E/X_I$. Define $T_B$ by $\Pr(T_B>t)=H(Z_B(t))/p$.
Its density measures the rate of entropy reduction,
\[
 f_{T_B}(t)=-\partial_t H(Z_B(t))/p=\ev{R_{Z_B(t)}}{B}/p.
\]
Average the first line of~\eqref{eq:real} over $I$ and take the
inner product of the second with $B/p$. Both left sides become
$a\ev{X}{B}$. Since $\E X_I\le\sum_j h_j\min(j,1/v)=O(1+s)=O(n)$,
\begin{equation}\label{eq:checkfirst}
 \E a(s+\ln S)=\E P(\phi(s)+\sigma_c-\ln T_B)+O(n\epsilon).
\end{equation}
Both $\ln S$ and $\ln T_B$ have exponential tails by $1\le X_I\le I$,
$h_j=O(j^{-2})$,~\eqref{eq:bounds} and $-\partial_t H(Z_B(t))\le pB_1$.
For $b>3m/2$, $a(s+\ln S)=1$ unless $|\ln S|>m/2$.
Thus the left side is $1-O(\epsilon)$, impossible since
$P\le1-m^{-3}$ and $n\epsilon=o(m^{-3})$.

\textit{Choosing the horizontal shift $\sigma_c$.}
Section~\ref{sec:known} gives the target observation rate
$\rate(X)_j=1/X_j$. The actual check update gives
$B_j=(Mv/a)m_j(y)$. First consider the target rate.
Integrating the difference of the tail probabilities of
$T_{\rate(X)}$ and $E$ against $\di t/t$ and using~\eqref{eq:price}
and $\E\ln E=-\gamma$ gives
\[
 \E\ln T_{\rate(X)}+\gamma=\J(X)+\sum_j h_j\ln X_j,\qquad
 \E\ln S=-\gamma-\sum_j h_j\ln X_j.
\]
Since $\sigma_c=L_c/p-2\gamma=\J(D_*)-2\gamma$,
\[
 \sigma_c-\E\ln T_{\rate(X)}-\E\ln S=\J(D_*)-\J(X).
\]
Thus the mean displacements agree at $X=D_*$. In the remaining
region $h\le b\le3m/2$, $\|B-\rate(X)\|_\infty=O(1/b)$ and both
transforms are at least $1/4$. By the isometry and
\eqref{eq:cons}--\eqref{eq:price},
\[
 |\E\ln T_B-\E\ln T_{\rate(X)}|
 +\|\X(B)-\X(\rate(X))\|_{\mathcal H}=O(1/b).
\]

\textit{Why the vertical margin $\eta$ suffices.}
Write $\eta=c_\eta/m^2$ in this region. For $|\ln t|\le h/4$,
choose $u$ with $\phi(u)=\phi(s)+\sigma_c-\ln t$ and
$\min(u,n-u)\ge h/2$. Since $\phi'=1+O(1/b)$ locally,
$u-s=\sigma_c-\ln t+O((1+|\ln t|)/b)$. Expanding $a(u)$ gives
\[
 P(\phi(u))\le a+a'(\sigma_c-\ln t)-\eta+O((1+\ln^2 t)/m^2).
\]
Here $P(\phi(u))=a(u)-\eta$ unless the profile is cut off at zero.
For $b\ge6h$ there is no cutoff in this range of $t$, so the
estimate is two-sided. Larger shifts have exponentially small
probability. Expanding the check average in~\eqref{eq:checkfirst}
as $a+a'\E\ln S+O(m^{-2})$ gives
\[
 0\le a'[\sigma_c-\E\ln T_B-\E\ln S]-\eta+O(m^{-2}).
\]
Replacing $B$ by $\rate(X)$ here costs only $O(|a'|/b)=O(m^{-2})$.
The shift identity therefore gives
\[
 0\le a'[\J(D_*)-\J(X)]-\eta+O(m^{-2}).
\]

For $b<6h$, the slope term is $O(m^{-2})$ since $\J$ is bounded
and $|a'|\lesssim b^2/m^3$. For $b\ge6h$, the two-sided expansion
in~\eqref{eq:real} and $\|R_{Z_B(t)}\|_{\mathcal H}\le e^{-t/4}$ give
\[
 \|\X(\rate(X))-X\|_{\mathcal H}
 \lesssim 1/b+(|a'|+\eta+m^{-2})/a
 \lesssim 1/b+\eta/a.
\]
Since $|\ln(D_{*,j}/X_j)|\le\ln j$ and $\sum_j h_j\ln^2j<\infty$,
Lemma~\ref{lem:shift} and Cauchy--Schwarz in~\eqref{eq:diff} give
\[
 |a'|[\J(D_*)-\J(X)]\lesssim |a'|(1/b+\eta/a)
 \lesssim b/m^3+\eta/b.
\]
Thus $0\le C/m^2-\eta+o(\eta)$ with $C$ independent of $c_\eta$.
Choosing $c_\eta>C$ gives a contradiction for large $m$.
This rules out the remaining nonperfect fixed points.

\phantomsection\label{sec:rate}\topic{Rate and degrees}
We have proved that BP succeeds on each channel with its own
shifted variable profile. We now combine these profiles into
one ensemble and bound its gap to capacity, degrees and irregularity.

\textit{One profile for the family.}
Keep the checks unchanged and use the variable profile
\[
 P_{\rm common}(z)=\inf_{c\in\mathcal F}P(z+\sigma_c),
 \qquad z=n-\ln i.
\]
Move the removed edge mass to variable degree $L+1$. This preserves
BP success on every channel since increasing the number of incoming
observations can only improve the variable update.

Let $n_0=\int_0^n a(s)\di s$ be the check profile area.
Since $a=1$ on $[m,n-m]$, we have $n-2m\le n_0\le n$.
Since $P$ vanishes outside $\phi([5h,n-5h])$, changing variables
to $z=\phi(s)$ gives
\[
 \int_{\R}P(z)\di z
 =\int_{5h}^{n-5h}(a(s)-\eta(s))\di s=n_0-O(1/m),
\]
since the $a'/a$ term in $\phi'$ cancels by symmetry.
The omitted ends cost $O(h^4/m^3)$ by the cubic taper, and
the margin costs $O(m/m^2+n/m^3)$. Both are $O(1/m)$. For a single channel, shifting $P$ horizontally preserves
its total area and hence the difference between the check
and variable profile areas.
The margin $\eta$ and the omitted ends therefore contribute
$O_p(1/(mn_0))$ to the gap. Including the $O(\tau)$ errors
in~\eqref{eq:mass} gives a gap of $O_p(\tau/n_0)$, since
$\tau\ge1/m$.

At each height $0<t<\max P$, the interval $\{z:P(z)\ge t\}$
has width at least $n-4m$. Intersecting its translates shortens
it by exactly the spread $w=W/p$ of the shifts. Integrating this
width loss over all heights gives an area loss of
$w\max P=w(1-m^{-3})$. Hence
$\int_{\R}P_{\rm common}(z)\di z=n_0-w+O_p(1/m)$.
Using~\eqref{eq:mass}, $1/m\le\tau$ and $\Delta=p(MJ-pMA)/(pMA)$,
we obtain
\begin{equation}\label{eq:rate}
 MJ=n_0+O(\tau),\qquad pMA=n_0-w+O(\tau),\qquad
 \Delta=\frac{W+O_p(\tau)}{n_0}.
\end{equation}
Here $w=O_p(1)$ and $1/n_0=O(\tau)$, so replacing the denominator
$n_0-w+O(\tau)$ by $n_0$ only changes the error term.

\textit{Choosing the degrees.}
Almost all edge mass on both sides is at degree $L+1$, so
$V_c\sim LJ$ and $V_v\sim LA$. Since $L\asymp M/\tau$ and
$n_0\asymp n$, both ratios are of order $n/\tau$ at fixed $p$.
Also $\ln\max(K,N)=\ln(L+1)=n+O(\ln m)$.

For a target gap $\delta$ and $0\le x\le1$, choose
$
 m=C/\sqrt\delta,\, n=(1+x)W/\delta+6m,\,
 \tau=1/m+c_1xW.
$
Since $n_0\delta\ge(1+x)W+4m\delta$, choosing $c_1$ small
and then $C$ large ensures $\Delta\le\delta$ by~\eqref{eq:rate},
uniformly for $p$ in compact subintervals of $(0,1)$.

Taking $x=0$ gives $\ln\max(K,N)\le W/\delta+O_p(1/\sqrt\delta)$.
For fixed $x>0$, the extra factor $1+x$ allows a larger $\tau$,
giving $V_c,V_v=O_{p,x}(1/\delta)$.
For a single channel or a family of channels with the same price,
$W=0$ and all shifts coincide. Then $n=6m$ and $\tau=1/m$ give
both subexponential degrees and $V_c,V_v=O_p(1/\delta)$ even at $x=0$.

\topic{Exact exponent}
If $\er_p\in\mathcal F$, then $W=\sup_{c\in\mathcal F}L_c$
since $L_{\er_p}=0$. The scalar $x$ in $(1+x)W/\delta$
controls the extra profile width and is unrelated to the
variable-to-check message. Taking $x=0$ gives
\[
 \delta\ln\max(K,N)=\delta[n+O(\ln m)]=W+O_p(\sqrt\delta).
\]
This also bounds the means since $\dc\le K$ and $\dv\le N$.
Section~\ref{sec:known} gives the matching lower bound on the
exponent for each quantity. Thus all four have exponent $W$
even when minimized separately.

For both the BEC--BSC pair and the family of all BMS channels
of capacity $1-p$, $W=\mathsf L(p)$. This gives universality
since randomly erasing outputs can reduce any higher capacity
to $1-p$. Appendix~\ref{sec:numeric} bounds $\mathsf L(1/2)$.

\textit{Fixed rate.}
At capacity $R+\delta$, the channel entropy is $p_\delta=1-R-\delta$.
Since $\Delta\le\delta$, the design rate is at least $R$.
Moving variable edge mass to degree $L+1$ preserves BP success
and decreases $A$ continuously towards $1/(L+1)$.
Since $J(L+1)\to\infty$, we can stop when $1-J/A=R$
without increasing either maximum degree.

The upper bound is uniform near $p=1-R$, and
$\mathsf L(p_\delta)\to\mathsf L(1-R)$. For the lower bound,
apply Section~\ref{sec:known} to $\bsc_{p_\delta}$ using the
optimizer for the limiting channel $\bsc_{1-R}$. Continuity
of $\J$ and uniformity of~\eqref{eq:band} give the same
limiting exponent.\hfill$\square$

\topic{Proof of Corollary~\ref{co:level}}
Since the BEC minimizes the price, strict convexity makes the
price strictly increasing along every segment from $\er_p$.
By continuity, the segment to $\bsc_p$ attains each price
exactly once.

Fix $0<L_*<\mathsf L(p)$ and let $g$ be the binary-input Gaussian
channel of the same capacity. For every sufficiently small
$\epsilon>0$, the revealed mixture $(1-\epsilon)\bsc_p+\epsilon g$
still has price above $L_*$. Hence the segment from $\er_p$
to this mixture crosses $L_*$. These crossings are distinct
because the ratio of the continuous Gaussian mass to the BSC
atom in the reliability distribution is $\epsilon/(1-\epsilon)$.
The family at price $L_*$ has $W=0$, so Theorem~\ref{th:exact}
gives one sequence with subexponential degrees.\hfill$\square$

\section{Polynomial degrees for one channel}\label{sec:poly}
We prove Theorem~\ref{th:upper}. Here $m\ge3$ denotes the prescribed
minimum variable degree. On the BEC, the construction of
Theorem~\ref{th:bec} with $r=m-1$ and a truncation index of order
$1/\delta$ suffices. We now fix a non-erasure channel $c$.

For one channel, $W=0$. In the construction of
Section~\ref{sec:commonlaw}, choose a taper width of $n/6$
at each end of the check profile and set $\tau=6/n$.
Then~\eqref{eq:rate} gives $\Delta=O(n^{-2})$, while the
maximum degrees grow exponentially in $n$.
Here we achieve an exponentially small gap with
$\max(K,N)\le m e^{O_c(n)}$. Thus $n$ of order $\ln(1/\delta)$
suffices, giving polynomial degrees.

To achieve this accuracy, we account for how the shape of the
message distribution changes throughout decoding.
Appendix~\ref{app:scalar} shows that we can then match the first
defect with exponentially small relative error. We leave a margin
larger than this error to rule out nonperfect fixed points
while keeping the gap exponentially small.

\begin{figure}[H]
\centering
\includegraphics[width=\linewidth]{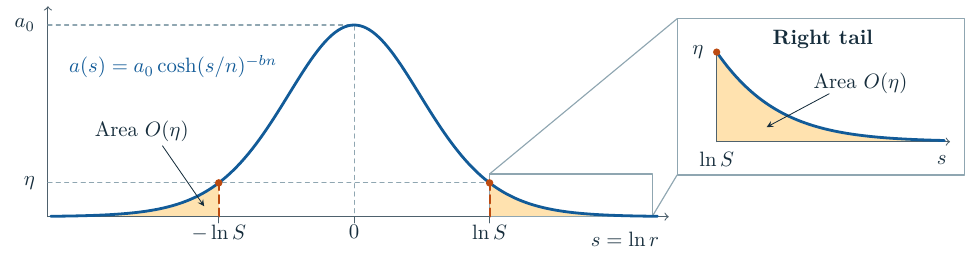}
\caption{The profile $a(s)$ reaches height $\eta$ at $s=\pm\ln S$
and decays exponentially beyond these points. Each shaded tail
therefore has area $O(\eta)$. The inset magnifies the right tail.}
\label{fig:profile-matching}
\end{figure}

Figure~\ref{fig:profile-matching} illustrates how the tails of
the profile control the rate loss from truncation.

\topic{Matching at every scale}
On the BEC, the first defect determines the message distribution.
On a general BMS channel, two messages with the same first defect
can have different shapes. We need one pair of degree distributions
that rules out nonperfect fixed points at every uncertainty level.

We first study ideal updates before imposing degree restrictions.
Let $r>0$ scale the observation rates at a variable. For small
fixed $b>0$ and a large integer $n$, define
\[
 s=\ln r,\quad v=s/n,\quad a(s)=a_0\cosh(v)^{-bn},\quad
 \mathcal A(r)=a(s)/r,\quad
 z=\frac1n\ln\frac{a_0}{\mathcal A(r)}=v+b\ln\cosh v.
\]
Here $\mathcal A(r)$ is the target scaled first defect.
It decreases as $r$ increases, and $z$ measures it on a logarithmic scale. In Section~\ref{sec:commonlaw}, $a$
described the check degree profile. Here it describes how the
area under the variable processing curve is distributed across
logarithmic scales, since $\mathcal A(r)\di r=a(s)\di s$.
We choose a smooth profile with exponential tails.
Choose $a_0\asymp_b n^{-1/2}$ so that $\int_{\R}a(s)\di s=1$.

As on the BEC, we start with the inverse of $\mathcal A$.
We allow a small correction $w$ to the check update,
$
 \mathcal G(y)=\mathcal A^{-1}(y)
 \big[1+w(n^{-1}\ln(a_0/y))\big].
$
Appendix~\ref{app:scalar} shows that the following condition
suffices for $\mathcal G$ to admit a nonnegative mixing measure.
We require $w$ to be real on $\R$ and to extend holomorphically
to the strip $|\Im z|\le20/n$, where $|w|+|w'|=O(b)$.

Let $\mu,\nu$ be nonnegative mixing measures for the variable
and check Poisson components. The factors $t$ and $k$ convert
mixture weights to edge weights up to normalization.
We require
\begin{equation}\label{eq:lawpair}
 \mathcal A(r)=\int t e^{-rt}\mu(\di t),\qquad
 \mathcal G(y)=\int k e^{-ky}\nu(\di k),\qquad
 \int\mu=1,\quad \int\nu=\int_0^\infty\mathcal G(y)\di y.
\end{equation}

At each $r$, we seek a reference loss curve $\mathcal A(r)X$.
Its normalized shape $X=X_{c,r}$, with $X_1=1$, may vary with
the channel and the scale. Checks act on each defect coordinate,
giving $rB_j=\mathcal G(\mathcal A(r)X_j)$.
A variable of type $t$ combines $c$ with Poisson observations at
rates $rB$ for time $t$, giving $Z_{rB}(t)$ as in
Section~\ref{sec:known}. The matching equations are
\begin{equation}\label{eq:polyshape}
 g_z(y)=\frac{\mathcal G(\mathcal A(r)y)}r,\quad B_j=g_z(X_j),\qquad
 U=\frac1{p\mathcal A(r)}\int tR_{Z_{rB}(t)}\mu(\di t),\quad X=U/U_1.
\end{equation}
By~\eqref{eq:obs}, $p\T U=\T R_c\,f_z(\T B)$ with
$f_z(y)=\mathcal A(ry)/\mathcal A(r)$.

Requiring $X=U/U_1$ preserves the shape over one ideal update,
\[
 \mathcal A(r)X\xrightarrow{\text{checks}}rB
 \xrightarrow{\text{variables}}\mathcal A(r)U
 =U_1\mathcal A(r)X.
\]
The scaled first defect changes from $\mathcal A(r)$ to
$U_1\mathcal A(r)$. Since $X_1=1$, the expected sum of squared
incoming reliabilities per unit time is
$rB_1=\mathcal G(\mathcal A(r))=r[1+w(z)]$.
The next lemma shows that a single correction $w$ makes
$U_1$ exponentially close to one at every scale.

Uncertainty cannot increase along BP from the usual initialization,
but our comparison curves need not lie on that trajectory.
Thus $U_1$ may slightly exceed one. We therefore build a decoding
margin into the degree distributions below. We first use matching to compare the total masses of $\mu$ and
$\nu$. We then construct the degree distributions, rule out
nonperfect fixed points and bound the rate loss and degrees.

\begin{lemma}[Scalar matching, Appendix~\ref{app:scalar}]\label{lem:polyscalar}
For the profile $a$ above, one can choose a correction $w$ and
nonnegative mixing measures $\mu,\nu$ satisfying~\eqref{eq:lawpair}
such that $w$ is real on $\R$, extends holomorphically to
$|\Im z|\le20/n$ and satisfies $|w|+|w'|=O(b)$ there.
With this choice,~\eqref{eq:polyshape} has a continuous solution
for all real $z$, where $z=n^{-1}\ln(a_0/\mathcal A(r))$ measures
the target uncertainty on a logarithmic scale.
Moreover, $B\in C^1(\R,\mathcal H)$ and, uniformly in $z$,
\begin{equation}\label{eq:Xpoly}
 |U_1-1|\le e^{-\gamma n},\quad U_1\asymp1,\quad
 1\le X_j\lesssim(1+\ln j)^{1+b},\quad
 \|\partial_z B\|_{\mathcal H}=O(1)
\end{equation}
for some $\gamma>0$ independent of $n$.
\end{lemma}

\noindent\textit{Remark.}
The same $w,\mu,\nu$ achieve exponentially accurate matching
at every scale $r>0$. The reference shape $X$ and observation
rates $rB$ may vary with $r$. In~\eqref{eq:polyshape}, $\mu$
enters the variable update directly and $\nu$ enters the check
update through $\mathcal G$, since
\[
 rB_j=\mathcal G(\mathcal A(r)X_j)
 =\int k e^{-k\mathcal A(r)X_j}\nu(\di k).
\]

\topic{Normalization}
We show that $\int\nu$ is exponentially close to $\int\mu=1$.
Let $\mathcal Q(r)=\int_r^\infty\mathcal G^{-1}(t)\di t$.
By inverse areas and~\eqref{eq:lawpair},
\[
 \mathcal Q(0)=\int_0^\infty\mathcal G(y)\di y
 =\int\left(\int_0^\infty ke^{-ky}\di y\right)\nu(\di k)=\int\nu.
\]
To compare the two masses, consider the potential
\[
 \mathcal P(s)=\sum_j h_j\mathcal Q(rB_j)
 -\frac1p\int H(Z_{rB}(t))\mu(\di t),\qquad r=e^s.
\]
Let $\Xi=B+\partial_s B$, so $\partial_s(rB)=r\Xi$.
Since $\mathcal Q'(rB_j)=-\mathcal G^{-1}(rB_j)=-\mathcal A(r)X_j$,
the check term has derivative $-r\mathcal A(r)\ev{X}{\Xi}$.
For fixed $t$, differentiating the entropy using~\eqref{eq:obs}
and the Fourier isometry gives
\[
 \partial_s H(Z_{rB}(t))
 =-tr\int(\T R_c)e^{-tr\T B}(\T\Xi)\di\spectral
 =-tr\ev{R_{Z_{rB}(t)}}{\Xi}.
\]
Using $r\mathcal A(r)=a(s)$ and the definition of $U$
in~\eqref{eq:polyshape}, we obtain
\[
 \begin{aligned}
 \mathcal P'(s)
 &=-a(s)\ev{X}{\Xi}
   +\frac rp\int t\ev{R_{Z_{rB}(t)}}{\Xi}\mu(\di t)\\
 &=a(s)\ev{U-X}{\Xi}
 =a(s)(U_1-1)\ev{X}{\Xi}.
 \end{aligned}
\]
Since $h_j=O(j^{-2})$, $B_j\le B_1=O(1)$ and
$\partial_s z=O(1/n)$,~\eqref{eq:Xpoly} bounds both
$\|X\|_{\mathcal H}$ and $\|\Xi\|_{\mathcal H}$.
These bounds and $\T B\ge B_1/2\ge1/4$
justify differentiation by Cauchy--Schwarz.

For fixed $j$,~\eqref{eq:Xpoly} and the bounded logarithmic
slope of $\mathcal G$ keep $B_j$ bounded away from zero.
As $r\to0$ and $r\to\infty$,~\eqref{eq:obs} gives entropy
limits $p$ and $0$ for $t>0$. Thus by dominated convergence
$\mathcal P(-\infty)=\int\nu-1$ and $\mathcal P(+\infty)=0$.
Integrating over all scales gives
\[
 \left|\int\nu-1\right|\le\int_{\R}|\mathcal P'(s)|\di s
 \lesssim e^{-\gamma n}\int_{\R}a(s)\di s=e^{-\gamma n}.
\]

\topic{Degree distributions}
All estimates are uniform in $m$. Our decoding margin
$\eta=e^{-\gamma n/2}$ dominates the matching error since
$|U_1-1|\le\eta^2$. Choose $S>1$ with $a(\ln S)=\eta$. Then
$\ln S\sim ns_0$ and $\ln S\le ns_0$, where
$s_0=\operatorname{arcosh}(e^{\gamma/(2b)})$.

For a large integer $I_0$ and small $c_0>0$, let
$I=\max(m,I_0)$ and $u=c_0\mathcal A(IS)$. Use the edge weights
\[
 \underbrace{(1-\eta)t e^{-t/S}(1-e^{-St})\mu(\di t)/p}_{\text{variables}},
 \qquad
 \underbrace{k e^{-uk}\nu(\di k)}_{\text{checks}}.
\]
The factors $e^{-t/S}$ and $e^{-uk}$ suppress large $t$ and $k$.
The factor $1-e^{-St}$ suppresses small $t$ and offsets the
extra erasures represented by $e^{-uk}$ in the next argument.
By~\eqref{eq:lawpair}, the total weights are
\[
 Z_v=\frac{1-\eta}{p}
 [\mathcal A(1/S)-\mathcal A(S+1/S)]\asymp S\eta,\qquad
 Z_c=\mathcal G(u)\asymp IS.
\]
Indeed, symmetry gives $\mathcal A(1/S)=S\eta$ and
$\mathcal A(S)=\eta/S$. Also $\mathcal G(\mathcal A(IS))\asymp IS$,
and scaling its argument by $c_0$ changes $\mathcal G$ by at
most a constant factor.

Normalize each set of weights by its total. Given $t$ or $k$,
draw the excess degree seen from an edge as
\[
 \text{variables}\quad\max\{I,\mathrm{Poisson}(Z_ct)\},
 \qquad \text{checks}\quad\mathrm{Poisson}(Z_vk).
\]
Although $1-\eta$ cancels when we normalize the variable weights,
it remains in $Z_v$. It therefore reduces the mean check excess
degree $Z_vk$, improving check messages at a rate cost of
$O(\eta)$, as we verify below.

\topic{Fixed points}
We show that every BP fixed point $x\to y\to x$ is perfect.
Matching at every scale supplies the reference curves
$F_r=\mathcal A(r)X_{c,r}$. The decoding margin lets us
continue the comparison up to $r=IS$. There the minimum
variable degree forces the remaining uncertainty to vanish.

\textit{Check update.}
Recall that $\ec(\xi)=1-\xi$ is the loss curve of a complete
erasure. To absorb the weight $e^{-uk}$, let $D=Z_vR_x+u\ec$.
If $Y_k$ is the check output from $\mathrm{Poisson}(Z_vk)$
copies of $x$, then $W_{D,k}$ also includes $N$ artificial
erasures, with $N\sim\mathrm{Poisson}(uk)$ independent of $Y_k$.
Even one erases the output, so
\[
 \ec-R_{W_{D,k}}=e^{-uk}(\ec-R_{Y_k}).
\]
Thus, whenever $D\le F_r$ pointwise, averaging with the check
weights $ke^{-uk}\nu(\di k)/Z_c$ gives
\[
 Z_c(\ec-R_y)=\int k(\ec-R_{W_{D,k}})\nu(\di k)
 \ge\int k(\ec-R_{W_{F_r,k}})\nu(\di k)=rB.
\]
Indeed, check processing preserves pointwise order by
Section~\ref{sec:known}, and subtraction from $\ec$ reverses it.
For the last equality, the $j$th coordinate of the integral is
$\int ke^{-k\mathcal A(r)X_j}\nu(\di k)=rB_j$
by~\eqref{eq:lawpair} and~\eqref{eq:polyshape}. Equality of all
coordinates identifies the reference output.

\textit{Variable update.}
Replacing the incoming observations by the reference observations
and removing the minimum excess degree can only increase loss.
For bounded $k$, add erasures to equalize the two Poisson
intensities, apply~\eqref{eq:ops}, then let the cutoff grow.
Bounding $e^{-t/S}$ by one and expanding $1-e^{-St}$ gives
\[
 \begin{aligned}
 D&\le u\ec+\frac{1-\eta}{p}
 \int t(1-e^{-St})R_{Z_{rB}(t)}\mu(\di t)\\
 &=u\ec+(1-\eta)\mathcal A(r)U
 -\frac{1-\eta}{p}\int te^{-St}R_{Z_{rB}(t)}\mu(\di t).
 \end{aligned}
\]
For $r\le IS$, concavity,~\eqref{eq:bounds} and $B_1\le2$ give
$R_{Z_{rB}(t)}\ge d_1(Z_{rB}(t))\ec/2\gtrsim e^{-2ISt}\ec$.
Thus the subtracted term is bounded below by a constant times
\[
 \int t e^{-(S+2IS)t}\mu(\di t)\,\ec
 =\mathcal A(S+2IS)\ec\asymp\mathcal A(IS)\ec.
\]
This offsets $u\ec=c_0\mathcal A(IS)\ec$ for small $c_0$.
Since $U=U_1X$ and $U_1\le1+\eta^2$, we obtain the strict margin
\[
 D\le F_r\quad\Longrightarrow\quad
 D\le(1-\eta)(1+\eta^2)F_r\le(1-\eta/2)F_r.
\]

\textit{Continuing the comparison.}
For small $r$, $D\le F_r$ since $R_x\le\ec$, $X\ge\ec/2$
and $\mathcal A(r)\to\infty$ as $r\downarrow0$.
The set of $r$ satisfying $D\le F_r$ is closed in $(0,IS]$
by continuity.
The strict margin makes this set open as well. To see why, divide both sides by $1-\xi$ for $\xi<1$.
By concavity both quotients are nondecreasing in $\xi$.
The quotient $D(\xi)/(1-\xi)$ has a finite limit $L\ge u$
since $R_x\le\ec$.
By the strict margin, $F_r(\xi_0)/(1-\xi_0)>L$ for some
$\xi_0<1$. This persists for nearby scales by continuity and
covers $[\xi_0,1)$. On $[0,\xi_0]$, compactness and joint continuity
from~\eqref{eq:compact} preserve the comparison for nearby scales.
Hence if the comparison stopped before $IS$, it would still hold
at the boundary by closedness and extend beyond it by openness.
Thus $D\le F_r$ all the way to $r=IS$.

\textit{The minimum variable degree.}
Let $d=Z_vd_1(x)$. Taking first coordinates at $r=IS$ gives
$u\le d+u\le\mathcal A(IS)=u/c_0$.
By the bounded logarithmic slope of $\mathcal G$,
\[
 q=m_1(y)=\frac{\mathcal G(d+u)}{\mathcal G(u)}\gtrsim1,
 \qquad 1-q\lesssim d/u.
\]
Each variable has at least $I$ incoming messages. Since $q$ is
bounded away from zero, for large $I$ and some $c_1>0$,
\[
 \bh(y)^{\max(I,i)}
 \le(1-q)^{\max(I,i)/2}\le(1-q)e^{-c_1(I+i)}.
\]
For $i\sim\mathrm{Poisson}(Z_ct)$, $\E e^{-c_1i}=e^{-(1-e^{-c_1})Z_ct}$.
Averaging over variable types and using $d_1(x)\le\bh(x)$ gives
\[
 d\lesssim (1-q)e^{-c_1I}\mathcal A((1-e^{-c_1})Z_c)
 \lesssim (d/u)e^{-c_1I}\mathcal A(IS)
 \lesssim de^{-c_1I},
\]
since $Z_c\asymp IS$ and $\mathcal A$ has bounded logarithmic
slope. Choosing $I_0$ large forces $d=0$, proving BP success.

\topic{Rate and degrees}
Having proved that BP succeeds, we complete Theorem~\ref{th:upper}
by bounding the gap to capacity, the maximum degrees and the
irregularity on both sides.

\textit{Rate.}
Recall that $J$ and $A$ average reciprocal degrees seen from
an edge. For $P\sim\mathrm{Poisson}(x)$,
$x\E[1/(1+P)]=1-e^{-x}$. Thus the check weights give
\[
 Z_vZ_cJ=\int e^{-uk}(1-e^{-Z_vk})\nu(\di k)
 \le\int\nu=1+O(\eta^2).
\]
For variables we must account for the minimum excess degree $I$.
Let $f_I(x)=x\E[1/(1+\max(I,P))]$. Keeping only $P\ge I$ gives
\[
 1\ge f_I(x)\ge\sum_{j\ge I}e^{-x}\frac{x^{j+1}}{(j+1)!}
 =\Pr(P>I)\ge1-e^{1-x/(2I)},
\]
where the last step uses $\Pr(P\le I)\le e\E[e^{-P/I}]
=\exp(1-x(1-e^{-1/I}))$ and $1-e^{-1/I}\ge1/(2I)$.
Averaging over variable types gives
\[
 pZ_vZ_c A=(1-\eta)\int e^{-t/S}(1-e^{-St})f_I(Z_ct)\mu(\di t)
 \le1.
\]
Each factor lies in $[0,1]$, so the total loss is at most the
sum of the individual losses. By~\eqref{eq:lawpair}, for $h>0$,
\[
 \int(1-e^{-ht})\mu(\di t)=\int_0^h\mathcal A(r)\di r,\qquad
 \int e^{-ht}\mu(\di t)=\int_h^\infty\mathcal A(r)\di r.
\]
The loss from $e^{-t/S}$ is the lower tail. Both $e^{-St}$ and
$1-f_I(Z_ct)\le e^{1-Z_ct/(2I)}$ give upper tails starting at
order $S$, since $Z_c\asymp IS$. Thus for some fixed $c_2>0$,
\[
 1-pZ_vZ_c A\lesssim
 \eta+\int_0^{1/S}\mathcal A(r)\di r+
 \int_{c_2S}^\infty\mathcal A(r)\di r=O(\eta).
\]
Indeed, $\mathcal A(r)\di r=a(s)\di s$ with $s=\ln r$.
The symmetric profile equals $\eta$ at $s=\pm\ln S$ and
decays exponentially beyond these points, since
$(\ln a)'(s)=-b\tanh(s/n)$ and $\ln S\sim ns_0$.
The factor $c_2$ shifts the endpoint by only a constant.

Since BP succeeds, $J/A\ge p$. Combining the two estimates gives
\[
 p\le\frac JA=p\frac{Z_vZ_cJ}{pZ_vZ_c A}
 \le p\frac{1+O(\eta^2)}{1-O(\eta)}=p+O(\eta).
\]
Hence $\Delta=O(\eta)$ and $\dv,\dc\asymp Z_vZ_c\asymp IS^2\eta$.

\textit{Capping the degrees.}
Let $D_{v,e}$ be the variable degree seen from a random edge.
For type $t$ its mean is at most $1+I+Z_ct$. Thus
\[
 \E D_{v,e}\le 1+I+\frac{(1-\eta)Z_c}{pZ_v}
 \int t^2e^{-t/S}\mu(\di t)
 \lesssim I-Z_c\frac{\mathcal A'(1/S)}{\mathcal A(1/S)}
 \lesssim IS^2.
\]
The integral is $-\mathcal A'(1/S)$ by~\eqref{eq:lawpair}.
The bounds use $Z_v\asymp\mathcal A(1/S)$, $Z_c\asymp IS$ and
$r\mathcal A'(r)/\mathcal A(r)=-1-b\tanh((\ln r)/n)$.

Take $k=\lceil CIS^2\rceil$ with $C$ large. By Markov's inequality,
discarding variables above degree $k$ removes at most half the
edges and at most a fraction $\dv/k=O(\eta)$ of the variables.
Treat their inputs to checks as perfect and cap checks at $k$.
As in Appendix~\ref{app:refine}, this preserves BP success and
$D_v\ge m$ at a rate loss of $O(\dv/k)=O(\eta)$.
Retaining at least half the edges keeps the variable mean of
order $IS^2\eta$, and the rate relation gives the same order
for the check mean. Both edge means are at most $k$, so
$V_c,V_v=O(1/\eta)$.

\textit{Choosing $n$.}
Since the gap is exponentially small in $n$, it suffices to
choose $n$ of order $\ln(1/\delta)$. Take the smallest $n$ with
$\eta=e^{-\gamma n/2}\le c_*\delta$ for sufficiently small
fixed $c_*$. Then $\Delta\le\delta$, $\eta\asymp\delta$ and
$V_c,V_v=O_c(1/\delta)$. Since $I=O(m)$ and $\ln S\le ns_0$,
\[
 \max(K,N)\le k=O_c(m e^{2ns_0})
 =O_c(m\delta^{-4s_0/\gamma}).
\]
Thus any fixed $a>4s_0/\gamma$ suffices for small $\delta$.\hfill$\square$

\topic{Open questions}
On the BSC, Theorem~\ref{th:upper} gives polynomial degrees
even without degree-two variables. When degree-two variables
are allowed, can a single sequence of ensembles approach
capacity while simultaneously attaining the three degree
bounds of Theorem~\ref{th:single},
\[
 \dc\asymp\ell,\qquad K\asymp\ell\Delta^{-2/3},\qquad N\asymp1/\Delta?
\]
If so, can we attain the same orders without degree-two variables?

For two BMS channels of equal capacity, Theorem~\ref{th:exact}
shows that equal prices suffice for a common sequence with
subexponential degrees. Is equality of prices also necessary?

\topic{AI assistance}
Before learning of Mergen's result, we had been exploring,
with the help of Claude, whether higher-order stability
conditions could be used to construct capacity-achieving
ensembles with Poisson check degrees, as on the BEC.

When we learned of Mergen's remarkable result, we wondered
whether one could do better than exponential growth in
$1/\Delta$ on a single channel and whether such growth was
indeed the price of universality. Much of this paper grew
out of pursuing these questions with ChatGPT and Codex.
Curiously, starting with the wrong conjecture proved
fruitful. In trying to understand why our original approach
failed, we discovered that approaching capacity on any
non-erasure BMS channel requires increasingly irregular
check degrees, ruling out Poisson checks altogether.
This observation helped guide us towards the constructions
in this paper.

We used AI extensively in developing the proofs and
constructions, particularly in finding ways to match the
density evolution curves with the accuracy needed to
achieve polynomial degrees on a single channel. We also
used it for numerical experiments and in preparing the
manuscript. We do not think we would have arrived at the
results presented here without its help. We take full
responsibility for the contents of this paper.

\begingroup\footnotesize
\let\oldbibliography\thebibliography
\renewcommand{\thebibliography}[1]{\oldbibliography{#1}\setlength{\itemsep}{2pt}\setlength{\parsep}{0pt}}
\bibliographystyle{abbrv}
\bibliography{references}
\endgroup

\appendix

\section{Additional proofs and examples}

\subsection{Refinements for one channel}\label{app:refine}
After Proposition~\ref{prop:price}, we prove the claims in
Theorem~\ref{th:single} on capping check degrees and improving
the classical bound on the mean check degree.
\begin{proof}[Proof of Proposition~\ref{prop:price}]
For $r\ge2$ suppose $\beta=\limsup qJ>0$. Along a subsequence
$\E D_c/q\to1/\beta$ and $D_c/q\Rightarrow T$ with $T\ge1$ by~\eqref{eq:parity}.
For $s>0$,
\[
 \rho(1-s/q)=qJ\E[(D_c/q)(1-s/q)^{D_c-1}]\to L(s)=\beta\E[Te^{-sT}],\qquad
 \int_0^\infty L(s)\di s=\beta .
\]
By~\eqref{eq:area}, $q\psi$ and $pq\lambda$ differ by $o(1)$ in $L^1$.
Since $pq\lambda$ has bounded integral and nonnegative coefficients,
a subsequence converges locally uniformly on $[0,1)$ to a power
series $h$ starting at order $\ge r$. Monotonicity gives the same limit
for $q\psi$, so $h(1-L(s))=s$. Since $h$ vanishes only at zero,
$L(0+)=1$ and inverse areas give $\int_0^1 h=\beta$.

Put $V(t)=(1-t)h'(t)$. Then $V(1-L(s))=-L(s)/L'(s)\le1$ since $T\ge1$,
and $\beta=\int_0^1 V$ by Fubini. At $x=1-1/r$, integrate
$h'(t)\le(t/x)^{r-1}/(1-x)$ against $1-t$ up to $x$ and use $V\le1$
beyond to get $\beta\le(3r-1)/(r(r+1))$.

\topic{A sharper bound for $r=2$}
The key is $|L(s)|\le L(\Re s)$ for $\Re s>0$. Suppose $\beta>25/31$.
Write $h(t)=at^2+h_+(t)$. Repeat the preceding integration with
$h_+'(t)\le(2t)^2(2-a)$ up to $1/2$. Thus $\beta\le17/24+a/16$, so $a>1.569$.

Take $x=0.8$. On the arc $|z|=x$, $\Re z\ge0.674$ we have
$\Re h(z)\ge 2a(\Re z)^2-h(x)>0$ since
$h(x)\le1/2+\ln(5/2)<1.42$ by integrating $h'\le4t$ up to $1/2$
and $h'\le1/(1-t)$ thereafter. Hence $L(h(z))=1-z$ by analytic continuation
from $x$. Taking absolute values gives $\Re h(z)\le h(1-|1-z|)$.

We bound the area by adding four of these nonnegative differences.
Choose $z_i=xe^{i\theta_i}$ on the arc with $|1-z_i|=1-y_i$, where
$y=(92,124,144,157)/200$. For $w=(64,133,258,1476)/500$ we have
\[
 \int_0^x V+\sum_i w_i\big(h(y_i)-\Re h(z_i)\big)\le\tfrac{94}{155}V(x).
\]
Indeed test $h(t)=(t/x)^j$ by linearity and nonnegativity. The left side is
$1-xj/(j+1)+\sum_i w_i((y_i/x)^j-\cos(j\theta_i))$ with
$\cos\theta_i=(1+x^2-(1-y_i)^2)/(2x)$. It is at most $47j/310$
by substitution for $2\le j<60$ and by $1+2\sum w_i<9$ thereafter.
Thus $\beta\le94/155+1-x=25/31$, a contradiction.

\topic{A matching pair for $r=2$}
Put $g(0)=0$, $(1-t)g'(t)=P(1-t)$, $P(y)=1-\sum_{i=4}^{17}a_i y^i$, with
\[
 1000(a_i)_{i=4}^{17}=(980,332,2,4,-640,310,-102,-8,379,-223,-214,269,-103,14).
\]
We chose $P$ for large area subject to nonnegative coefficients
of $g'$ and $1/P$, which control variables and checks respectively. Expansion gives
$q_j=[t^{j-1}]g'$ with $q_1=0$, $0.001\le q_j<4$ for $2\le j\le17$
and $q_j=1$ thereafter.

Write $R=1/P=\sum r_jy^j$ and $B=\sum_{j<250}r_j y^j+y^{250}/(3(1-y))$.
Since $P(1)=0$, $1-PB$ has only powers $250$ through $266$.
Direct calculation gives $0\le r_j\le1$ for $j<250$ and absolute
coefficient sum $<1/3$ for $1-PB$. Thus $R=B+(1-PB)R$ gives
$|r_j-1/3|\le1/3$ for $j\ge250$ by induction.

Define $G^{-1}(y)=e^{-g(1-y)}$, $\rho_*(z)=G(z^d)$ and $f(t)=1-e^{-g(t)/d}$.
These satisfy $f(1-\rho_*(z))=1-z$. Since $g(t)+\ln(1-t)$ is a polynomial,
$G^{-1}$ has a simple zero at zero. Hence $G$ is analytic there with
$G'(0)>0$, and $zG'-G=G\sum_{j\ge1}r_jG^j$ gives nonnegative coefficients successively.
They sum to one by Pringsheim's theorem since $G$ is analytic on $[0,1)$
and $G(1)=1$.

For $f_j=[t^j]f$ put $b_j=1-\sum_{i\le j}f_i$. Since $df'=(1-f)g'$,
$0\le dj f_j\le4b_{j-1}$ for large $d$ by induction.
Indeed $f_1=0$ and $dj f_j=q_j+O(1/d)$ up to $j=17$. Thereafter
\[
 dj f_j=b_{j-1}+\sum_{i=1}^{17}(1-q_i)f_{j-i}
       =b_{j-1}(1+O(1/(dj)))
\]
since $b_{k-1}/b_k\le(1-4/d)^{-1}$ at earlier steps.
Taking logs gives $b_j=j^{-1/d}e^{O(1/d)}$.

Truncate as in Section~\ref{sec:bec} at powers $n,dM$. Since $1-e^{-x}\asymp\min(1,x)$,
$\alpha/(dM)\asymp1-\rho_*(e^{-1/(dM)})=g^{-1}(1/M)\asymp M^{-1/2}$,
also bounding the moved check mass. Thus $\Delta\asymp1/n$, $d\sim q$
and all five orders follow as before. By domination
$dJ\to\int_0^1g=\int_0^1 P=3215973653/4084080000$.
\end{proof}

\topic{Check tails in Theorem~\ref{th:single}}
Let $P_k$ be the check edge fraction above degree $k\ge\dc$.
Capping at $k$ improves BP and increases $J$ by at most $P_k/k\le J$.
Thus $\Delta+P_k/(kA)\gtrsim(Jk)^{-3/2}$ by the bound on $K$
(trivial for negative new rate). Hence $P_k\gtrsim(Jk)^{-1/2}$ up to
$k=a\dc\Delta^{-2/3}$ for small fixed $a$.
If $\lambda_3\gtrsim J$, then $\psi(t)\gtrsim Jt^2$, so
$P_k\lesssim F(1/k)\lesssim(Jk)^{-1/2}$. Capping at
$\lceil\dc\Delta^{-2/3}\rceil$ now costs $O(\Delta)$ and gives
$V_c=O(\Delta^{-1/3})$ by $K/\dc\gtrsim\sqrt{V_c/\Delta}$.

\topic{Cost in the mean}
Along a subsequence attaining $b=\limsup J\ell/\ln(1/m_1(c))$,
$\rho(1-Jx)\ge b\E(1-Jx)^{D_c}-o(1)\ge b(1-x)-o(1)$ for $0\le x\le1$
by~\eqref{eq:parity} and Jensen. Thus $2Q(t)/J\ge(t-1+b)_+^2-o(1)$.
Along decoding take $\bh(y)=s=p/(3\bh(c))$, $q^2=H(\y2)=\sum h_jd_j(y)^2$.
By~\eqref{eq:fourier}, $H(c\vc\y i)\le \bh(c)s^{i-2}q^2$.
Now $\lambda_2\lesssim\psi'(0)=o(J)$, the triangle inequality and $P_c(y)\le A\Delta$ give
\[
 (q-1+b)_+^2\le 2\sum h_j Q(d_j(y))/J+o(1)\le 2q^2/3+o(1).
\]
Put $T(u)=\Pr_y(\sech Z>u)$. For independent copies $D,D'$ of $\sech^2 Z$
the BSC formula above~\eqref{eq:combine} gives
$q^2\ge d_1(\y2)\ge\E\min(D,D')/2=\int_0^1 uT(u)^2\di u$.
By Cauchy--Schwarz on $[s/2,1]$, $s=\int_0^1T\le s/2+q\sqrt{\ln(2/s)}$,
so $1-b\ge(1-\sqrt{2/3})s/(2\sqrt{\ln(2/s)})$.

\topic{Capping degrees}
A polynomial bound on any of $\dc,K,N$ suffices for all three by $K\ge\dc$,
Lemma~\ref{lem:var} and truncation. Retain only variables of degree $\le k$,
of node mass $1-u$ and edge mass $z>0$. Replace $\rho(x)$ by
$\rho(1-z+zx)$, giving perfect information on discarded inputs.
Then $\tilde A=A(1-u)/z$ and $\tilde J\le J/z$. Capping checks at $k$
as well costs at most $u/(1-u)+1/(k\tilde A)$ in total rate.
For $\Delta\le\delta\le1$, $k=\lceil4\dc/\delta\rceil$ and $u\le\dv/k$ give loss $\le\delta$.

For $\dc=O(\ell)$ on a non-erasure channel, the proof of Lemma~\ref{lem:var} gives
$u\lesssim\sqrt\Delta+1/k$.
For $\Delta\le\delta^3$ truncate variables at $k=\lceil C/\delta\rceil$ for large $C$
to get gap $\le\delta$. If $\liminf\Pr(D_v=3)>0$, capping checks gives
all five orders by Theorem~\ref{th:single}.

\subsection{Concavity from loss-curve order}\label{app:stability}
\begin{proof}[Proof of Lemma~\ref{lem:shift}]
Each $D_j^{-\alpha}$, $\alpha>0$, is a moment of $W_{D,s}$ mixed
against $s^{\alpha-1}\di s/\Gamma(\alpha)$. Multiply independent marks
to get $B=B(t)$. Put $X=\X(B)$. Define self-adjoint multipliers $I_*,J_*$
by $B_j/X_j$ in coordinates and $\T R_c/(p(\T B)^2)$ in transforms. Then
\begin{equation}\label{eq:invariant}
 I_*X=B,\qquad J_*B=X,\qquad \mathcal L=J_*I_*,\qquad
 \mathcal L X=X,\quad\mathcal L^*B=B .
\end{equation}

\topic{Order}
$I_*$ mixes $C_a$ in~\eqref{eq:ops} against the product marks $\pi$ for $B_j/X_j$,
and $J_*$ mixes $V_a$ from $Z_B(s)$ against $s\di s/p$. Indeed these operators
multiply coordinates by $a^{2j}$ and transforms by $\bh_\omega(y)$, respectively.
The norms are integrable by $\int a^2\di\pi=B_1/X_1$ and~\eqref{eq:bounds}.

Both preserve pointwise order even for $F\ge0$ with moments in $\mathcal H$.
First approximate in $L^1$ on compact subsets of $[0,1)$ by polygons,
using geometric decay of $K_j$ there and $L^1$ boundedness for fixed $a$.
Then remove the cutoff by coordinate domination in $\mathcal H$ and
monotone convergence of output moments, which identify functions a.e.
Take differences for signed inputs.

\topic{Contraction}
$\mathcal L$ is symmetric in $[F,G]=\ev F{I_*G}$. On the dense span of message losses,
$|F|\le CX$ since $R_y\le\ec\le X/X(0)$. Thus $|\mathcal L^m F|\le CX$
also coordinatewise. Hence $a_m=[\mathcal L^m F,\mathcal L^m F]^{1/2}$ is bounded and
$a_m^2=[\mathcal L^{m-1}F,\mathcal L^{m+1}F]\le a_{m-1}a_{m+1}$.
Hence $a_1\le a_0$, also by continuity on $\mathcal H$.

Set $b_j=\ln(D_j/E_j)$ and $G_j=b_jX_j=O_p(1+\ln^2 j)$.
Then $\dot B=I_*G$ and $\dot X=-J_*\dot B$ in $\mathcal H$ by~\eqref{eq:cons}
since $1/[(\T B(t+h))(\T B(t))]$ is bounded and converges in measure. Hence
\[
 \dot\Phi=\sum h_j b_j(1-X_j B_j),\qquad
 \ddot\Phi=\ev{\dot B}{J_*\dot B}-\sum h_j b_j^2X_j B_j
 =[G,(\mathcal L-\I)G]\le0.
\]
The tangent at zero gives~\eqref{eq:diff}.

\topic{Strictness}
For nonconstant $B_j$, let $F=\mathcal LF$, $Q=I_*F$. Subtract a multiple of $(X,B)$
so $\ev Q X=0$. Write $f(z)=\sum h_jF_jK_j(z)$ and $q$ similarly for $Q$.
Both are analytic for $|z|<1$ and $q(z)=\int a^2f(az)\di\pi(a)$.
By $F=J_*Q$, $I_*X=B$ and $|J_*(B\operatorname{sgn}f)|\le X$,
\[
 \int |q|X\le\iint a^2|f(az)|X(z)\di\pi(a)\di z
 =\int |f|B=\ev Q{J_*(B\operatorname{sgn}f)}\le\int |q|X.
\]
Cauchy--Schwarz gives absolute convergence. Some contributing factor, say $D$, has $D_2>D_1$. Under $U^2$ weighting
$W_{D,s}$ has second moment $e^{-s(D_2-D_1)}\to0$, so $a^2\di\pi$ charges
arbitrarily small positive $a$. Equality precludes cancellation since $X>0$.
Thus $f$ near $0^+$ fixes the sign of $q$ a.e., so $\int qX=0$ forces $Q=F=0$.

For $D\ne E$ and $0<t<1$, $B_j$ and $G_j/X_j$ are nonconstant.
Thus $G$ cannot be fixed and $\ddot\Phi<0$.
\end{proof}

\subsection{The universal exponent at capacity one half}\label{sec:numeric}
For $c=\bsc_{1/2}$ take $s=0.999$ and mix four BSCs with an erasure using
\[
 D_j=1-P(s^j),\qquad P(x)=0.269x+0.187x^{17}+0.219x^{125}+0.282x^{609}.
\]
Put $R=\T\rate(D)$,
$A_j=\max\{\ln(D_j/D_1),\ln(jD_1/D_j)\}/D_j$.
By~\eqref{eq:diff} for $D/D_1$ and isometry,
\[
 0\le\mathsf L(1/2)-p\J(D)
 \le p\|A\|_{\mathcal H}\left\|\T D-\frac{\T R_c}{pR}\right\|_{L^2(\spectral)}.
\]
The script \texttt{42-check-universal-exponent.py} certifies $0.02724<p\J(D)<0.027243$
and norms below $1.07$ and $0.00089$ by rational intervals.

Write $b_\omega(t)=\sqrt{1-t}\cos(\omega\operatorname{atanh}\sqrt t)$.
For $1/(1-P(x))=\sum a_k x^k$,
$R=1+\sum_{k\ge1}a_k[1-b_\omega(s^k)]$.
On $|\Im\omega|\le1/2$, $|b_\omega|\le1$, $\Re R\ge1$, $|R|\le47$.
Thus both integrands including the density of $\spectral$ are bounded by
$32e^{-3|\Re\omega|/2}$. Shifting to the strip edges and using Poisson
summation, the trapezoid rule of step $1/12$ through $|\omega|=20$
costs at most $86/(e^{12\pi}-1)+43e^{-30}<10^{-11}$.
Truncate at $N=30000$. Since $\sum a_k<24$ and
$1-b_\omega(s^k)\le(1+\omega^2)s^N$ for $k>N$, the errors in $R$ and the
log sum are below $10^{-9}$ on this grid. For $\|A\|^2$ use
$\sum_{j>N}h_j A_j^2\le\int_N^\infty(\ln x/x)^2\di x$ since $D_N>0.99$.

\subsection{Two universal designs at rate one half}\label{sec:exponent}
In Mergen's family~\cite{Mergen26} put $\mathcal H_j=\sum_{i=1}^j1/i$ and
\[
 \rho(z)=Z^{-1}\sum_{i=1}^M(1+b/i)z^i,\quad Z=M+b\mathcal H_M,\qquad
 U_n(z)=n^{-1}\sum_{i=k}^{k+n-1}z^i .
\]
Mix $U_n,U_{n+1}$ to give $A=2J$ with $n$ maximal.
For Mergen's $(k,b,M)=(89,4,10^{190})$ and our $(2,2,10^{70})$,
$ZJ=\mathcal H_{M+1}-1+bM/(M+1)$ gives the stated means.
Both have $\rho'(1)\le M/2$ and $n/Z>0.49$ since at $l=\lfloor0.49Z\rfloor+1$,
$l\int U_l=\mathcal H_{l+k}-\mathcal H_k>2lJ$ by
$0<\mathcal H_j-\ln j-\gamma<1/(2j)$.

At a nonperfect fixed point with $H(c)\le s=0.49$ put $r=m_1(x)$, $v=1-r$,
$u=\rho(r)$ and $H_i=H(c\vc\y i)$. By duality and telescoping,
\[
 G=H(x)-H(x\vc y)=\sum_j h_jd_j(x)\rho(m_j(x))
   =\sum_{i\ge0}\lambda_{i+1}(H_i-H_{i+1})\le H_2/n .
\]
Sum geometrically and use $\sum_{i=1}^M r^i/i\ge(1-r^M)\ln(1/v)$ at $j=1$.
Then $ZG\ge(1-r^M)[1-H(x)+2h_1v\ln(1/v)]\ge1-r^M$.
For $3/8\le v\le H(x)\le1/2$ the log term is at least $1/2$.
Otherwise $m_j(x)\ge r^j$ and $\sum_{j>i}h_j\le h_1/(2i)$ for $i\ge1$
give $H(x)\le v[1+(h_1/2)\ln(1/v)]\le2h_1v\ln(1/v)$.

For $u\le1/2$, $H_i-H_{i+1}\ge h_1uH_i^2$ by duality and $H_i^2\le d_1(c\vc\y i)$.
Taking reciprocals gives $H_2\le s/(1+2h_1su)\le s(1-u^2)$ since $2h_1s>2/3$.
For $u\ge1/2$, $H_2\le\bh(c)\bh(y)^2\le\sqrt s(1-u)\le s(1-u^2)$.
Jensen gives $u^2\ge r^M$, so $nG\le s(1-r^M)$, contradicting $n/Z>s$.

\section{Proof of the scalar matching lemma}\label{app:scalar}
For each correction $w$ we solve for the shape $X$. We then choose $w$ to cancel
the low frequencies of $U_1-1$ in $z$. To bound the remaining frequencies we
approximate the shape on complex strips. We construct these approximations
using the inverse on frequency bands in log-likelihood (Lemma~\ref{lem:bandinv})
and compare them in $\mathcal H$ (Lemma~\ref{lem:polyinv}).

\subsection{Positive measures and the shape equation}
For $|\Im z|\le1/2$, $v=z-b\ln\cosh v$ is a contraction on
$|\Im v|\le1$ since $\tanh v$ is bounded there. Thus $v(z)$ is
holomorphic with $v'=1+O(b)$. As
$\mathcal A^{-1}(y)=\exp(nv(n^{-1}\ln(a_0/y)))$, both $F=\mathcal A,\mathcal G$
extend to $|\arg y|\le2$ with $yF'/F=-1+O(b)$.
The inverse Laplace density is
\begin{equation}\label{eq:contour}
 g(t)=(2\pi i t)^{-1}\int_{\Gamma} e^u F(u/t)\di u
                 =(1+O(b))F(1/t)/t.
\end{equation}
Here $\Gamma$ runs from infinity on the ray $-2$ to the unit circle,
around the right and out on the ray $2$ (angles in radians).
Divide by $F(1/t)$, use $u^{-1}\exp(O(b)(1+\ln|u|))$ and the residue at zero.
For the transform identity substitute $u=tv$, deform to joining radius
$0<h<y$ and integrate against $e^{-yt}$. The integral of $F(v)/(y-v)$
closes on the right, with absolute convergence. Integrating gives~\eqref{eq:lawpair} since $\int\mathcal G\asymp\int\mathcal A^{-1}=\int\mathcal A=1$.

The rate $B$ mixes marks $W_{X,t}$ with the inverse density of $g_z$.
Thus $X\mapsto U/U_1$ is continuous by~\eqref{eq:obs} and the log slopes,
giving a fixed point on~\eqref{eq:compact} by Schauder. The first two bounds
of~\eqref{eq:Xpoly} follow from the log slopes,
$d_1(c)e^{-rtB_1}\le d_1(Z_{rB}(t))$ and
$d_j(Z_{rB}(t))\le\min(1,je^{-rtB_1/2})\le e\,e^{-rtB_1/(2+2\ln j)}$.

\subsection{Growth of the moments}
As $b\to0$, $n\to\infty$, assume $\sup|w|=o(1)$, $\sup|w'|\le nb$
on the strip. Then $f_z,g_z\to1/y$ locally. In any coordinate limit
of~\eqref{eq:polyshape}, $B_j=1/X_j$ and $U_1X=\X(B)$ by dominated
convergence. Thus $U_1=1$ by~\eqref{eq:cons} and $X=\dstar:=D_*$,
$B=\bstar:=\rate(\dstar)$ by Lemma~\ref{lem:shift}. Include this stationary
case below by taking $w=0$, $f_z=g_z=1/y$.

Write $X=\int\delta_u\di\mathcal D$, $B=\int(\ec-\delta_u)\di\Lambda$ using the BSC loss curves defined in Section~\ref{sec:known}.
Indeed~\eqref{eq:Xpoly} rules out mass at one in~\eqref{eq:compact}.
Assign signs with probabilities $(1\pm\tanh u)/2$.
For $0<\Re\lambda\le1$ the Laplace transform is
$\widehat{\delta_u}(\lambda)=\cosh((1-\lambda)u)/\cosh u$ for finite $u$,
with $\widehat E(1+i\omega)=\T E(\omega)$. Observations add, so
\begin{equation}\label{eq:stat}
 pU_1\widehat X(\lambda)=\widehat R_c(\lambda)f_z(\widehat B(\lambda)),
 \qquad g_z(y)=f_z^{-1}(y)[1+w(z-n^{-1}\ln y)].
\end{equation}
Put $j(R)=\lceil e^{2R}\rceil$, $D(R)=X_{j(R)}$, $H(R)=1/B_{j(R)}$
and $q_c=\Pr(U_c<1)>p$.
\begin{lemma}[Moment growth]\label{lem:growth}
Let $C=q_c/p$ and $0<\xi<1$ solve $\pi\xi/\sin(\pi\xi)=C$.
For $Q=D,H$ and $t>0$ we have
\begin{equation}\label{eq:scaleunif}
 Q(Rt)/Q(R)\longrightarrow t^\xi\ (b\to0,\ n,R\to\infty),
 \qquad (R/S)^{\xi-\epsilon}\lesssim Q(R)/Q(S)
 \lesssim(R/S)^{\xi+\epsilon}\quad(R\ge S\ge1)
\end{equation}
for fixed small $\epsilon>0$, small $b$ and large $n$.

In particular every stationary shape has $X_j=(\ln j)^{\xi+o(1)}$.
Also $\widehat B(1/R)\asymp1/H(R)$ and, in the limit of~\eqref{eq:scaleunif},
for each fixed $s$ with $\Re s>0$,
\begin{equation}\label{eq:scalelap}
 \widehat X(s/R)/D(R)\to\Gamma(1+\xi)s^{-\xi},\qquad
 H(R)\widehat B(s/R)\to\Gamma(1-\xi)s^\xi .
\end{equation}
\end{lemma}
\begin{proof}
The moment kernel $\chi_x(u)=1-\tanh^{2j(x)}u$ counts mass up to $x$.
Indeed $|\chi_x(u)-\mathbf1_{u\le x}|+|\chi'_x(u)|\lesssim e^{-2|u-x|}$
for $x,u\ge0$ since $1-\tanh^2u\asymp e^{-2u}$.
For $|\phi|+|\phi'|\lesssim e^{-\sigma x}$, $\sigma>0$, replace $\mathbf1_{u\le Rx}$
by $\chi_{Rx}(u)$ in $\phi(u/R)=-\int_{u/R}^\infty\phi'(x)\di x$ to obtain
\begin{equation}\label{eq:step}
 \phi(u/R)=-\int_0^\infty\chi_{Rx}(u)\phi'(x)\di x+q(u),\qquad
 |q(u)|+|q'(u)|\lesssim R^{-1}e^{-\sigma u/R}
\end{equation}
for large $R$. For $\phi(x)=e^{-sx}$, $\Re s=\sigma$, the cosh formula allows
$\widehat{\delta_u}(s/R)$ on the left with the same bounds. Then
$|q(u)|\lesssim_s u^2/R$ for $u\le1$ since $1-\chi_x(u)\lesssim u^2e^{-2x}$
and $1-\widehat{\delta_u}(s/R)=O_s(u^2/R)$.
Thus with $L_s f=\int_0^\infty e^{-sx}f(x)\di x$ and $\eta=s/R$,
integration against $\mathcal D$ and taking complements against $\Lambda$ give
\[
 \eta L_\eta D=\widehat X(\eta)+O_s(\widehat X(\sigma/R)/R),\qquad
 \eta L_\eta(1/H)=\widehat B(\eta)+O_s(B_1/R).
\]
At $\eta=1/R$, monotonicity and $\widehat B(\eta)\ge\eta B_1/2$
by concavity give $\widehat X(\eta)\gtrsim D(R)$,
$\widehat B(\eta)\gtrsim1/H(R)$. The reverse bounds follow from
\eqref{eq:stat} and the log slopes since $f_z(1/H(R))\sim D(R)$ uniformly.
Thus $V(R)=\int_0^R\di x/H(x)\asymp R/H(R)$.
Integrate $V'/V\gtrsim1/R$ and use the log slopes to get
$Q(R)/Q(S)\lesssim(R/S)^{1-\eta_0}$ for some $\eta_0>0$.

\topic{Scaling limits}
By monotonicity and the log slopes the ratios for $D,H$ have a
common subsequential limit $f(t)$ at continuity points. The power
bound gives domination and $H(R)=o(R)$, so for $\Re s>0$
$\widehat X(s/R)/D(R)\to sL_s f$ and
$H(R)\widehat B(s/R)\to sL_s(1/f)$.
For real $s>0$ use $\widehat R_c(s/R)\to q_c$ and the log slope $-1+O(b)$ of $f_z$.
Thus~\eqref{eq:stat} gives $s^2L_s(f)L_s(1/f)=q_c/p=C$.
Since $C>1$, letting $s\to\infty$ rules out $f(0+)>0$.
Laplace uniqueness gives $\di f*(1/f)=C$ almost everywhere on $(0,\infty)$.
An atom would make this convolution unbounded just to its right.
Thus $f$ is continuous and $f(1)=1$.

\topic{Comparison}
Two solutions $f,g$ ordered on $(0,a]$ and equal at $a$ agree there.
Convolve $\di f*(1/f)=C$ with $\di g$ and subtract the result from
the identity with $f,g$ interchanged to obtain
\[
 C(f-g)=(\di f*\di g)*[(f-g)/(fg)]\quad\text{a.e.}
\]
Thus $f=g$ at $a-u$ for every $u\in(0,a)$ in the support of $\di f*\di g$.
Otherwise the right side stays away from zero just left of $a$.
Iteration gives equality at each positive $a-ku$, $k\in\mathbb N$.
Such $u$ are arbitrarily small since $f,g$ vanish only at zero, proving the claim by continuity.

Fix $t>1$ and take a sequence attaining the joint limsup or liminf of
$D(Rt)/D(R)$. Replacing $R$ by $Rx$ shows $f(tx)/f(x)$ is extremal at one,
so the ordered solutions $f(tx)/f(t)$ and $f(x)$ agree on $[0,1]$.
Hence on replacing $x$ by $x/t$, the ratio $f(x)/x^\xi$ changes by the
fixed factor $t^\xi/f(t)$. Its maximum or minimum on $(0,1]$ is therefore
attained at some $a\in[1/t,1]$. Now $f(ax)/f(a)$ and $x^\xi$ (a solution
by the beta integral) are ordered. Equality at $1/t$ gives $f(t)=t^\xi$.
Reciprocation covers $t<1$ and iteration at $t=2$ gives the power bounds.
Substituting $f(x)=x^\xi$ gives~\eqref{eq:scalelap}.
\end{proof}

\subsection{Uniqueness and the linearized inverse}
Let $I$ multiply coordinates by $-g'_z(X_j)$ and $J$ multiply transforms
by $-\widehat R_c f'_z(\widehat B)/p$.
\begin{lemma}\label{lem:polyinv}
For small $b$ and large $n$, \eqref{eq:polyshape} has a unique solution and
\begin{equation}\label{eq:polyinv}
 (E,v)\mapsto ((U_1\I-\tau JI)E+vX,E_1),\qquad 0\le\tau\le1,
\end{equation}
has uniformly bounded inverse on $\mathcal H\times\R$.
\end{lemma}
\begin{proof}
At stationarity $I_*$ is compact since $\dstar_j\to\infty$, so Fredholm
reduces invertibility to injectivity. In the kernel,
$F=E-\ev E{\bstar}\dstar$ solves $F=\tau\mathcal LF$ by~\eqref{eq:invariant}.
In Appendix~\ref{app:stability} we proved contraction in $[\cdot,\cdot]$
and simplicity at one for nonconstant $\bstar$. Thus $\ev F{\bstar}=0$
forces $F=0$, and $E_1=0$ gives $E=v=0$.

Now $I\to I_*$ in norm by~\eqref{eq:scaleunif}, while $J\to J_*$ strongly
by boundedness and convergence in measure of its multipliers.
Hence $JI\to J_*I_*$ in norm by compactness, giving uniform invertibility.
The same limits hold for divided differences between two shapes,
even for different corrections, with either shape in the scalar column.
For the same correction subtraction gives the homogeneous system at
$\tau=1$, hence uniqueness and, by compactness, continuity in $z$.
\end{proof}

\subsection{Damping at high frequencies}
Checks multiply reliabilities, so let $V_t$ sum the jumps $v(u)=-\ln\tanh u$
of a Poisson process with intensity $\di t\,\mathcal D(\di u)$ up to time $t$.
Then $W_{X,t}$ has absolute half log-likelihood $h(V_t)$, where
$h(v)=\operatorname{atanh}(e^{-v})$. Mixing these marks off zero with the
inverse density of $g_z$ gives $\Lambda$. Thus also for real $j>0$,
$\E e^{-2j V_t}=e^{-tX_j}$ and $B_j=g_z(X_j)$, where
$X_j=\int(1-\tanh^{2j}u)\di\mathcal D$.
Likewise $\mathcal D$ mixes the finite parts of $Z_B(t)$ with the inverse
density of $f_z/(pU_1)$.

\begin{lemma}[Damping]\label{lem:damp}
For $\lambda=1/R+i\omega$, $R\ge1$, put $l=\min(R,\max(1,1/|\omega|))$.
For small $b$ and large $n$, $\Re\widehat B(\lambda)\gtrsim1/H(l)$.
For $T=\ln|\omega|$, as $b\to0$ and $n,T\to\infty$,
$\Re\widehat B(\lambda)\asymp B_{1/(2T)}\to\infty$ uniformly in $R$.
\end{lemma}
\begin{proof}
Let $Y_t$ sum the signed jumps of intensity $t\Lambda$, absolutely convergent
since $X_{1/2}\ge1/2$ gives $B_{1/2}\lesssim1$ and $B_j\to0$ excludes infinite jumps.
Put $\Psi(\omega)=\int(1-\cos(\omega u))\di\Lambda$. Since
$0\le\widehat{\delta_u}(1/R)\le1$, the cosh formula gives
\[
 \Re\widehat B(\lambda)\ge\widehat B(1/R),\qquad
 |\Re\widehat B(\lambda)-\Psi(\omega)|\le\widehat B(1/R).
\]
In particular $\Re\widehat B(\lambda)\ge\Psi(\omega)/2$.
For $S=1/|\omega|$ take $R=S/d$ in the second bound.
Apply~\eqref{eq:scalelap} at $d+i$ and $d$, then let $d\downarrow0$ to get
$H(S)\Psi(\omega)\to\Gamma(1-\xi)\cos(\pi\xi/2)>0$.

At stationarity $\mathcal D((0,\infty))=\infty$ by moment growth,
so every rational time interval contains a jump almost surely.
Thus $V_t$ visits each finite value at most once and $\Lambda$ is diffuse.
Restricting to a compact subinterval of $(0,\infty)$ of positive limiting
mass, weak convergence of $\tanh^2 u\di\Lambda$ gives $\Psi\gtrsim1$ on
compact frequency sets away from zero.

If $a=\mathcal D(\{0\})>0$ at stationarity,
$\int\di\Lambda=1/a$ by $B_j=1/X_j$ as $j\downarrow0$. Only erasure
without arrivals gives zero, so $a=\Pr(U_c=0)\int_0^\infty e^{-t/a}\di t/p<a$.
Thus $x=X_{1/(2T)}\to0$ by comparison with $X_s\to\dstar_s$ for each
fixed $s>0$, then $s\downarrow0$. Hence $B_{1/(2T)}=g_z(x)\to\infty$.

\topic{High frequencies}
The upper bound follows from $1-\cos(\omega u)\lesssim\min(1,e^Tu)\lesssim\tanh^{1/T}u$.
For the lower bound take $1/16\le tx\le1/8$, of mixing mass $\asymp g_z(x)$
by~\eqref{eq:contour}. It suffices to keep $\omega h(V_t)$ away from
$2\pi\mathbb Z$ with probability bounded below.

\topic{Selecting jumps}
To vary the phase even for atomic channels we switch a few jumps on and off.
Take an integer $k>2/\xi$ and independent Poisson samples $i=1,\ldots,k$ of intensity $\mathcal D/k$.
With probability tending to one every $a\in[1/4,3/4]$ admits one mark $u_i$
per sample with $|\sum_i u_i-Ta|\le L$ for large fixed $L$.
Indeed in sample $i$ give $u/T$ mass $ke^{-u/T}/D(T)$ to obtain $\mu_i$.
For $|\theta|\le T$ and $l=T/\max(1,|\theta|)$,
\[
 \E\widehat\mu_i(\theta)
 =\frac{\widehat X((1+i\theta)/T)+O(1)}{D(T)}
 =O(D(l)/D(T)).
\]
Restoring signs costs $O(e^{-u})$ per mark. Apply~\eqref{eq:stat} and
$|f_z(y)|\le f_z(\Re y)$ with the lower bound just proved for $|\theta|/T\le1$.
The Poisson variance is $O(1/D(T))$, so~\eqref{eq:scaleunif} bounds
$\E|\widehat\mu_i(\theta)|$ by $C(1+|\theta|)^{-\nu}$ for $1/k<\nu<\xi/2$.
Hence~\eqref{eq:scalelap}, independence and dominated convergence give
$\mathbf1_{|\theta|\le T}\prod_i\widehat\mu_i\to\widehat\gamma^k$
in mean $L^1$, where $\gamma(\di y)=e^{-y}\di(y^\xi)$.
For $K(y)=(1-y^2/L^2)(\sin(y/4)/(y/4))^4$ of bandwidth one, Fourier inversion gives
\[
 T\int K(T(y-a))\di(\mu_1*\cdots*\mu_k)(y)
 \longrightarrow \frac{\di\gamma^{*k}}{\di y}(a)\int K
\]
uniformly in $a$ in probability. The limit is positive there for large $L$,
while $K\le0$ outside $[-L,L]$, proving the selection.

\topic{Varying the phase}
Thin the pooled jumps $v(u)$ by independent fair coins and add an independent
$r\sim V_{t-1/2}$ to obtain $V_t$. With probability bounded below,
the unthinned sum $S\sim V_1$ is at most one and $1\le r\le T/2$,
since $\E e^{-2S}=e^{-1}$, $\E e^{-2r}=o(1)$ and $\E e^{-r/T}\ge e^{-1/8}$.
Before thinning select marks for $Ta=(T-r)/2+2L$. Reveal all other coins
and add their retained jumps to $r$ to get $r'$.
For $\phi_I=\omega h(r'+\sum_{i\in I}v(u_i))$, the mean value theorem gives
\[
 \Big|\sum_I(-1)^{|I|}\phi_I\Big|
 =e^T|h^{(k)}(z)|\prod_i v(u_i)
 \asymp_k e^{T-r-2\sum_i u_i},\qquad r\le z\le r+1,
\]
by the $\operatorname{atanh}$ series and $v(u_i)\asymp e^{-2u_i}$ for $v(u_i)\le1$.
The exponent lies in $[-6L,-2L]$. For large fixed $L$ the difference is
bounded away from zero and less than one. Thus at least one of the $2^k$
equally likely phases stays away from $2\pi\mathbb Z$.
\end{proof}

\subsection{The inverse on frequency bands}
At wavelength $l\ge1$ the check update must offset a factor $D(l)H(l)$ at variables.
Choose conjugate exponents $r,r'$ with $\epsilon=1/r<\min(\xi,1-\xi)/10$. On the signed line take a smooth even dyadic partition
$\Pi_l$ of frequencies $|\omega|\asymp1/l$, $l\in2^\mathbb Z$.
For $F=\sum_l\Pi_l F$ in tempered distributions put
\[
 |F|_l=l^\epsilon\|\Pi_lF\|_{r'},\qquad
 \|F\|_{N(W)}=\sup_l |F|_l/W(l),\qquad
 W_D(l)=l^\epsilon D(l),\quad W_B(l)=l^\epsilon/H(l)
\]
for $l\ge1$. Below one use $W_D(l)=W_B(l)=l^{-\epsilon}$,
$D(l)=H(l)=1$ in band estimates.
Write $\mathcal D_0,\mathcal B_0$ for $N(W_D),N(W_B)$ restricted
to BSC sign symmetry, i.e. $F(\phi)=F(\phi^\#)$ where
$\phi^\#(u)=\sum_\pm(1\pm\tanh u)\phi(\pm u)/2$.

For $F$ in either unit ball and $R,m\ge1$ we use the test
\begin{equation}\label{eq:bandtest}
 V_r(\phi)\le1,\quad \|\phi'\|_r\le m^{1-\epsilon},\quad
 \|\phi\|_1\le Rm^\epsilon
 \quad\Longrightarrow\quad |F(\phi)|\lesssim m^\epsilon(1+W(R)).
\end{equation}
Here $V_r$ is the supremum of the $\ell^r$ norms of successive increments.
A band contributes at most a constant times
\[
 W(l)\min\{l^{1-\epsilon}\|\phi'\|_r,V_r(\phi),\|\phi\|_1/l\}.
\]
Indeed insert a wider cutoff. Its mean-zero kernel gives the first two
bounds by integrating differences, using
$\|\phi(\cdot+h)-\phi\|_r\le |h|^\epsilon V_r(\phi)$ by summing on grids
of spacing $|h|$. The last follows by Young's inequality.
Switch bounds at $1/m$ and $R$ and sum geometrically by~\eqref{eq:scaleunif}.
This also gives completeness and, by weak extraction on each band,
compactness of unit balls in distributions.
Both spaces embed in $\mathcal H$. Testing $1-\tanh^{2j}u$ gives
polynomial growth in $\ln j$. Applying $F$ to $\T \delta_u$ gives
$\T F(\omega)=F(\sech u\cos(\omega u))=O_F(1+|\omega|)$ by~\eqref{eq:bandtest}
and the exponential tail of $\spectral$. Coordinates separate by weighting
with $\sech^2u$ and polynomial approximation in $\tanh^2u$ in $C^1[0,1]$.

\begin{lemma}\label{lem:bandinv}
For small $b$ and large $n$, $I:\mathcal D_0\to\mathcal B_0$ and
$J:\mathcal B_0\to\mathcal D_0$ are uniformly bounded, as is the
inverse of~\eqref{eq:polyinv} on $\mathcal D_0\times\R$.
\end{lemma}
\begin{proof}
\topic{Variables}
Convolution with $Y_t$ on band $l$ costs $O(e^{-ct/H(l)})$ in $L^{r'}$.
Indeed insert a wider smooth cutoff and interpolate its $L^1$ bound with
the $L^2$ bound from $|\E e^{i\omega Y_t}|=e^{-t\Psi(\omega)}$ and
Lemma~\ref{lem:damp} as $R\to\infty$. For $J$, mixing with $c$ and
$t/p$ times the inverse density of $f_z$ costs
$O(-f'_z(c_0/H(l)))=O(D(l)H(l))$, improved to $o(1)$ as
$b,l\to0$, $n\to\infty$ by damping. Omitting $t$ gives $|X|_l\lesssim D(l)$.
First truncate time. Finite BMS convolution preserves symmetry and multiplies
Laplace transforms by sign averaging (use~\eqref{eq:bandtest} on translates).
Then apply the band bounds.

\topic{Checks}
For a mark $t$ put $a=\tanh t$, $\sigma_a(u)=\operatorname{atanh}(a\tanh u)$, $t_1=1+t$. For unit input $E\in\mathcal D_0$,
\begin{equation}\label{eq:markbound}
 |C_a E|_l\lesssim a^\epsilon W_D(t_1)\min(1,t_1/l)(1+l^{-\epsilon}).
\end{equation}
By duality it suffices to test against $\phi(\cdot/l)$ with
$\|\phi\|_{W^{2,r}}\lesssim1$, as obtained by filtering a unit $L^r$ test.
Put $P=(\phi(\cdot/l))^\#$. Then $C_aE$ acts by testing $E$ on
$\psi(u)=P(\sigma_a(u))-P(t)$, as seen on coordinates. The output is
supported on $[-t,t]$, so its bands reconstruct it.
Put $A=a/l$. We have $V_r(\psi)\lesssim1$ by monotonicity of $\sigma_a$
and the sign weights. Indeed $V_r(\phi)^r\lesssim\int|\phi|^{r-1}|\phi'|$
by integration on each interval. Also $\|P'\|_r\lesssim l^{\epsilon-1}$,
$\|P'\|_\infty\lesssim1/l$ since differentiating the weights costs
$O(\sech^2u\min(1,|u|/l))$. Thus
\[
 |\psi'(u)|\lesssim A\min(1,e^{2(t-|u|)}),\qquad
 \|\psi'\|_r\lesssim A^{1-\epsilon}
\]
by $\sigma_a'=a/(\cosh^2u-a^2\sinh^2u)$ and change of variables.
Apply~\eqref{eq:bandtest} with $R=t_1$, $m=\max(1,A)$.
Indeed the exponential tail gives $\|\psi\|_1\lesssim t_1+\ln m$.
For $0<At_1<1$ the pointwise derivative bound gives the same test for
$\psi/(At_1)$ by integration. Hence the cost is
$O(\min(1,At_1)m^\epsilon W_D(t_1))$, giving~\eqref{eq:markbound}.

The marks for $I$ have $a^{\epsilon/2}$-weighted mass $-g'_z(X_{\epsilon/4})=O(1)$
and tail $O(1/(D(t_1)H(t_1)))$ at $t_1\ge2$ by moment comparison.
Thus~\eqref{eq:markbound} integrates to $O(W_B(l))$ by~\eqref{eq:scaleunif},
with geometric decay away from $t_1\asymp l$ for $l\ge1$.

\topic{Invertibility}
It suffices by continuation from $\tau=0$ to bound~\eqref{eq:polyinv} below uniformly.
Otherwise take
$b\to0$, $n\to\infty$, $\tau$ converging and $\|E\|_{\mathcal D_0}+|v|=1$
with output tending to zero. Lemma~\ref{lem:polyinv} gives
$\|E\|_{\mathcal H}+|v|\to0$, so $E=\tau JIE/U_1+o(1)$ in $\mathcal D_0$.
Choose $R$ attaining at least half the norm. Then $R\to0$ is impossible
by the high frequency bound for $J$, and $|IE|_R\gtrsim W_B(R)$ otherwise.

Discard the geometric tails in $I$ and small $a$ by the $a^{\epsilon/2}$ bound.
Some $t_1\asymp R$ and test $\psi$ at $l=R$ then give $|E(\psi)|\gtrsim W_D(R)$.
This forces $R\to\infty$. For bounded $R$, $E\to0$ in distributions by compactness
and coordinate separation, uniformly on these tests by~\eqref{eq:bandtest}
and their common exponential bounds through one derivative.

\topic{Contraction at infinity}
Put $F_R(x)=E_{j(Rx)}/W_D(R)$. By~\eqref{eq:bandtest},
$|E_{j(u)}-E_{j(v)}|\lesssim W_D(1+|u-v|)$ since $\chi_u-\chi_v$
has bounded variation and derivative norm and $L^1$ norm $O(1+|u-v|)$.
Thus $|F_R(x)-F_R(y)|\lesssim(|x-y|+1/R)^\xi$ for $|x-y|\le1$
by~\eqref{eq:scaleunif}. Since $F_R(0)\to0$, pass to a locally uniform limit
$F$. The ratio limit in~\eqref{eq:scaleunif} gives $|F(x)|\lesssim x^{\xi+\epsilon}$.
As $-g_z'(X_j)\sim B_j/X_j$, $(IE)_{j(Rx)}/W_B(R)\to x^{-2\xi}F(x)$
for $x>0$, dominated by $CW_B(1+Rx)/W_B(R)\lesssim1+x^{-\xi}$.

For $G=E,IE$ take $W=W_D,W_B$ respectively. By~\eqref{eq:bandtest} with $m=1$,
the even extension of $q$ in~\eqref{eq:step} costs
$O(R^{\epsilon-1}(1+W(R)))=o(W(R))$ since
$V_r(q)\lesssim\|q\|_{W^{1,r}}\lesssim R^{\epsilon-1}$, $\|q\|_1=O(1)$
and $W_B(R)\gtrsim R^{-\xi}$.
Take $\phi(x)=\psi(Rx)$, admissible uniformly by the bound on $\psi'$.
If $F=0$, dominated convergence would contradict $|E(\psi)|\gtrsim W_D(R)$.

The exponential test at $\eta=s/R$ for fixed $s>0$ similarly gives
\[
 \widehat E(\eta)/W_D(R)\to sL_s F,\qquad
 \widehat{IE}(\eta)/W_B(R)\to sL_s(x^{-2\xi}F).
\]
By~\eqref{eq:stat} and the log slope of $f_z$, the multiplier of $J/U_1$ is asymptotic to
$\widehat X(\eta)/\widehat B(\eta)$. Thus~\eqref{eq:scalelap} and $W_D/W_B=DH$ turn
$E=\tau JIE/U_1+o(1)$ into
\[
 L_s F=\tau\frac{\Gamma(1+\xi)}{\Gamma(1-\xi)}s^{-2\xi}L_s(x^{-2\xi}F).
\]
Inverting by convolution with $x^{2\xi-1}/\Gamma(2\xi)$ and putting $h(x)=F(x)/x^\xi$ gives
\[
 h(x)=\tau\E h(xT),\qquad T\sim{\rm Beta}(1-\xi,2\xi).
\]
This contracts $\sup_{x>0}|h(x)|/x^\epsilon<\infty$ by at most $\E T^\epsilon<1$,
contradicting $F\ne0$.
\end{proof}

\subsection{Matching on complex strips}
We work on strips of width proportional to $1/m$. This offsets the factor
$m$ lost in smoothing the change in shape and gives exponentially small
error beyond frequency $m^2$.

Choose $K,A,M$ large in that order, then $\theta,b$ small. Put $d=Mb$,
$s_m=1/(20m)$ and $\|f\|_s=\sup_{|\Im z|\le s}|f(z)|$.
For dyadic $1\le m\le\theta n$ take real $w_m$ of bandwidth $Km^2$ with
$\|w_m-w_{m/2}\|_{s_m}\le de^{-m}$, $w_{1/2}=0$.
Then $|w_m|+|w_m'|=O_K(d)$ up to height $s_m+20/n$.
By smooth Fourier cutoff each derivative of $w_i-w_{i/2}$ costs $CKi^2$,
so Taylor expansion costs at most $e^{20CKi^2/n}\le e^{i/2}$.

\topic{Smoothing}
Call the norms of Lemma~\ref{lem:bandinv} strong. A linear smoothing $S$ on either unit ball satisfies
\[
 \|SE-E\|_{\mathcal H}\le e^{-Am},\qquad \|SE\|_{\rm TV}\lesssim_A m,\qquad
 \|\Pi_l SE\|_1\lesssim_A m/H(l)\quad\text{for rates}.
\]
Filter the even part with a smooth even cutoff equal to one up to $L=C_A m$
and zero beyond $2L$, restrict to $|u|\le L$ and restore signs.
For rates enforce zero mass with a BSC at $L$.
By H\"older and the kernel bound each band $l\gtrsim_A1/m$ costs
$O_A(W(l)\min\{(m/l)^\epsilon,m/l\})$ in variation.
Summing gives $O_A(m)$ for losses and $O_A(m^{3\epsilon})$ for rates.
Zero mass gains $\min(1,m/l)$ on band $l$, giving the claim by~\eqref{eq:scaleunif}.
For $|\omega|\le L/2$ use~\eqref{eq:bandtest} and exponential decay of $\sech u$
in both domains in the test $\sech u\cos(\omega u)$.
Elsewhere use the exponential tail of $\spectral$. For losses add $[E_1-(SE)_1]\ec$
to preserve the first coordinate exactly, increasing $C_A$ if needed.

\topic{Local approximation}
Fix $(X,B,U_1)$ for $w_m$ at real $x$. Write $P_x(Y)$ for $g_x(X)$
in coordinates or $f_x(\T B)$ in transforms, omitting $\T R_c/p$.
For $|\Re(z-x)|,|\Im z|\le s_m$ use
\[
 \mathcal P(G)=(P_z-P_x)(Y+SG)+L(G)G,\qquad
 L(G)=\int_0^1 P'_x(Y+aSG)\di a .
\]
Here $G,SG$ use the representation of $Y$. Replacing $L(G)G$ by $L(G)SG$
gives the exact increment at $SG$. Leaving the last factor unsmoothed
preserves the linearization $P'_x(Y)$ at $z=x$, $G=0$.

For $\|G\|_{\rm strong}\le c_A/m$ with $c_A$ small, the first term has
strong norm $O_K(d/m)$ and $L(G)$ has bounded strong operator norm.
By~\eqref{eq:contour} the inverse Laplace density of $P_x$ is $O(P_x(1/u)/u)$.
Differentiation inserts $-u$. For $P_z-P_x$ we gain $O_K(d/m)e^{\epsilon|\ln u|/4}$.
Continue $f_z,f_z^{-1}$ from $y=1$ by their log slopes
$-1-b\tanh(v(z)+n^{-1}\ln y)$ and $-v'(z-n^{-1}\ln y)$.
Both are $-1+O(b)$ on $|\arg y|\le2$, $|\Im z|\le1/4$.
Cauchy in $z$ and integration from $1$ bound the change in each logarithm
by $O(b|z-x||\ln y|)$. Apply the bound on $w_m'$ in~\eqref{eq:stat}
and absorb logs in the exponential.

At variables expand $e^{-ua\T SG}$ by convolution on the signed line.
On a wider band $SG$ costs $O_A(c_A/H(l))$ in $L^1$, so the series costs
$e^{C_A c_Au/H(l)}$, absorbed by $e^{-cu/H(l)}$ in Lemma~\ref{lem:bandinv}.
Setting $u=sH(l)$ gives $O(D(l)H(l))$ for the derivative and
$O_K((d/m)D(l)H(l)^{\epsilon/4})$ for the difference.

At checks a BSC of reliability $\alpha$ in $SG$ acts by $\I-C_\alpha$.
Since $C_r C_\alpha=C_{r\alpha}$, expansion only reduces reliabilities,
at cost $e^{C_A c_Au}$. Absorb this into $e^{-uX_{\epsilon/4}}$ for weighted
mass and $e^{-uD(R)}$ for tails. With $u=s/D(R)$ the derivative has
the same tail bound as $I$. The difference has tail
$O_K((d/m)R^\epsilon/H(R))$ and acts on $\ec$, so
$C_r\ec=\ec-\delta_{\operatorname{atanh}r}$ replaces $W_D(t_1)$ by one
in~\eqref{eq:markbound}. The same geometric sum applies.

The strong unit balls are closed in $\mathcal H$ by compactness and coordinate
separation after~\eqref{eq:bandtest}. Thus the bounds pass to $\mathcal H$ limits of truncated
integrals. The variation bound keeps $\Re y\ge1/8$, giving holomorphy in $\mathcal H$.
Riemann sums on complex lines thus give Cauchy estimates in the strong norms.

Use subscripts $c,v$ for checks and variables, restoring the channel factor. Solve
\[
 F=\mathcal P_c(E),\qquad U_1E+\eta(X+E)=\mathcal P_v(F),\qquad E_1=0.
\]
Invert the linear part by Lemma~\ref{lem:bandinv}. On the ball of radius $C_Kd/m$
the remainder is $O_{A,K}(d)$-Lipschitz by Cauchy on the larger ball of radius $c_A/m$.
Contraction gives holomorphic increments of size $O_K(d/m)$.
The triple $(X+SE,B+SF,U_1+\eta)$ is normalized exactly.
With $\Delta_X=SE-E$, $\Delta_B=SF-F$ its residuals in~\eqref{eq:polyshape} are
\[
 \Delta_B-L_c(E)\Delta_X,\qquad (U_1+\eta)\Delta_X-L_v(F)\Delta_B,
\]
both $O_K(de^{-Am})$ in $\mathcal H$ since the multipliers are bounded there.

\topic{Comparison}
Set $W_m=w_m+(U_1-1)/h_1$ for both exact and approximate solutions.
On overlapping rectangles at levels $m,m/2$ write $(X,B,U_1)$ for the finer
triple, tildes for the other and $(E,F,\eta)$ for differences.
With $\varphi=w_m-w_{m/2}$ subtraction gives, up to $O_K(de^{-Am/2})$ in $\mathcal H$,
\[
 F=-IE+R,\quad R_j=f_z^{-1}(X_j)\varphi(z-n^{-1}\ln X_j),\quad
 U_1E+\eta\widetilde X=-JF,\quad E_1=0 ,
\]
where $I,J$ use divided differences of the coarser $g_z$ and of $f_z$.
The proof of Lemma~\ref{lem:polyinv} applies. The smoothed increments are
$O_{A,K}(d)$ in coordinate and transform sup norms. As $b\to0$, $n\to\infty$,
uniform growth of the real $X_j$ gives $I\to I_*$ in norm and convergence
in measure gives $J\to J_*$ strongly. Thus $JI\to J_*I_*$ in norm by compactness.
For two centers at the same level $R=0$, giving $O_K(de^{-Am})$ agreement
on overlaps and with the real solution.

For $j\le e^m$, \eqref{eq:bandtest} and $|(\Delta_X)_j|\le h_j^{-1/2}\|\Delta_X\|_{\mathcal H}$
give $|\Im\ln X_j|\lesssim_{A,K}(d/m)(1+\ln j)$.
For $j>e^m$ use variation. Taylor expansion at $z-n^{-1}\ln|X_j|$ gives
\[
 |\varphi(z-n^{-1}\ln X_j)|\le de^{-m}\exp(C_{A,K}d(1+\ln j)m/n).
\]
The exponential tends to one at fixed $j$ and is bounded by $2j^{1/8}$.
Thus $\|R\|_{\mathcal H}=O(de^{-m})$ since $h_j=O(j^{-2})$, and the inverse
gives the same bound for $E,F,\eta$.

Pair the second equation bilinearly with $\bstar$. Since $J\bstar\to\dstar$,
$IJ\bstar\to\bstar$ and $\ev{\bstar}{\widetilde X}\to1$, we obtain
$\eta=-\ev{\dstar}R+o(1)de^{-m}+O_K(de^{-Am/2})$.
Now $X_1=1$, so $R_1=\varphi(z)$ cancels the direct change in $W$.
Since $\dstar_j f_z^{-1}(X_j)\to1$, the remaining terms cost at most
$((1-h_1)/h_1+o(1))de^{-m}$ by dominated convergence.
At $m=1$ compare with stationarity, allowing $O(b)$ for the profiles
by the log slopes on $\Re y\ge1/8$.

\topic{Joining the rectangles}
Join the local $W$'s by a smooth partition of unity in $\Re z$ of mesh $s_m/2$.
Agreement on overlaps gives $\|\bar\partial L_m\|_{s_m}=O_K(mde^{-Am})$
for the resulting $L_m$. Subtract the convolution of $\bar\partial L_m$,
extended by zero, with $1/(\pi\sinh z)$. This kernel is integrable on $|\Im z|\le1$
with $\bar\partial$ equal to the unit mass at zero, giving a holomorphic
$V_m$ within the same error. Since $(1-h_1)/h_1=2\ln2-1<2/5$,
$\|V_m-V_{m/2}\|_{s_m}\le de^{-m}/2$ with $V_{1/2}=0$.

\begin{proof}[Proof of Lemma~\ref{lem:polyscalar}]
Mix normalized Fej\'er kernels of bandwidths $Km^2,Km^2/10$ with weights
$10/9,-1/9$ to obtain $P_m$ of norm at most $11/9$. For $s>t$,
\[
 \|(\I-P_m)f\|_t\lesssim e^{-cKm^2(s-t)}\|f\|_s .
\]
Indeed $P_m Q=Q$ for a Schwartz probability filter of bandwidth $Km^2/10$.
Insert $(\I-Q)^j$, costing $(C/(Km^2))^j$ times the $j$th derivative,
and use Cauchy with $j=\lfloor cKm^2(s-t)\rfloor$.

Replace $w_m$ by $P_mW_m$ using the real solution. By band limitation
$\|P_m(W_m-V_m)\|_{s_m}=O_K(mde^{-(A-CK)m})$.
At height $s_m$, $P_m(V_m-V_{m/2})$ costs at most $11de^{-m}/18$
and $(P_m-P_{m/2})V_{m/2}$ costs $O(de^{-cKm})$ for $m\ge2$
since $\|V_{m/2}\|_{2s_m}\le d$. Thus large $K$, then large $A$, suffice.

For two exact real solutions we can replace $de^{-m}$ by $\|\varphi\|_0$
in the comparison and the residuals vanish. Thus $w_m\mapsto W_m$ is $2/5$-Lipschitz.
Since $(11/9)(2/5)<1/2$, the map contracts the closed set of corrections
in the maximum real sup norm.
At its fixed point take $w=w_N$ for the last level $N\asymp n$.
Then $|U_1-1|=h_1|(\I-P_N)W_N|=O(e^{-cN})$ by the filter estimate on $V_N$.
To get $B\in C^1$ and the derivative bound, apply Lemma~\ref{lem:polyinv}
with divided differences to real difference quotients in~\eqref{eq:polyshape}.
The profile derivatives are bounded on $y\ge1/4$, so dominated convergence applies.
\end{proof}
\end{document}